\documentclass[trackchanges,twocolumn]{aastex701}

\begin{document}

\title{Little Red Dots in the Mid-Infrared: Diversity and Clues to Their Physical Origins}

\correspondingauthor{Zhiyuan Ji}
\email{zhiyuanji@arizona.edu}

\author[0000-0001-7673-2257]{Zhiyuan Ji}
\affiliation{Steward Observatory, University of Arizona, 933 N. Cherry Avenue, Tucson, AZ 85721, USA}
\email{zhiyuanji@arizona.edu}

\author[0000-0002-7831-8751]{Mauro Giavalisco}
\affiliation{University of Massachusetts Amherst, 710 North Pleasant Street, Amherst, MA 01003-9305, USA}
\email{mauro@umass.edu}

\author[0000-0002-8008-9871]{Fabrizio Gentile}
\affiliation{Universit\'e Paris-Saclay, Universit\'e Paris Cit\'e, CEA, CNRS, AIM, 91191 Gif-sur-Yvette, France}
\affiliation{INAF -- Osservatorio di Astrofisica e Scienza dello Spazio di Bologna, Via Piero Gobetti 93/3, 40129 Bologna, Italy}
\email{fabrizio.gentile@cea.fr}

\author[0000-0003-2303-6519]{George H. Rieke}
\affiliation{Steward Observatory, University of Arizona, 933 N. Cherry Avenue, Tucson, AZ 85721, USA}
\email{ghrieke@gmail.com}

\author[0000-0003-2919-7495]{Christina C. Williams}
\affiliation{NSF–DOE Vera C. Rubin Observatory/NSF NOIRLab, 950 N. Cherry Ave., Tucson, AZ 85719, USA}
\affiliation{Steward Observatory, University of Arizona, 933 N. Cherry Avenue, Tucson, AZ 85721, USA}
\email{christina.williams@noirlab.edu}

\author[0000-0002-8909-8782]{Stacey Alberts}
\affiliation{AURA for the European Space Agency (ESA), Space Telescope Science Institute, 3700 San Martin Dr., Baltimore, MD 21218, USA}
\email{salberts@stsci.edu}

\author[0000-0001-6561-9443]{Yang Sun}
\affiliation{Steward Observatory, University of Arizona, 933 N. Cherry Avenue, Tucson, AZ 85721, USA}
\email{sunyang@arizona.edu}

\author[0000-0002-3331-9590]{Emanuele Daddi}
\affiliation{Universit\'e Paris-Saclay, Universit\'e Paris Cit\'e, CEA, CNRS, AIM, 91191 Gif-sur-Yvette, France}
\email{edaddi@cea.fr}

\author[0000-0002-7631-647X]{David Elbaz}
\affiliation{Universit\'e Paris-Saclay, Universit\'e Paris Cit\'e, CEA, CNRS, AIM, 91191 Gif-sur-Yvette, France}
\email{david.elbaz@cea.fr}

\author[0000-0001-8047-8351]{Kelcey Davis}
\thanks{NSF Graduate Research Fellow}
\affiliation{Department of Physics, 196A Auditorium Road, Unit 3046, University of Connecticut, Storrs, CT 06269, USA}
\affiliation{Los Alamos National Laboratory, Los Alamos, NM 87545, USA}
\email{kelcey.davis@uconn.edu}

\author[0000-0002-6221-1829]{Jianwei Lyu}
\affiliation{Steward Observatory, University of Arizona, 933 N. Cherry Avenue, Tucson, AZ 85721, USA}
\email{jianwei@arizona.edu}

\author[0000-0002-7893-6170]{Marcia Rieke}
\affiliation{Steward Observatory, University of Arizona, 933 N. Cherry Avenue, Tucson, AZ 85721, USA}
\email{mrieke@gmail.com}

\begin{abstract}

We present a systematic study of the rest-frame near- and mid-infrared (MIR) emission of individual Little Red Dots (LRDs), assembling all publicly available JWST/MIRI imaging covering 87 spectroscopically confirmed LRDs from \citet{deGraaff2026} across seven extragalactic fields. The median spectral energy distribution (SED) in $\nu F\nu$ declines slightly from rest-frame $1$ to $1.5\,\micron$ and remains approximately flat to $\sim4\,\micron$, but substantial variations are observed across the sample. LRDs with larger EW([O\,\textsc{iii}]), bluer UV continua, weaker Balmer breaks, and lower $L_{5100}$ exhibit stronger MIR emission relative to optical light, with little dependence on EW(H$\alpha$). Partial-correlation analyses identify EW([O\,\textsc{iii}]) as the strongest independent correlate of the MIR-to-optical ratio. Subtraction of the continua estimated using four different prescriptions, including a model-independent one, 
reveals an additional emission component rising from $\sim1.5$ toward $\sim5\,\micron$ that also correlates with EW([O\,\textsc{iii}]). Its spectral shape is consistent with both $\sim1000$ K thermal dust emission and free--free emission from a dense envelope at $\sim6000$--$8000$ K, whereas a star-formation-dominated origin is disfavored by ALMA constraints and comparisons with [O\,\textsc{iii}]-matched non-LRD galaxies. Decomposition of H$\alpha$ for a subsample with NIRSpec grating spectroscopy reveals that [O\,\textsc{iii}] closely follows the narrow rather than the broad H$\alpha$ component, with the narrow-line luminosities following the same scaling relation as non-LRD galaxies. The MIR excess and [O\,\textsc{iii}] emission likely arise on markedly different physical scales. Their strong correlation may reflect a connection between the material surrounding the LRD central engine and the physical conditions on its host scales.

\end{abstract}

\section{Introduction}

James Webb Space Telescope (JWST; \citealt{Gardner2023}) observations have revealed a population of compact sources at high redshift with unusually red rest-frame optical colors, commonly referred to as Little Red Dots (LRDs; \citealt{Matthee2024}). Their SEDs are typically V-shaped, combining a blue rest-frame UV continuum with the steeply rising, red optical continuum and the apex of the ``V'' located around the wavelength of the Balmer break, i.e., $\approx 4000$~\AA. They are often unresolved or only marginally resolved in NIRCam Long-Wavelength (LW) imaging \citep[e.g.,][]{Labbe2024,Furtak2023,Kocevski2023,Barro2024,Kokorev2024}. Spectroscopy has shown that many LRDs exhibit broad Balmer emission, together with permitted and forbidden lines of similar, narrower widths, consistent with the presence of accreting black holes in at least part of the population \citep[e.g.,][]{Kocevski2023,Harikane2023,Matthee2024,Furtak2024,Greene2024,Killi2024}, although the broad line widths could also reflect radiative-transfer and electron-scattering effects in dense gas surrounding the central source rather than purely virial motions in a classical broad-line region \citep[e.g.,][]{InayoshiMaiolino2025,Rusakov2026}. Subsequent photometric and spectroscopic surveys have established LRDs as a common component of the JWST high-redshift source population \citep[e.g.,][]{Kokorev2024,Kocevski2025,Labbe2025,deGraaff2026,Rinaldi2026,PerezGonzalez2026,Barro2026}. LRD-like sources have also been reported at lower redshifts, extending to $z\lesssim2$ \citep[e.g.,][]{Lin2026a,Lin2026b,Ma2026,Bisigello2026}, although their abundance declines toward lower redshift and the extent to which these samples are selected consistently with the higher-redshift LRD population remains uncertain.

Despite the prevalence of broad Balmer emission, LRDs differ in several respects from classical quasar populations. They are generally weak in X-rays and radio, show little or no detectable variability in most current multi-epoch studies, and have substantially weaker rest-frame near- and mid-infrared emission than standard quasar SEDs \citep[e.g.,][]{Yue2024,Juodzbalis2024, Williams2024,PerezGonzalez2024,Xiao2025,KokuboHarikane2025,Labbe2025,Setton2025,Akins2025,Liu2026,Lambrides2026}. Their UV--optical spectra are also unusual, with strong Balmer breaks or Balmer absorption in some sources and line profiles that point to dense gas around the compact source \citep[e.g.,][]{Matthee2024,cliff,JiX2025,Wang2025,DEugenio2025,Naidu2026,deGraaff2026,Matthee2026,Juodzbalis2026,Davis2026}. These observations have motivated a range of interpretations, including direct-collapse black holes, dust-reddened AGNs, composite AGN--galaxy systems, accreting black holes embedded in dense, largely dust-free reprocessing gas, and models in which part of the red continuum arises directly from the accretion flow \citep[e.g.,][]{Kocevski2023,Labbe2024,InayoshiMaiolino2025,Taylor2025,LiuH2025,Kido2025,Pacucci2026,Naidu2026,Gentile2026,deGraaff2026,Begelman2026}. Rest-UV spectroscopy and resolved imaging further show that stellar emission could contribute substantially to the extended UV component in at least some LRDs \citep[e.g.,][]{Rinaldi2025,Iani2025,Sun2026,JiLya2026,JiZ_204851,Torralba2026,Ishikawa2026,Baggen2026, Cloonan2026}, while the gas surrounding the compact source can have a complex, non-uniform geometry \citep{Tang2026,JiX2026}. The relative contributions of the accreting source, surrounding gas, stellar host, and dust however remain uncertain.

The rest-frame near- and mid-infrared provide a particularly useful test of these interpretations because they probe emission beyond the red optical continuum that defines LRDs. In luminous AGNs, hot dust heated by the central source produces a prominent rise at rest-frame wavelengths of a few microns \citep[e.g.,][]{Daddi2007,Donley2012,Kirkpatrick2015,Hickox2018, Lyu2022,Lyu2022agn,Lyu2024}. Dense gaseous environments proposed around LRD central engines could also contribute at these wavelengths through free--free emission \citep{Naidu2026FF}, providing an alternative to thermal dust emission. Stellar photospheric emission instead declines at wavelengths longer than the near-IR, where dust heated by star formation generally becomes important  \citep[e.g.,][]{Draine2007,Smith2007,Calzetti2007,Kennicutt2012}.

Early JWST/MIRI observations of individual LRDs and small samples have found relatively flat rest-frame near-IR continua, with substantially less MIR emission than expected from the hot-dust emission in standard quasar templates \citep[e.g.,][]{Williams2024,Labbe2025,Setton2025}. More recently, stacking analyses have begun to characterize the average MIR emission of larger LRD samples: \citet{Delvecchio2025} found a rising SED over the observed 5--10~$\micron$ which can be fitted by a dusty-AGN template, while
\citet{PerezGonzalez2026} reported a similar stacked SED with a rising continuum toward rest-frame $\sim2$--$4\,\micron$, suggestive of an additional hot-dust ($\sim1500$~K) component in excess of the extrapolated optical continuum. Deep ALMA observations of individual LRDs and stacked samples have so far yielded few or no detections of their far-infrared continuum \citep[e.g.,][]{Labbe2025,Setton2025,Casey2025}. These limits disfavor very luminous cold-dust emission, but do not exclude the modest dust masses and infrared luminosities expected for compact LRDs \citep{Casey2025,Billand2026}. The available infrared constraints therefore indicate that LRDs differ from standard luminous dusty galaxies and quasars in their overall SEDs, while still allowing a significant role for dust in producing their red optical continua.
Existing stacking measurements, however, primarily constrain average SEDs and do not reveal how the MIR emission varies across the LRD population or which observed properties are associated with that variation. Determining the strength of this MIR component from source to source is therefore an important next step.

The strength and shape of the MIR emission, as well as its physical origin, can be tested by examining how it varies with the other observed properties of LRDs. Different spectral components of an LRD do not necessarily arise from the same spatial scale: the compact red continuum and broad-line emission may be associated with the accreting source and its immediate surroundings, while the UV continuum and at least part of the line emission can extend to larger scales. If the MIR emission arises from hot material close to the central source, its strength and shape should reflect the structure and reprocessing efficiency of the circumnuclear material. If it is instead dominated by star formation, it should be more closely tied to the stellar and nebular properties of the host. Identifying which LRD properties track the MIR emission therefore offers a way to locate its origin and to clarify how the compact source and host are connected.

In this work, we use a large sample of spectroscopically confirmed LRDs with JWST/MIRI coverage to investigate whether their MIR emission can be separated from the continuum responsible for the characteristic red rest optical SED, and which observed properties are most closely linked to the MIR emission. We explore what these connections imply for the  physical origin of this emission and its relation to the compact source, surrounding gas, and host galaxy. In Section~\ref{sec:method}, we describe the sample, and the available imaging, spectroscopic, and photometric measurements. Section~\ref{sec:results} presents the MIR SEDs and their dependence on LRD properties, and then isolates an additional long-wavelength component by comparing the MIRI emission with extrapolations of the underlying optical--near-IR continuum. In Section~\ref{sec:discussion}, we discuss the physical origin of this additional emission and its connection to the other components of LRDs. Throughout this paper, we adopt the AB magnitude system and the $\Lambda$CDM cosmology with \citet{Planck2020} parameters, i.e., $\Omega_m = 0.315$ and $\rm{h = H_0/(100 \, km\,s^{-1}\,Mpc^{-1}) = 0.673}$.

\section{Methods}
\label{sec:method}

\subsection{The sample}

Our parent sample is drawn from the compilation of \citet{deGraaff2026}, which contains 146 spectroscopically confirmed LRDs at $z_{\rm spec}=2.0$--$9.3$. The sample was selected from NIRSpec/PRISM spectra by requiring the characteristic V-shaped UV--optical continuum together with a compact morphology in NIRCam/F444W imaging. Broad Balmer emission was not required for the selection because the PRISM resolution does not generally allow robust line-width measurements. However, among the LRDs with available medium- or high-resolution NIRSpec spectra, broad Balmer lines are detected in 52 of 53 sources (98\%), demonstrating that the continuum-plus-compactness selection very efficiently identifies broad-line LRDs \citep{deGraaff2026}. We refer to \citet{deGraaff2026} for the full selection procedure.

To identify sources with MIRI coverage, we searched the Mikulski Archive for Space Telescopes (MAST) for public MIRI imaging observations overlapping the position of each LRD. As Figure~\ref{fig:fields} shows, our search yields 87 LRDs with MIRI imaging in at least one band, including 21 in UDS, 21 in COSMOS, 17 in EGS, 9 in GOODS-N, 8 in GOODS-S, 7 in NEXUS, and 4 in Abell 2744 field.

\subsection{MIRI imaging}

We use all the publicly available\footnote{As of October 20, 2026} MIRI imaging that covers the LRDs in our sample. The data come from 15 JWST programs across seven fields. We use mosaics released by the survey teams whenever science-ready images are available; otherwise, we reduce the public exposures ourselves. The data used in each field are specified below:

\begin{itemize}

\item \textbf{GOODS-S:} We use the released SMILES mosaics (GO-1207; \citealt{Rieke2024,Alberts2024}) in seven broadband filters from F560W through F2100W. We additionally reduce the MEOW F1000W and F2100W imaging (GO-5407; \citealt{Leung2026}), which extends the MIRI coverage to additional areas of GOODS-S.

\item \textbf{GOODS-N:} We reduce the MEOW F1000W and F2100W imaging (GO-5407; \citealt{Leung2026}).

\item \textbf{UDS:} We use the released MINERVA mosaics (GO-7814; \citealt{Muzzin2025}), which combine PRIMER imaging (GO-1837; PI Dunlop; F770W and F1800W) with MINERVA observations (F1280W and F1500W).

\item \textbf{COSMOS:} We use the released COSMOS-Web F770W mosaic (GO-1727; \citealt{Casey2023}). We reduce the COSMOS-3D F1000W and F2100W imaging (GO-5893; PI Kakiichi).

\item \textbf{EGS:} We reduce the public MIRI imaging from MEGA (GO-3794; PI Kirkpatrick; \citealt{Backhaus2025}, F770W, F1000W, F1500W and F2100W), together with CEERS (GO-1345; \citealt{Finkelstein2025}, F560W and F770W), GO-4586 (PI Harikane, F560W and F770W), and MINERVA (GO-7814, F1280W, F1500W and F1800W).

\item \textbf{NEXUS:} We reduce the public MIRI imaging from GO-5105 and GO-9263 \citep[][F770W, F1000W and F1280W]{Shen2024}.

\item \textbf{Abell~2744:} We reduce the public MIRI imaging from GO-6743 (PI Killi, F1280W, F1500W, F1800W and F2100W), GO-6761 (PI Greene, F1000W and F2100W), and GO-4530 (PI Colina Robledo, F560W and F770W).

\end{itemize}

Our own reductions follow the procedure developed for the SMILES and JADES surveys and described by \citet{Alberts2024,Alberts2026}. Details of the reduction are given in Appendix~\ref{app:miri_reduction}. Figure~\ref{fig:fields} shows the filter coverage and contributing programs for the LRDs in our sample.

\begin{figure*}
    \includegraphics[width=1\textwidth]{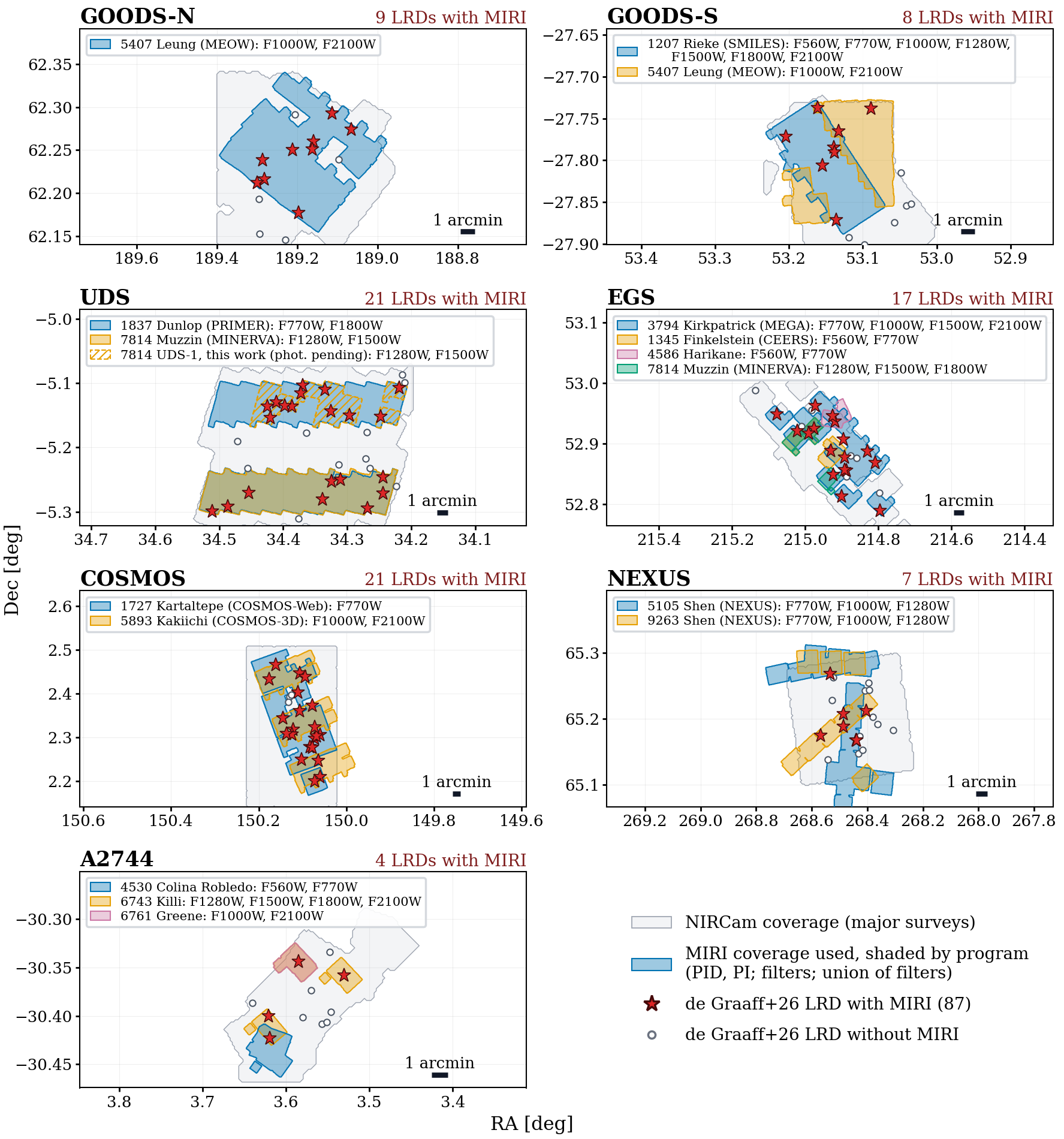}
    \caption{MIRI coverage of the \citet{deGraaff2026} LRD sample in the seven fields used in this work. Gray shading shows the NIRCam coverage from the major surveys in each field. Colored outlines show the MIRI mosaics used for our photometry, with colors indicating the contributing JWST programs; the legend in each panel lists the program ID, PI, survey name, and filters used. Red stars indicate the 87 LRDs with usable MIRI photometry in at least one filter, with the number in each field given above the panel.}
    \label{fig:fields}
\end{figure*}

\subsection{Photometry}
\label{sec:phot}

LRDs are compact, but at the $0.2$--$0.7\arcsec$ angular resolution of MIRI imaging, nearby sources can significantly contaminate aperture photometry. We therefore measure MIRI fluxes through PSF fitting.

We use the empirical PSF models (ePSFs) of \citet{Libralato2024}, which are consistent with the MIRI PSFs constructed for surveys such as SMILES \citep{ion1}. We average the ePSF models over the eight detector positions, since each mosaic combines exposures obtained at different detector locations, and resample them to the mosaic pixel scale. The position of each LRD is fixed to its NIRCam/F444W centroid. Because the source position is fixed independently of the MIRI detection significance, we refer to the resulting measurements as forced MIRI photometry and retain the measured fluxes at all signal-to-noise ratios. In each mosaic, we simultaneously fit the LRD and all sources within $2\arcsec$ whose NIRCam/F444W flux exceeds 20\% of that of the LRD, together with a constant local background. Flux uncertainties are estimated empirically by repeating the same fitting procedure at 200 random blank-sky positions within the same mosaic and taking the scatter of the resulting fluxes.

As a check on the PSF-fitting measurements, we also perform aperture photometry and find good agreement between the two methods (Appendix~\ref{app:photometry}). Of the 87 LRDs with MIRI coverage, 81 are detected at ${\rm S/N}\geq3$ in at least one MIRI band.

For HST/ACS and NIRCam, we measure photometry from the mosaics provided by the DAWN JWST Archive. All images are PSF-matched to the NIRCam/F444W resolution, and fluxes are measured in circular apertures with a radius of $0.16\arcsec$, approximately the FWHM of the F444W PSF. We correct the aperture fluxes to total fluxes using the F444W PSF growth curve. 

The SEDs and MIRI images of individual LRDs are presented in Appendix~\ref{app:sed}. The full HST, NIRCam, and MIRI photometry for the LRD sample is publicly available at \href{https://doi.org/10.5281/zenodo.25094889}{this Zenodo repository}.

\subsection{NIRSpec PRISM spectroscopy}

We use the NIRSpec/PRISM spectroscopy from DJA, adopting the public version 4.4 reduction products \citep{Heintz2025,deGraaff2025}. To place the spectra on the same photometric scale as the imaging, we apply an additional multiplicative normalization based on the NIRCam photometry. We define the scale factor as the ratio of the observed F444W flux to the synthetic F444W flux measured from the spectrum. The median correction factor is 1.03, with a 16th--84th percentile range of 0.86--1.50.

\section{Results}
\label{sec:results}

\subsection{The typical mid-infrared SED of LRDs}
\label{sec:composite}

We construct a composite SED of the 87 LRDs from the UV through the MIR. For each object, we normalize both the photometry from HST through MIRI, and the F444W-scaled PRISM spectrum by the median $\nu F_\nu$ over the rest-frame wavelength range of $0.525$--$0.575\,\micron$ (V-band). We then shift the measurements to the rest frame and take their median. 

For the MIRI measurements, after applying the same V-band normalization, we compute both the mean and median fluxes in bins of 0.1 dex in rest-frame wavelength. We estimate these quantities in two ways. Our primary approach uses the forced MIRI fluxes directly (i.e., from our PSF photometry; Section~\ref{sec:phot}) for all LRDs, including those with ${\rm S/N}<3$. As an alternative, we treat measurements with ${\rm S/N}<3$ as $3\sigma$ upper limits and estimate the mean and median using the Kaplan--Meier product-limit estimator \citep{Kaplan1958,Feigelson1985}, a standard method for survival analysis. The two approaches give consistent results, so throughout the remainder of this work we report values derived from the forced-flux measurements. 

We estimate uncertainties in both the mean and median using Monte Carlo perturbations combined with bootstrap resampling, accounting for both measurement uncertainties and the finite sampling of the LRDs. In each realization, we perturb the MIRI flux of each source according to its measurement uncertainty (Section \ref{sec:phot}). We then resample the contributing LRDs with replacement and recompute the mean and median in each rest-frame wavelength bin. The quoted uncertainties correspond to the 16th--84th percentile ranges of the resulting distributions.

\begin{figure*}
    \includegraphics[width=1\textwidth]{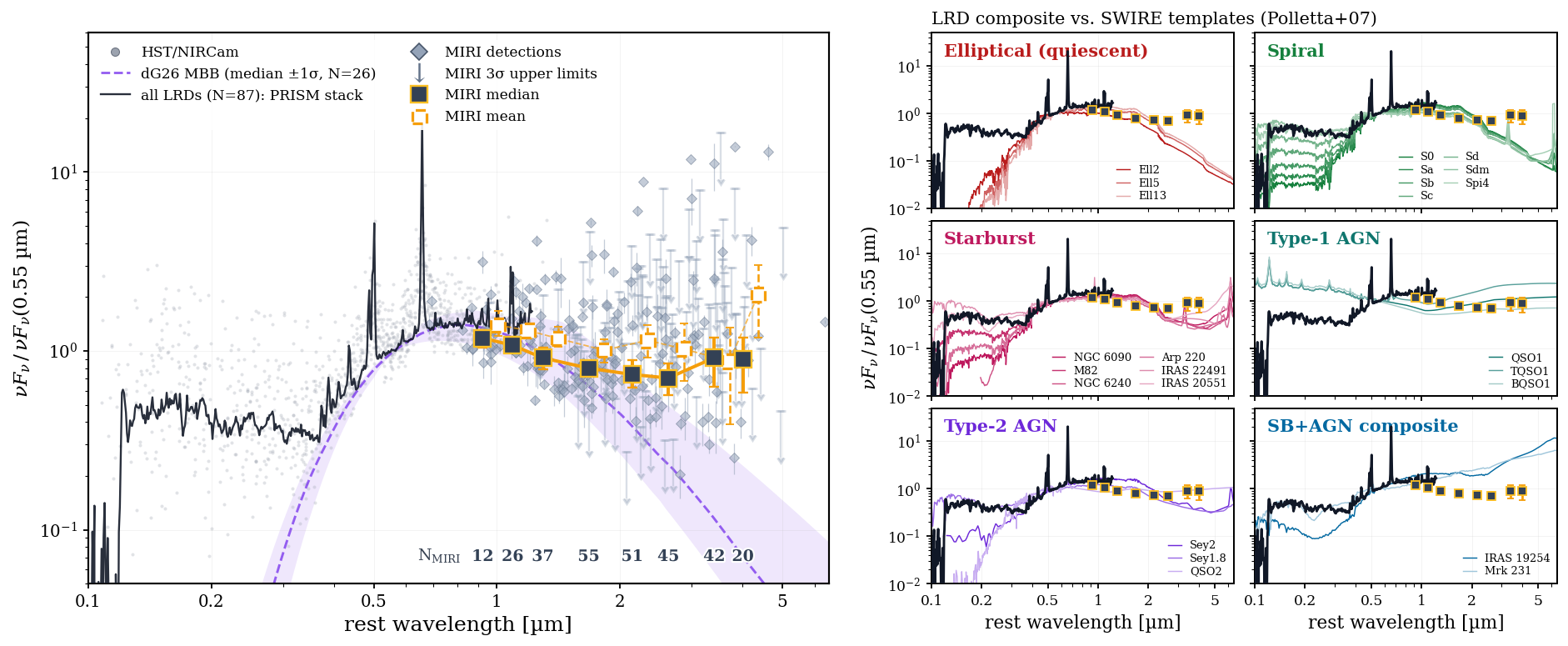}
    \caption{Composite SED of the LRD sample. \textbf{Left:} Rest-frame SED of the 87 LRDs with MIRI coverage, normalized at $0.55\,\micron$. Gray points show the individual HST and NIRCam photometry, and the black curve shows the median rest-frame NIRSpec/PRISM spectrum. Light-gray diamonds and downward arrows show individual MIRI detections and $3\sigma$ upper limits, respectively. Filled orange squares show the median MIRI flux in bins of rest-frame wavelength, while open orange squares show the mean. The numbers at the lower right give the number of LRDs contributing to each MIRI wavelength bin. The purple dashed curve and shaded region show the median and $1\sigma$ range of the modified-blackbody fits from \citet{deGraaff2026}. \textbf{Right:} Comparison with the SWIRE templates of \citet{Polletta2007}, grouped into quiescent galaxies, spirals, starbursts, type-1 AGN, type-2 AGN, and starburst--AGN composites. All templates are normalized at $0.55\,\micron$. The black curve and orange symbols show the LRD composite as in the left panel.}
    \label{fig:composite_all}
\end{figure*}

As Figure~\ref{fig:composite_all} shows, the composite recovers the characteristic V-shaped continuum of LRDs from the rest-frame UV through the optical. Beyond $1\,\micron$, the median SED declines slightly out to $\sim1.5\,\micron$ and then remains approximately flat to $4\,\micron$. The mean shows an upturn in the longest-wavelength bin, but this is driven by two LRDs, nexus-obs11 10687 and capers-cos10 30440, which together contribute 65\% of the summed flux in that bin. Excluding these two sources, the mean remains approximately flat from $\sim1.5$ to $4\,\micron$, consistent with the median. Thus, despite their very red rest-optical colors, typical LRDs do not show a strong rise toward longer wavelengths, broadly consistent with earlier studies based on smaller samples of photometrically selected LRDs \citep{Williams2024,PerezGonzalez2024}.

The composite SED suggests that the MIR emission may not follow a simple extrapolation of the rest-optical continuum to longer wavelengths. Several recent models have proposed that the unusual rest-optical continua of LRDs arise from radiation reprocessed by dense, optically thick gas surrounding an accreting black hole \citep[e.g.,][]{Naidu2026,Inayoshi2025,Gentile2026}. Empirically, this spectral shape can be approximated by a modified blackbody, as shown systematically by \citet{deGraaff2026}. We therefore compare the MIR composite with the long-wavelength extrapolation of the modified-blackbody fits from \citet{deGraaff2026}. The composite increasingly exceeds this extrapolation toward longer wavelengths, by roughly 0.5 dex at $\sim2.5\,\micron$ and nearly 1 dex at $\sim4\,\micron$, suggesting an additional contribution at longer wavelengths.

We further compare the composite with the SWIRE templates of local galaxies and AGN \citep{Polletta2007}. As shown in the right panels of Figure~\ref{fig:composite_all}, the MIR emission of the LRD composite is substantially weaker than the hot-dust emission typical of luminous AGN. Type-1 AGN templates show a pronounced near-infrared rise, whereas the LRD composite remains flat or declines from $\sim1$ to $3\,\micron$. Dust-rich AGN and starburst--AGN composites similarly predict stronger infrared emission. Some galaxy and obscured-AGN templates provide a reasonable match over portions of the $1$--$4\,\micron$ range, but fail to reproduce the blue UV continuum and strong optical break simultaneously. None of the SWIRE templates therefore reproduces the full UV-to-MIR shape of the composite. The combination of a blue UV continuum, a steeply rising rest-optical SED, and relatively modest emission beyond $\sim1\,\micron$ is not well represented by the local galaxy and AGN templates considered here.

Finally, as an additional check, we perform direct MIRI image stacking and recover fully consistent composite fluxes with both median and inverse-variance-weighted stacks. The stacking procedure and measurements are presented in Appendix~\ref{app:stacking}, together with a comparison to previous LRD stacking studies.

\subsection{Dependence of the SED on LRD properties}
\label{sec:composite_binned}

We next examine how the infrared SED varies across the LRD population. We divide the sample into tertiles of eight properties measured by \citet{deGraaff2026} from the NIRSpec/PRISM spectra: redshift, UV slope $\beta_{\rm UV}$, EW([O\,\textsc{iii}]), Balmer-break strength, $L_{5100}$, EW(H$\alpha$), the Balmer decrement H$\alpha$/H$\beta$, and the wavelength of the V-shaped turnover, $\lambda_V$. Each tertile contains 28--29 LRDs. For each subsample, we construct the composite SED in the same way as for the full sample described above. We further verify the trends presented in this section with the independent MIRI image-stacking analysis described in Appendix~\ref{app:stacking}.

\begin{figure*}
    \includegraphics[width=1\textwidth]{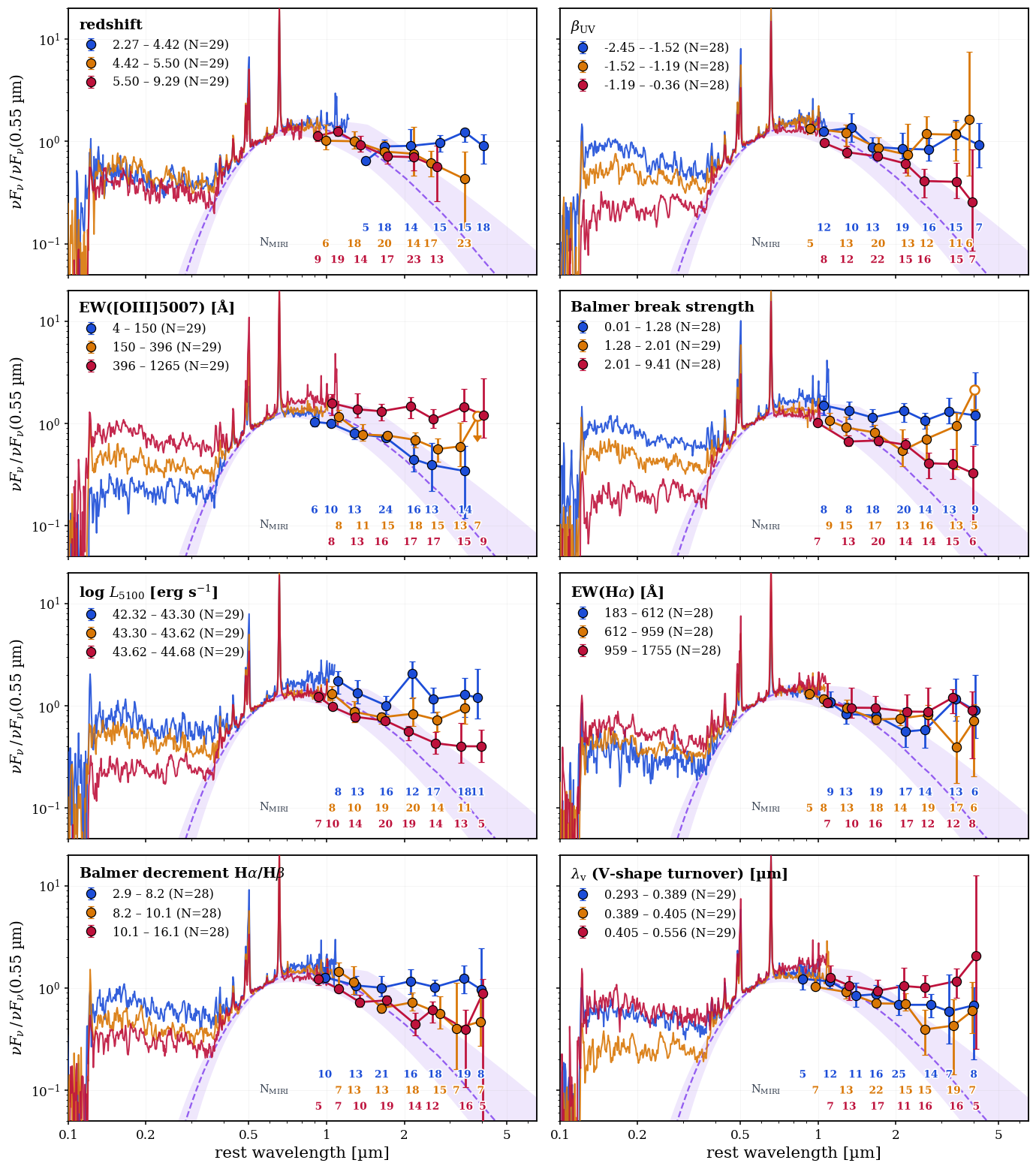}
    \caption{Composite rest-frame SEDs of the LRDs divided into tertiles of LRD properties. Similar to Figure~\ref{fig:composite_all}, the SEDs are normalized at rest-frame $0.55\,\micron$. Lines show the median PRISM spectra for each tertile, while circles mark the median MIRI fluxes; error bars give the 16th--84th percentile uncertainties. The numbers along the bottom of each panel indicate the number of MIRI measurements contributing to each wavelength bin. The purple dashed curve and shaded region show the same modified-blackbody fits as in Figure~\ref{fig:composite_all}.}
    \label{fig:composite_binned}
\end{figure*}

As Figure~\ref{fig:composite_binned} shows, a broad trend emerges in which LRDs with bluer UV-to-optical SEDs have flatter MIR SEDs from $\sim1\,\micron$ to $4\,\micron$. In particular, flatter MIR SEDs are associated with bluer $\beta_{\rm UV}$, stronger [O\,\textsc{iii}] emission, weaker Balmer breaks, and lower $L_{5100}$. The strongest trends are seen with EW([O\,\textsc{iii}]) and Balmer-break strength. LRDs with stronger [O\,\textsc{iii}] emission remain approximately flat toward $4\,\micron$, whereas those with weaker [O\,\textsc{iii}] decline steadily beyond $\sim1\,\micron$. Similarly, LRDs with weaker Balmer breaks have flatter MIR SEDs, while those with stronger breaks show progressively weaker emission toward longer wavelengths. In both cases, the difference between the highest and lowest tertiles is small around $1\,\micron$ but grows to $\sim0.4$--$0.6$ dex at $2.5$--$3.5\,\micron$. A similar, although somewhat weaker, trend is seen with $\beta_{\rm UV}$ and $L_{5100}$. LRDs with bluer $\beta_{\rm UV}$ and lower $L_{5100}$ show stronger MIR emission relative to their rest-optical flux, with the separation again increasing toward longer wavelengths. The Balmer decrement follows the same general behavior but with larger scatter: LRDs with lower H$\alpha$/H$\beta$ tend to have flatter MIR SEDs than those with larger Balmer decrements.

In contrast, the MIR SED shows little dependence on redshift or EW(H$\alpha$). The corresponding composites remain broadly similar in shape, with only modest differences toward the longest wavelengths. Importantly, these two quantities are also only weakly related to the UV properties of LRDs \citep{deGraaff2026}, as is evident in Figure~\ref{fig:composite_binned}, where the corresponding tertiles have very similar UV SEDs.

The composite SEDs above show the average trends with LRD properties. We further examine the ratio $\nu L_\nu(2.5\,\micron)/\nu L_\nu(0.55\,\micron)$ for individual LRDs. For each source, we estimate $\nu L_\nu$ at rest-frame $2.5\,\micron$ by interpolating between the nearest MIRI bands that bracket this wavelength, requiring both to lie within 0.25 dex in wavelength. When no such pair is available, we use the nearest MIRI band within 0.10 dex. This ratio can be measured for 76 of the 87 LRDs, of which 37 are detected at ${\rm S/N}\geq3$ at $2.5\,\micron$; for the remaining sources we show $3\sigma$ upper limits.

We quantify the correlations with two complementary tests that treat non-detections differently. First, we compute the Spearman rank coefficient, $\rho$, using the forced flux measurements for all sources, including those with ${\rm S/N}<3$. Since these fluxes are measured at the known source positions, they still provide useful information on the relative MIR brightness even at low S/N, while restricting the analysis to detections would preferentially select MIR-bright LRDs. Second, we treat the non-detections as $3\sigma$ upper limits and use the generalized Kendall $\tau$ statistic for censored data \citep{Isobe1986}. For both tests, we estimate the significance from 4000 random permutations of the LRD property values.

\begin{figure*}
    \includegraphics[width=1\textwidth]{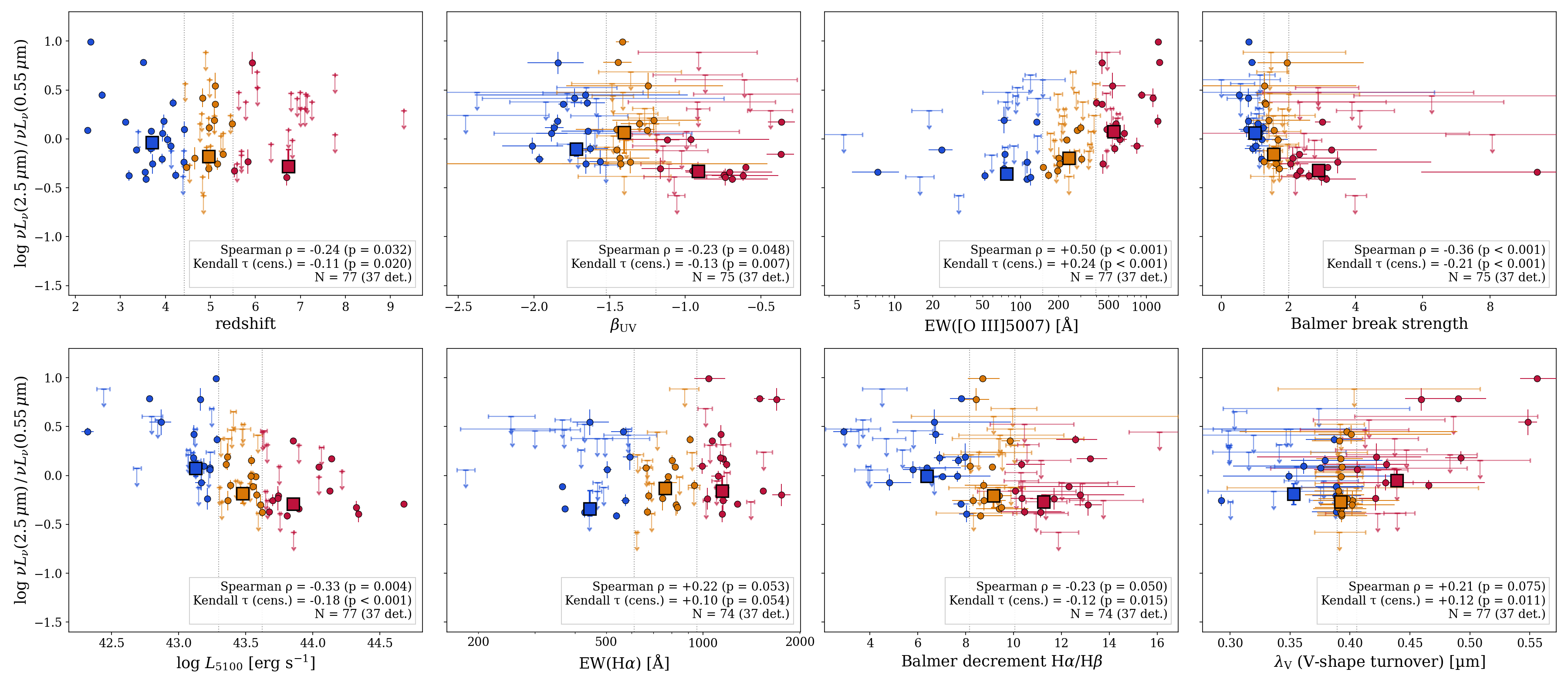}
    \caption{Per-object ratio of $\nu L_\nu$ at rest-frame $2.5\,\micron$ to that at $0.55\,\micron$, plotted against the same eight LRD properties used in Figure~\ref{fig:composite_binned}, with the same tertile boundaries and colors. Filled circles show LRDs detected at ${\rm S/N}\geq3$ at $2.5\,\micron$, while downward arrows indicate $3\sigma$ upper limits. The large squares show the median forced-flux ratio in each tertile. Each panel gives the Spearman rank coefficient based on the forced fluxes and the generalized Kendall $\tau$ treating non-detections as upper limits, together with their $p$-values and the numbers of LRDs and detections.}
    \label{fig:ratio_binned}
\end{figure*}

As Figure~\ref{fig:ratio_binned} shows, the individual measurements reinforce the trends seen in the composites. The strongest correlations are with EW([O\,\textsc{iii}]) and Balmer-break strength, for which both tests give $p<0.001$. A significant anticorrelation is also found with $L_{5100}$, with $p\lesssim0.01$. No significant correlation is found with EW(H$\alpha$).

\subsection{The primary parameter shaping the MIR SED}
\label{sec:partial_corr}

\begin{figure*}
    \includegraphics[width=1\textwidth]{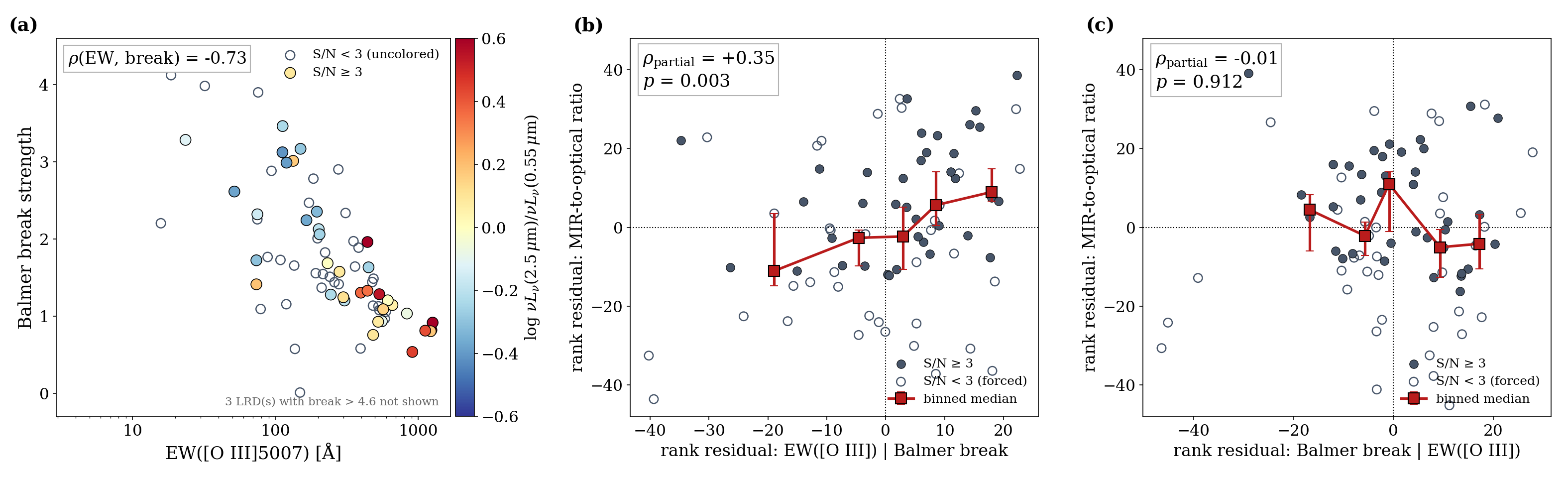}
    \caption{Example partial-correlation analysis using EW([O\,\textsc{iii}]) and Balmer-break strength. This figure illustrates the same analysis applied to all other LRD properties listed in Table~\ref{tab:partial_corr}. \textbf{(a)} EW([O\,\textsc{iii}]) versus Balmer-break strength. Filled circles show LRDs detected at ${\rm S/N}\geq3$ at rest-frame $2.5\,\micron$. Open circles show sources with ${\rm S/N}<3$. EW([O\,\textsc{iii}]) and Balmer-break strength are strongly anticorrelated. \textbf{(b)} Partial-correlation test for EW([O\,\textsc{iii}]) at fixed Balmer-break strength. ``$X\,|\,C$'' denotes the rank residual of $X$ after removing its dependence on the rank of $C$; the y-axis shows the corresponding residual of the MIR-to-optical ratio. \textbf{(c)} The reverse test, showing Balmer-break strength at fixed EW([O\,\textsc{iii}]). In panels (b) and (c), red squares show medians in quintiles of the x-axis residual, with uncertainties from 1000 bootstrap resamplings. The partial Spearman coefficient and permutation-based $p$-value are given in each panel. The MIR-to-optical ratio remains correlated with EW([O\,\textsc{iii}]) at fixed break strength, while no residual correlation with break strength is seen at fixed EW([O\,\textsc{iii}]).}
    \label{fig:partial_break}
\end{figure*}

The previous section showed that the MIR-to-optical ratio, $Y\equiv\nu L_\nu(2.5\,\micron)/\nu L_\nu(0.55\,\micron)$, correlates with several LRD properties. Those quantities, however, are also correlated with each other. For instance, LRDs with stronger [O\,\textsc{iii}] generally have weaker Balmer breaks, lower $L_{5100}$, bluer UV slopes, and lower Balmer decrements \citep[e.g.,][]{deGraaff2026}. The individual correlations therefore do not by themselves establish which property carries the most independent information about the MIR emission.  The large sample assembled in this work allows us to go beyond those one-to-one trends and test which properties retain an independent connection with the MIR emission.

We investigate this using partial rank correlations \citep{kendall1990rank}. For each property $X$ and a second property $C$, we compute the partial Spearman correlation between $Y$ and $X$ while controlling for $C$. We first replace $Y$, $X$, and $C$ by their ranks, remove from the ranks of $Y$ and $X$ their linear dependence on the rank of $C$, and then compute the Pearson correlation between the two sets of residuals. We perform each comparison in both directions: $\rho(Y,X\,|\,C)$ and $\rho(Y,C\,|\,X)$. Significance is estimated from 4000 permutations of the property values. 

\begin{table*}
\centering
\caption{Partial Spearman correlations of $Y=\nu L_\nu(2.5\,\micron)/\nu L_\nu(0.55\,\micron)$.}
\label{tab:partial_corr}
\begin{tabular}{lccccccc}
\hline
Control $C$ & $N$ & $\rho(Y,\mathrm{EW})$ & $\rho(Y,C)$ &
$\rho(Y,\mathrm{EW}\,|\,C)$ & $\rho(Y,C\,|\,\mathrm{EW})$ &
MC: EW $|$ $C$ & MC: $C$ $|$ EW \\
\hline
Balmer break & 75 & +0.49 & $-0.36$ & +0.35 (0.002) & $-0.01$ (0.90) & +0.37 [0.28, 0.44] & $-0.02$ [$-0.14$, +0.10] \\
$\log L_{5100}$ & 77 & +0.50 & $-0.33$ & +0.40 ($<0.001$) & $-0.07$ (0.55) & +0.38 [0.32, 0.44] & $-0.04$ [$-0.11$, +0.03] \\
$\beta_{\rm UV}$ & 75 & +0.49 & $-0.23$ & +0.44 ($<0.001$) & +0.01 (0.93) & +0.42 [0.35, 0.48] & $-0.01$ [$-0.11$, +0.08] \\
H$\alpha$/H$\beta$ & 74 & +0.54 & $-0.23$ & +0.51 ($<0.001$) & +0.10 (0.39) & +0.48 [0.42, 0.54] & +0.07 [$-0.02$, +0.16] \\
EW(H$\alpha$) & 74 & +0.54 & +0.22 & +0.51 ($<0.001$) & +0.10 (0.38) & +0.48 [0.42, 0.53] & +0.10 [+0.04, +0.17] \\
$z$ & 77 & +0.50 & $-0.24$ & +0.46 ($<0.001$) & $-0.12$ (0.31) & +0.43 [0.37, 0.49] & $-0.12$ [$-0.19$, $-0.05$] \\
$\rm [O\,\textsc{iii}]$/H$\beta$ & 72 & +0.53 & +0.40 & +0.40 ($<0.001$) & $-0.14$ (0.23) & +0.41 [0.33, 0.49] & $-0.15$ [$-0.25$, $-0.06$] \\
EW(H$\beta$) & 72 & +0.53 & +0.46 & +0.32 (0.009) & +0.16 (0.18) & +0.30 [0.23, 0.37] & +0.17 [+0.08, +0.25] \\
$\log L_{\rm [O\,\textsc{iii}]}$ & 77 & +0.50 & +0.24 & +0.45 ($<0.001$) & $-0.05$ (0.67) & +0.42 [0.36, 0.48] & $-0.04$ [$-0.11$, +0.03] \\
$\log L_{\rm H\alpha}$ & 74 & +0.54 & $-0.08$ & +0.54 ($<0.001$) & +0.04 (0.73) & +0.50 [0.45, 0.55] & +0.04 [$-0.03$, +0.11] \\

\hline
\end{tabular}
\tablecomments{
For each control parameter $C$, $N$ gives the number of LRDs with measurements of $Y$, EW([O\,\textsc{iii}]), and $C$. The second and third correlation columns give the ordinary Spearman coefficients $\rho(Y,\mathrm{EW})$ and $\rho(Y,C)$ measured using that same subset of $N$ objects. The next two columns give the partial Spearman correlations of $Y$ with EW([O\,\textsc{iii}]) at fixed $C$, $\rho(Y,\mathrm{EW}\mid C)$, and of $Y$ with $C$ at fixed EW([O\,\textsc{iii}]), $\rho(Y,C\mid\mathrm{EW})$. Values in parentheses are permutation-based $p$-values from 4000 realizations. The two Monte Carlo (MC) columns give the median and 16th--84th percentile range of $\rho(Y,\mathrm{EW}\mid C)$ and $\rho(Y,C\mid\mathrm{EW})$, respectively, from 1000 realizations in which the measured quantities are perturbed according to their uncertainties.
}
\end{table*}

Table~\ref{tab:partial_corr} summarizes the partial-correlation analysis. A clear asymmetry emerges when EW([O\,\textsc{iii}]) is compared with the other properties. The correlation between $Y$ and EW([O\,\textsc{iii}]) remains significant, with partial coefficients of $+0.34$ to $+0.51$ and $p\leq0.003$, regardless of which other parameter is held fixed (Balmer-break strength, $L_{5100}$, $\beta_{\rm UV}$, Balmer decrement, EW(H$\alpha$), or redshift). In the reverse tests, none of these properties retains a significant correlation with $Y$ once EW([O\,\textsc{iii}]) is fixed, with $|\rho|\lesssim0.15$ and $p\gtrsim0.3$. Figure~\ref{fig:partial_break} uses Balmer-break strength as an illustrative example. At a given Balmer-break strength, LRDs with larger EW([O\,\textsc{iii}]) still have systematically larger MIR-to-optical ratios. At fixed EW([O\,\textsc{iii}]), however, there is essentially no residual dependence on break strength.

In addition, we examine several additional spectroscopic quantities that were not included in the preceding figures (Table~\ref{tab:partial_corr}). EW([O\,\textsc{iii}]) remains significantly correlated with $Y$ at fixed EW(H$\beta$), whereas EW(H$\beta$) shows no significant residual correlation at fixed EW([O\,\textsc{iii}]). The same is true when controlling for [O\,\textsc{iii}]/H$\beta$: EW([O\,\textsc{iii}]) remains significantly correlated with $Y$, while [O\,\textsc{iii}]/H$\beta$ shows no significant residual correlation at fixed EW([O\,\textsc{iii}]).\footnote{We do not interpret [O\,\textsc{iii}]/H$\beta$ as a clean ionization diagnostic here because the PRISM spectra do not generally separate the broad and narrow components of H$\beta$.} We also examine the line luminosities. The correlation with $L_{\rm [O\,III]}$ ($\rho=+0.24$, $p=0.04$) is substantially weaker than that with EW([O\,\textsc{iii}]), while no correlation is found with $L_{\rm H\alpha}$ ($\rho=-0.08$, $p=0.51$). The correlation with EW([O\,\textsc{iii}]) remains strong when either line luminosity is held fixed, whereas neither luminosity shows a significant residual correlation at fixed EW([O\,\textsc{iii}]).

Finally, we test whether measurement uncertainties could produce this asymmetry in the partial correlation tests. In 1000 Monte Carlo realizations, each LRD property is drawn from a normal distribution matching the reported 16th--84th percentile range, while $Y$ is perturbed according to its photometric uncertainty. As the last column of Table~\ref{tab:partial_corr} shows, the median partial correlations change little: the correlation between $Y$ and EW([O\,\textsc{iii}]) at fixed $C$ remains between $+0.37$ and $+0.48$, whereas the reverse correlations remain between $-0.15$ and $+0.10$.

Taken together, these partial-correlation analyses suggest EW([O\,\textsc{iii}]) as the LRD property most closely and independently associated with the MIR-to-optical ratio. The correlations with the other spectral properties considered above largely disappear once EW([O\,\textsc{iii}]) is fixed. We stress, however, that this does not establish EW([O\,\textsc{iii}]) as the physical origin of the MIR variation, but it provides the clearest empirical link to the component responsible for the changing MIR SED.

\subsection{The MIR excess}
\label{sec:mir_excess}
The analysis above considers the total MIR SEDs of LRDs, which contain contributions from both the continuum associated with the compact red source and any additional emission emerging at longer wavelengths. To better isolate this additional component and characterize its spectral shape, we estimate the MIR excess relative to the underlying optical--near-IR continuum:
\[
E(\lambda) =
F_{\rm MIRI}(\lambda)-F_{\rm model}(\lambda)
\]
Here, $F_{\rm MIRI}$ is the forced MIRI flux in $\nu F_\nu$ and $F_{\rm model}$ is the continuum model averaged over the same bandpass. We retain the forced MIRI measurements at all signal-to-noise ratios, including non detections. Because the inferred excess depends on the continuum adopted beneath the MIRI emission, we consider three independent continuum prescriptions, detailed below.

\subsubsection{Continuum models}
\label{sec:mir_excess_models}

\paragraph{\textbf{Modified blackbody continuum}}

Following \citet{deGraaff2026}, we model the red continuum of each LRD as a single modified blackbody (MBB),
\begin{equation}
\nu F_\nu \propto \frac{\nu^{\beta+4}}{\exp(h\nu/kT)-1},
\end{equation}
fitted only redward of the Balmer-break turnover wavelength $\lambda_V$. We adopt $\lambda_V$ from \citet{deGraaff2026} for all LRDs. \citet{deGraaff2026} restricted their MBB fitting to LRDs at $z<4.5$, because the MBB typically turns over at $\sim1$--$1.5\,\micron$ in the rest frame, and at higher redshift the PRISM spectra no longer extend sufficiently far beyond the turnover to constrain the long-wavelength tail. Our MIRI photometry provides this longer-wavelength coverage, allowing us to apply the same fitting framework uniformly to all 87 LRDs.

For each source, we fit the PRISM spectrum using only wavelengths with $\lambda_{\rm rest}>\lambda_V$, with emission lines masked. We also include in the fit the HST and NIRCam photometry in bands whose blue edge lies redward of $\lambda_V$, excluding filters containing H$\alpha$, [O\,\textsc{iii}], or H$\beta$. Finally, we include the MIRI fluxes in bands with rest-frame pivot wavelength $<1.5\,\micron$. MIRI measurements at longer rest-frame wavelengths, where we search for an additional excess, are not included in the fit. The free parameters are the normalization, temperature $T$, and emissivity slope $\beta$, which we sample using \texttt{emcee} \citep{ForemanMackey2013}.

As a consistency check, 27 of our 87 LRDs at $z<4.5$ have published MBB fits from \citet{deGraaff2026}. For these sources, our refits recover nearly identical MBB peak locations: the median difference in $\log\lambda_{\rm peak}$ (this work minus \citealt{deGraaff2026}) is $+0.012$ dex with $\sigma=0.009$ dex, while the median difference in $\log T$ is $+0.027$ dex with $\sigma=0.034$ dex. The largest difference is in $\beta$: our fits remain broadly consistent with the published values but are somewhat flatter on average, with a median $\Delta\beta=-0.26$ and $\sigma=0.33$.

\paragraph{\textbf{Modified blackbody plus stellar host}}

As a second continuum prescription, we allow the optical--near-IR SED to contain both an MBB component and a stellar host. This provides a more flexible decomposition in which part of the rest-frame optical continuum can arise from stars rather than from the MBB alone.

The stellar component is generated with the FSPS stellar population synthesis code \citep{Conroy2009}. We adopt MIST isochrones \citep{Choi2016,Dotter2016}, C3K stellar spectra, a Kroupa IMF \citep{Kroupa2001}, and nebular emission \citep{Byler2017}. The grid spans delayed-$\tau$ star-formation histories with $\tau=0.03$--1 Gyr and ages from 10 Myr to 1.5 Gyr, capped by the age of the Universe at each redshift; metallicities of $\log(Z/Z_\odot)=-1$ to 0; ionization parameters of $\log U=-3$ to $-1.5$; and \citet{Calzetti2000} attenuation with $A_V=0$--4. Each model includes dust emission in energy balance, such that the stellar and nebular light absorbed by dust is re-emitted following the \citet{Draine2007} model. 

For each LRD, we fit the MBB$+$host model to the full F444W-scaled PRISM spectrum at $\lambda_{\rm rest}\geq1250$~\AA, with emission lines masked, together with our HST and NIRCam photometry. No MIRI measurements are used in this fit. We require that the $F_\lambda$ peak of the MBB lie redward of $\lambda_V$ from \citet{deGraaff2026}, thereby imposing a prior to prevent degenerate solutions in which the MBB reproduces the UV continuum.

Although our analysis does not rely on the inferred host properties, we find that the hosts are generally young and low-mass, with a median mass-weighted age of $\sim7$ Myr and a median stellar mass of $\log (M_*/M_\odot)\sim8$. These properties are broadly consistent with those found by \citet{Sun2026}, who adopted a different approach to decomposing the spectra of LRDs.

\paragraph{\textbf{Quasi-star plus stellar host}}

As a third continuum prescription, we use the quasi-star plus galaxy models of \citet{Gentile2026}. In this framework, the compact red component is represented by a quasi-star atmosphere \citep{Begelman2008} calculated self-consistently with \textsc{Cloudy} \citep{Ferland2017}, together with a host-galaxy component based on FSPS but without dust emission. \citet{Gentile2026} provide best-fitting models for the $z<6$ LRDs in the \citet{deGraaff2026} sample; such models are available for 50 of our 87 LRDs.

\subsubsection{Continuum-model excess}
\label{sec:mir_excess_models_results}

\begin{figure*}
    \includegraphics[width=1\textwidth]{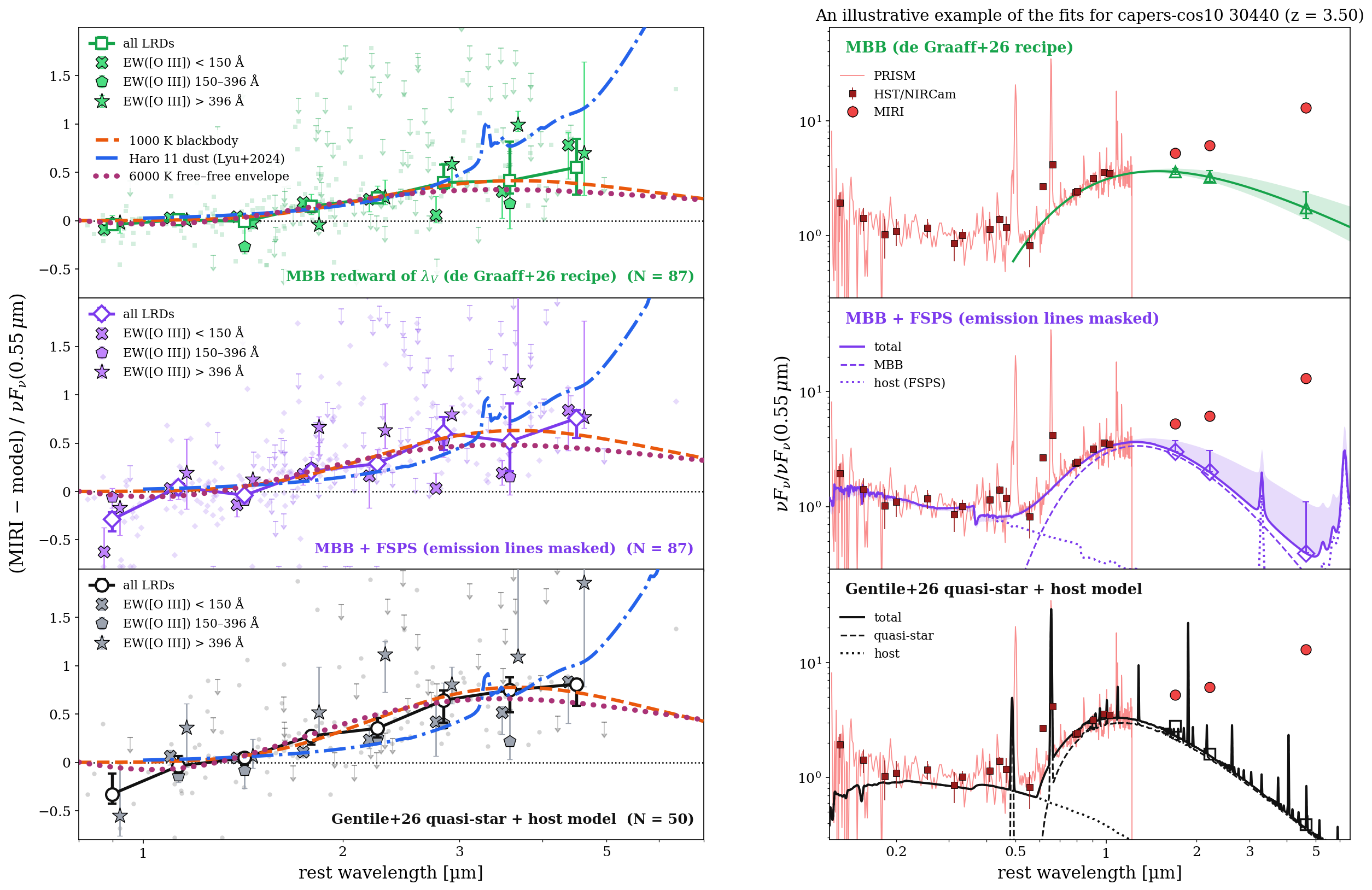}
    \caption{Mid-infrared excess of LRDs relative to three subtracted continuum models detailed in Section~\ref{sec:mir_excess_models}. \textbf{Left:} The excess as a function of rest-frame wavelength. From top to bottom, the subtracted continuum models used are the MBB model following \citet{deGraaff2026}, the MBB plus FSPS stellar-host model, and the quasi-star plus host model of \citet{Gentile2026}. Small faint symbols show individual MIRI measurements with ${\rm S/N}\geq3$, while downward arrows show nondetections at their $3\sigma$ upper limits. Large open symbols connected by lines show the median excess of the full sample. We also show the medians for the three EW([O\,\textsc{iii}]) tertiles. The orange dashed curve shows a 1000~K blackbody, the blue dash-dotted curve shows the Haro~11 dust-emission template representative of a compact and extreme low-metallicity dwarf starburst in the local Universe, and the red dotted curve shows the prediction for the free-free emission produced by a $6000$-8000~K dense envelope around the central engine, as described in Appendix~\ref{app:freefree}. \textbf{Right:} Illustrative fits for one LRD in our sample, shown in the same order as the left panels.}
    \label{fig:mirx_mod}
\end{figure*}

Figure~\ref{fig:mirx_mod} shows the median MIR excess derived with each of the three continuum prescriptions on the left, together with an illustrative example of each fit on the right. As in Section~\ref{sec:composite}, we estimate the median in each 0.1-dex rest-frame wavelength bin using the forced MIRI fluxes, including nondetections, with uncertainties estimated by bootstrap resampling of the LRDs. We also repeat the analysis using the Kaplan--Meier estimator and obtain fully consistent results. We further verify the excess through an independent image-stacking analysis presented in Appendix~\ref{app:stacking}, which also yields consistent measurements. 

Despite the different assumptions underlying the three continuum models, they yield the same qualitative behavior. The inferred excess is small at $\lambda_{\rm rest}\lesssim1.5\,\micron$ and rises toward longer wavelengths, reaching a substantial fraction of the rest-frame optical emission by $\sim3$--$5\,\micron$. The amplitude varies among the three continuum models, but a long-wavelength excess is present in all cases.

A $\sim$1000 K blackbody provides a reasonable description of the observed rise over $\sim$ 1.5--5 $\micron$. The shape is also broadly reproduced by the dust-emission template of Haro~11 \citep{Lyu2024,Rieke2025}, an extreme compact and moderately low-metallicity dwarf starburst in the local Universe, and by the free--free emission produced by a dense gaseous envelope at $T\sim6000$-8000~K (see Appendix~\ref{app:freefree} for an analytic calculation). We return to the physical interpretation of these comparisons in Section~\ref{diss:mir_origin}.

We also repeat the analysis after dividing the sample into tertiles of EW([O\,\textsc{iii}]). A clear trend is present in all three continuum prescriptions: LRDs with larger EW([O\,\textsc{iii}]) show a stronger MIR excess. The difference becomes most apparent at $\lambda_{\rm rest}\gtrsim2\,\micron$, consistent with the correlation between EW([O\,\textsc{iii}]) and the MIR-to-optical ratio found above.

\subsubsection{A model-independent differential measurement}
\label{sec:mir_excess_twins}

The excess inferred above depends on how the underlying LRD continuum is modeled. We therefore perform a complementary test that does not require assuming any continuum model. This differential approach is analogous to empirical studies of galaxy dust attenuation curves, which compare galaxies matched in their intrinsic properties while allowing one quantity to vary \citep[e.g.,][]{Calzetti2000}. Here, we identify pairs of LRDs with statistically indistinguishable optical--near-IR continua (``twins'') regardless of other properties (e.g., EW([O\,\textsc{iii}])), and directly compare their emission at longer wavelengths.

\begin{figure*}
\centering
    \includegraphics[width=0.87\textwidth]{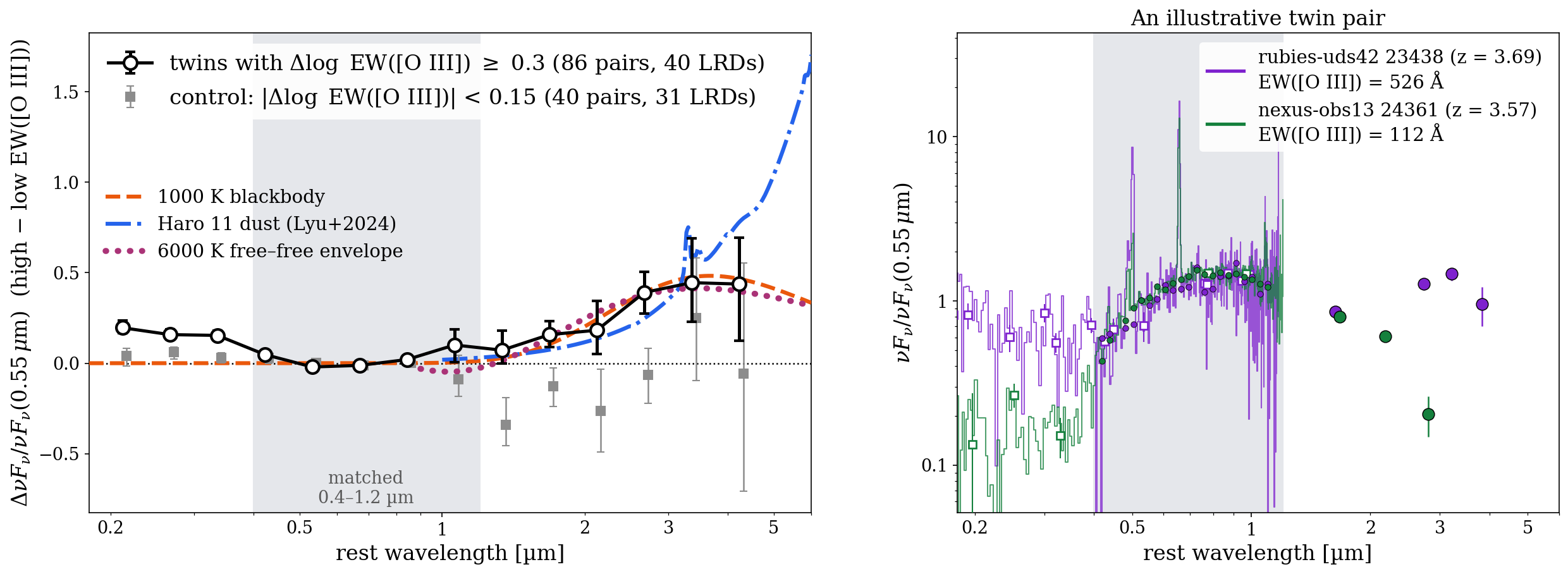}
    \caption{Model-independent differential MIR emission from twins with statistically indistinguishable continuum SED shapes over rest-frame $0.4$--$1.2\,\micron$ (see Section~\ref{sec:mir_excess_twins}). \textbf{Left:} Open circles show the median differential SED for twin pairs with $\Delta\log {\rm EW}([{\rm O\,\textsc{iii}}])\geq0.3$. Gray squares show the control sample with similar EW([O\,\textsc{iii}]). As in Figure~\ref{fig:mirx_mod}, the orange dashed curve shows a $1000$~K blackbody, the blue dash-dotted curve shows the Haro~11 dust-emission template, and the red dotted curve shows the free-free emission produced by a $6000$-8000~K dense envelope. \textbf{Right:} An illustrative twin pair. The two LRDs have nearly identical normalized SEDs over $0.4$--$1.2\,\micron$ but differ substantially at longer wavelengths, with the higher-EW([O\,\textsc{iii}]) source showing stronger MIR emission.}
    \label{fig:mirx_twins}
\end{figure*}

For each LRD, we construct a rest-frame SED from the PRISM spectrum where emission lines are masked. We normalize each spectrum at $0.55\,\micron$ and interpolate it onto a common 0.02-dex wavelength grid over rest-frame $0.4$--$1.2\,\micron$. For each pair, we retain only grid points at which both LRDs have ${\rm S/N}\geq4$. We then compute $\chi^2$ for the logarithmic flux ratio, $\log(F_i/F_j)$, relative to zero and classify the pair as twins when $p(\chi^2,n)\geq0.05$, where $n$ is the total number of grid points included in the calculation. This selection yields 288 ordered pairs with overlapping MIRI coverage, involving 42 LRDs.

To isolate the component that varies between twins, we select pairs with $\Delta\log {\rm EW}([{\rm O\,\textsc{iii}}])\geq0.3$. This leaves 83 pairs involving 40 LRDs. For each pair, we compute
\[
\Delta(\lambda)=
\frac{\nu F_\nu({\rm high\ EW})-\nu F_\nu({\rm low\ EW})}
{\nu F_\nu(0.55\,\micron)}.
\] 
Because individual LRDs can appear in multiple pairs, we estimate the uncertainties with a cluster bootstrap in which the high-EW LRDs are resampled and all pairs associated with each selected LRD are kept together. We additionally perturb the flux measurements according to their uncertainties in each realization. As a control, we apply the same procedure to 40 twin pairs involving 31 LRDs with similar EW([O\,\textsc{iii}]), i.e., $|\Delta\log {\rm EW}([{\rm O\,\textsc{iii}}])|<0.15$.

The left panel of Figure~\ref{fig:mirx_twins} shows the resulting differential SED for the twin samples, while the right panel shows an illustrative twin pair. Within the $0.4$--$1.2\,\micron$ interval used to define the twins, the difference is consistent with zero, as required by the matching. Redward of $1.5\,\micron$, however, the higher-EW LRDs become systematically brighter: the differential emission rises from $\Delta\simeq0.16$ at $1.5\,\micron$ to $\simeq0.4$--0.6 at $2.5$--$4\,\micron$. In contrast, the control pairs show no comparable long-wavelength rise. The higher-EW twins are also modestly brighter in the rest-frame UV, consistent with earlier findings in Section \ref{sec:composite_binned}.

The differential MIR emission has a shape broadly consistent with the excess inferred from the continuum-model analysis above. A $\sim1000$~K blackbody, the Haro~11 dust-emission template, and the free--free emission produced by a dense $\sim6000$-8000~K envelope around the central engine all provide broadly similar descriptions of the observed rise over the wavelength range currently sampled. The model-independent twin analysis therefore recovers the same qualitative MIR excess as the continuum-subtraction analysis in Section~\ref{sec:mir_excess_models}.

\section{Discussion}\label{sec:discussion}

To summarize, although the three continuum prescriptions considered in Section~\ref{sec:mir_excess_models} yield somewhat different residual amplitudes, all three require additional emission at $\sim1.5$--$5\,\micron$ (Section~\ref{sec:mir_excess_models_results}), and the direct MIRI image stacks recover the same rising long-wavelength behavior and its dependence on EW([O\,\textsc{iii}]) (Appendix~\ref{app:stacking}). In addition, the twin analysis presented in Section~\ref{sec:mir_excess_twins} reaches the same conclusion without adopting any continuum model: LRDs with statistically indistinguishable $0.4$--$1.2\,\micron$ SEDs can differ substantially at longer wavelengths, with stronger MIR emission in sources with larger EW([O\,\textsc{iii}]). Taken together, these results consistently point to the need for an additional emission component beyond what can be accounted for by extrapolating the shorter-wavelength LRD continuum, i.e., the excess MIR emission. We discuss its possible physical origins in the following sections.

\subsection{The Origin of the Excess MIR Emission in LRDs}
\label{diss:mir_origin}

The spectral shape provides the first clue to the origin of this component. The rising continuum from $\sim1.5\,\micron$ toward $\sim3$--$5\,\micron$ cannot be explained by ordinary stellar photospheric or nebular emission. Our MBB+FSPS fit also leaves a substantial excess in this wavelength range, indicating that the additional emission cannot be accounted for by the stellar host and its associated dust emission when adopting the dust emission templates of \citet{Draine2007} under the assumption of energy balance.

\subsubsection{Hot dust around the compact source}

A $\sim1000$~K blackbody provides a simple description of the observed rising MIR SED. By itself, this does not identify the emitting material, but suggests that the excess could arise from thermal emission with a characteristic temperature of order 1000~K. One plausible origin is hot dust. Temperatures of $\sim1000$--$1500$~K approach the sublimation regime of astrophysical dust grains \citep[e.g.,][]{Swain2003,Kishimoto2013} and are commonly associated with the innermost dusty regions surrounding luminous accreting black holes, where grains are heated directly by the central engine \citep[e.g.,][]{Barvainis1987,Krolik1988,Pier1992,Nenkova2008,Hickox2018,Lacy2020,Lyu2022}. In this interpretation, the MIR excess could trace hot dust located close to a compact central engine in LRDs. We stress, however, that the current data do not establish either a thermal origin or a precise dust temperature. Most LRDs are not sampled beyond rest-frame $\sim4$--$5\,\micron$, and we do not yet observe the turnover of the excess. We therefore regard $\sim1000$~K as a characteristic temperature suggested by a blackbody parameterization, rather than a measurement of the physical dust temperature.

\subsubsection{Compact low-metallicity star formation}

Rising MIR emission does not by itself require an AGN. Low-metallicity star-forming galaxies can exhibit unusually warm infrared SEDs and enhanced MIR emission, likely reflecting the harder radiation fields and compact star-forming environments common in such systems \citep[e.g.,][]{Engelbracht2008,DeRossi2018,sturm2025}. Haro~11 provides one such example in the nearby Universe. It is a low-metallicity, compact starburst containing numerous young massive clusters, and its infrared SED is unusually warm compared with those of typical star-forming galaxies \citep{Adamo2010,Cormier2012}. Detailed modeling of its ISM requires warm dust in close proximity to the young stellar population \citep{Cormier2012}.  \citet{Rieke2025} propose that Haro~11 provides an approximate limiting case for the MIR emission of purely star-forming dwarf galaxies. Its ability to fit the hot dust spectrum is thus an existence proof, but not a highly plausible one since it is in the 99th percentile  among local dwarfs in high dust temperature \citep[e.g.,][]{Hainline2016,Rieke2025}. Similarly, one would expect a strong far-infrared SED from a star-forming region. Far-infrared and millimeter observations therefore provide an important test, although existing constraints remain relatively limited. LRDs have generally remained undetected in the dust continuum, both individually and in stacks at these wavelengths \citep{Williams2024,Labbe2025,Setton2025,Akins2025,Casey2025}, with a very small number of exceptions \citep[e.g.,][]{Barro2026}.

A few well-observed LRDs provide a valuable further test. Three LRDs in our sample have particularly deep ALMA continuum observations: A2744-45924, UDS-40579 (RUBIES-BLAGN-1), and COSMOS-22144. \citet{Setton2025} place strong ALMA constraints on A2744-45924 and UDS-40579, finding little evidence for a luminous cold-dust component; additional ALMA measurements of these sources are presented by \citet{Akins2025}, while COSMOS-22144 is included in \citet{Casey2025}. For these three objects, we scale the Haro~11 dust template to the measured MIR excess and predict the corresponding ALMA continuum emission. At the depths of the existing observations, the scaled Haro~11 SEDs would have been detected at approximately $7\sigma$, $15\sigma$, and $4\sigma$ for A2744-45924, UDS-40579, and COSMOS-22144, respectively, yet none is detected. These cases suggest that a Haro~11-like component cannot dominate the MIR excess in these three LRDs, which are among the most luminous known.

Stacking provides a complementary constraint on the FIR emission from more typical LRDs. \citet{Casey2025} find a mean 1.3~mm flux density of only $2.1\pm2.9\,\mu$Jy for 60 COSMOS-Web LRDs, corresponding to a $3\sigma$ upper limit of $10.8\,\mu$Jy. For comparison, scaling a Haro~11-like SED to the MIR excesses measured in our sample predicts typical 1.3~mm flux densities of order $\sim50\,\mu$Jy, substantially above this stacked limit. However, this comparison should be interpreted cautiously because the two LRD samples are selected differently: the \citet{Casey2025} targets are photometrically selected and need not satisfy the same criteria as the \citet{deGraaff2026} sample. Nevertheless, the low stacked 1.3~mm flux suggests that dust associated with low-metallicity starbursting dwarfs is unlikely to dominate the MIR emission of the typical LRD population.

\subsubsection{Comparison with [O\,\textsc{iii}]-matched galaxies}
\label{diss:oiii_control}

We further examine whether galaxies with similar [O\,\textsc{iii}] emission but without the characteristic LRD SED exhibit a similar MIR excess. We construct control samples of non-LRD galaxies matched in [O\,\textsc{iii}] emission and redshift, following an approach similar to that of \citet[see their Section~4.2]{Sun2026}. We draw galaxies from the DJA v4.4 NIRSpec/PRISM release \citep{Heintz2025,deGraaff2025}, requiring coverage by the same MIRI mosaics as the LRDs (Figure~\ref{fig:fields}). The parent sample contains 4662 galaxies at $2.3<z<9.3$ with [O\,\textsc{iii}] detected at S/N $>3$. We exclude galaxies with LRD-like SEDs, defined by a red rest-frame optical continuum ($\beta_{\rm opt}>0$) together with either a bluer UV continuum ($\beta_{\rm UV}<\beta_{\rm opt}-0.5$) or compact F444W morphology ($r_{50}<0.1''$). For each LRD, we select up to five controls without replacement, requiring $|\Delta\log{\rm EW}_0({\rm [O\,\textsc{iii}]})|\leq0.10$ and $|\Delta z|\leq0.3$, yielding 332 controls. 

Because the [O\,\textsc{iii}] equivalent width depends on the underlying continuum, which can differ substantially between LRDs and normal galaxies, we construct two additional control samples. The first is matched in [O\,\textsc{iii}] luminosity ($|\Delta\log L_{\rm [O\,III]}|\leq0.15$) and redshift. This yields 388 controls, whose [O\,\textsc{iii}] equivalent widths are approximately 0.4\,dex higher than those of the LRDs. The second is matched in redshift and in the [O\,\textsc{iii}] equivalent width of the LRDs measured relative to the stellar continuum \textit{alone}, $\mathrm{EW_0([O\,\textsc{iii}])}/f_\star(5007\,\textrm{\AA})$, where $f_\star$ is the fraction of the MBB+FSPS model continuum at 5007\,\AA\ contributed by the stellar component (Section~\ref{sec:mir_excess_models}). The median $f_\star$ is 0.37, so the MBB-subtracted equivalent width of an individual LRD exceeds its observed value by a median of 0.43\,dex, and the median equivalent width of the sample increases from $\approx220$\,\AA\ to $\approx840$\,\AA. This is comparable to the difference found by \citet{Sun2026}. Applying the same matching criteria yields 372 controls for 75 LRDs. Repeating this matching with $f_\star$ taken from the quasi-star decompositions of \citet{Gentile2026}, where available, does not change any of our conclusions.

We fit the HST and NIRCam photometry of each control galaxy with FSPS, including stellar and nebular emission and dust emission following \citet{Draine2007} under energy balance. The fits reproduce the photometry well, with a median reduced $\chi^2\approx1.0$. The MIRI photometry is excluded from the fits, allowing us to compare the observed MIR emission with predictions based on shorter-wavelength data.

\begin{figure*}
    \includegraphics[width=1\textwidth]{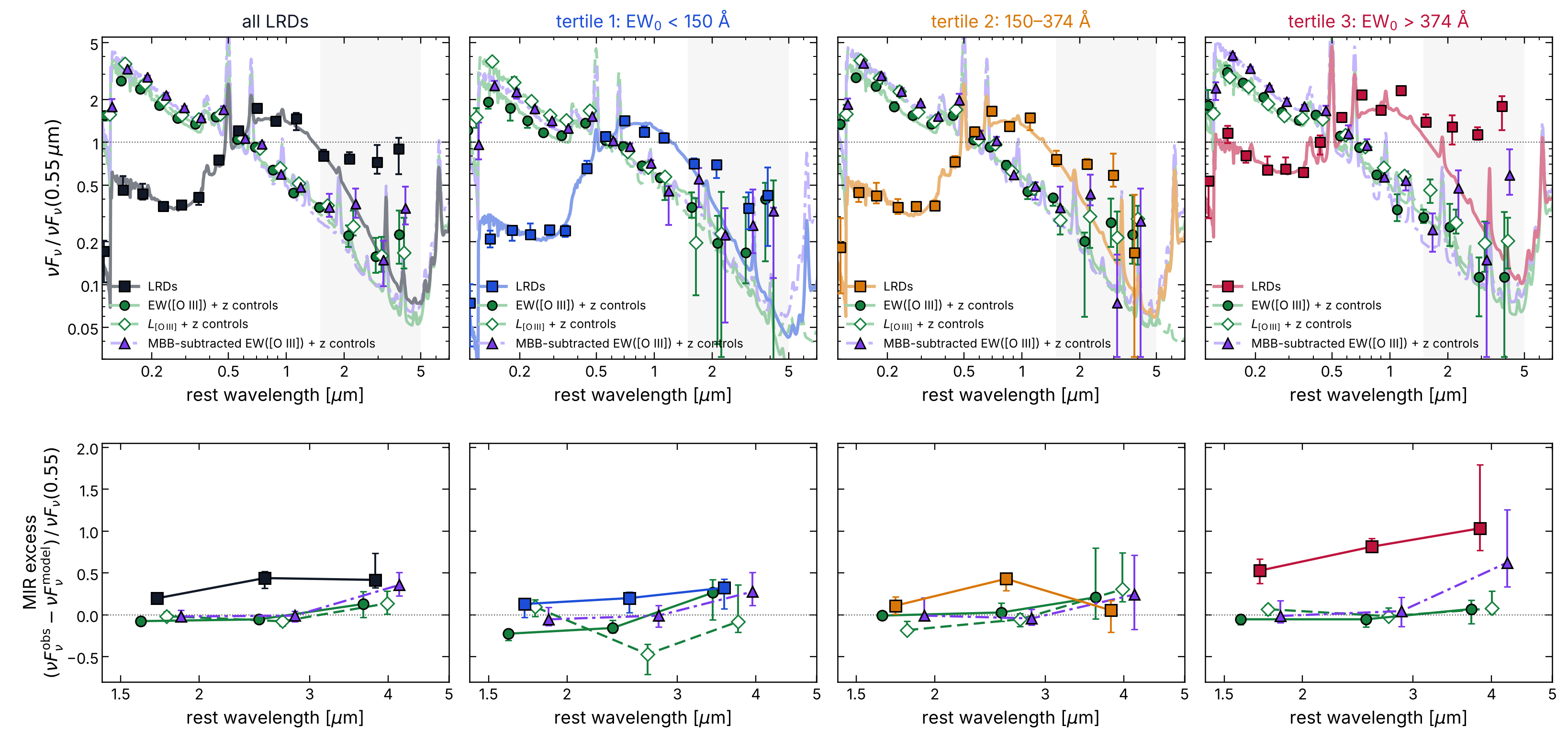}
    \caption{Comparison of the LRDs with non-LRD galaxies matched in [O\,\textsc{iii}] emission and redshift. Columns show the full sample and three tertiles of LRD EW([O\,\textsc{iii}]). \textbf{Top:} Composite SEDs. Squares show the LRDs. Filled green circles and open green diamonds show the controls matched in observed [O\,\textsc{iii}] equivalent width and luminosity, respectively. Filled purple triangles show the controls matched in the MBB-subtracted [O\,\textsc{iii}] equivalent width of the LRDs, $\mathrm{EW_0([O\,\textsc{iii}])}/f_\star(5007\,\textrm{\AA})$, where $f_\star$ is the fractional contribution from the stellar component at 5007\,\AA. Symbols give the median fluxes, with error bars indicating the bootstrap 16th–84th percentile ranges. Curves show the median best-fit MBB+FSPS models for the LRDs and FSPS models for the controls, including nebular emission and dust emission following \citet{Draine2007} under energy balance. \textbf{Bottom:} Median MIR excess, with error bars indicating the bootstrap 16th–84th percentile ranges.}
    \label{fig:control_sed}
\end{figure*}

Figure~\ref{fig:control_sed} compares the composite SEDs of the LRDs and controls for the full sample and in tertiles of LRD EW([O\,\textsc{iii}]). Unlike the LRDs, the controls in all three control samples exhibit blue UV-to-optical continua without the steep red optical rise. At rest-frame $\sim$1.5--5\,\micron, their MIRI fluxes are consistent with the FSPS predictions, including the dust emission expected under energy balance, and their median MIR excesses are overall consistent with zero across the EW([O\,\textsc{iii}]) range. By comparison, the excesses of the LRDs above their MBB+FSPS models are $+0.20$, $+0.44$, and $+0.42$ in the full sample, increasing to $+0.53$, $+0.81$, and $+1.03$ in the highest-EW tertile. 
Thus, galaxies with [O\,\textsc{iii}] emission comparable to that of the LRDs, whether matched in observed equivalent width, in luminosity, or in equivalent width relative to their stellar continuum, do not exhibit the same MIR excess, and the increase in excess with EW([O\,\textsc{iii}]) is not observed in the controls. The correlation identified in the LRDs therefore cannot be explained simply by the behavior of dust emission in ordinary galaxies with similarly strong nebular lines. Together with the Haro~11 comparison and the ALMA constraints above, this result further limits the star-formation scenarios that could explain the observed MIR emission.

\subsubsection{Free--free emission from a dense envelope}

The excess could also arise from free--free emission from dense gas surrounding the central engine. Dense gaseous environments around accreting black holes have recently been proposed for LRDs \citep{Naidu2026FF,Tanaka2026}. The observed excess rises approximately as $\nu F_\nu\propto\lambda^{1.6\pm0.7}$ over rest-frame $\sim1.5$--$3.5\,\micron$, as measured from the model-independent twin difference spectrum (Figure~\ref{fig:mirx_twins}). This behavior is difficult to reproduce with free--free emission from ordinary ionized gas. For $T\sim10^4$~K, or hotter gas, optically thin free--free emission is much bluer; in the long-wavelength limit, $F_\nu\propto\nu^{-0.1}$, corresponding to $\nu F_\nu\propto\lambda^{-0.9}$. Free--free self-absorption does not resolve this discrepancy. A homogeneous (e.g., a uniform slab) optically thick source approaches the Rayleigh--Jeans limit, $\nu F_\nu\propto\lambda^{-3}$, while an extended ionized envelope with $n_e\propto r^{-2}$ gives a flatter but still declining spectrum, $\nu F_\nu\propto\lambda^{-1.6}$ \citep{Wright1975}.

A cooler and substantially denser envelope behaves differently. We consider a simple model in which an opaque pseudo-photosphere of radius $R_0$ and temperature $T$ is surrounded by an isothermal ionized envelope with a radial density profile

\begin{equation}
n_e(r)=n_{e,0}\left(\frac{r}{R_0}\right)^{-q},\qquad r>R_0
\end{equation}
The free--free optical depth then decreases with projected radius, i.e. impact parameter $p$, as $\tau_\nu(p)\propto p^{-(2q-1)}$. Because the free--free opacity increases toward longer wavelengths, the radius at which $\tau_{\rm ff}\sim1$, and hence the effective emitting area of the envelope, also increases. Integrating over the projected source gives
\begin{equation}
F_\nu =
\frac{1}{D^2}
\left[
\pi R_0^2 B_\nu(T)
+
\int_{R_0}^{\infty}
2\pi p\,B_\nu(T)
\left(1-e^{-\tau_\nu(p)}\right)\,dp
\right],
\label{eq}
\end{equation}
where the first term represents the pseudo-photosphere and the second the free--free contribution from the surrounding envelope. A cartoon illustration, the detailed radiative-transfer derivation of Equation~(\ref{eq}) and the density requirements for such an envelope are presented in Appendix~\ref{app:freefree}.

\begin{figure*}
\centering
\includegraphics[width=0.87\textwidth]{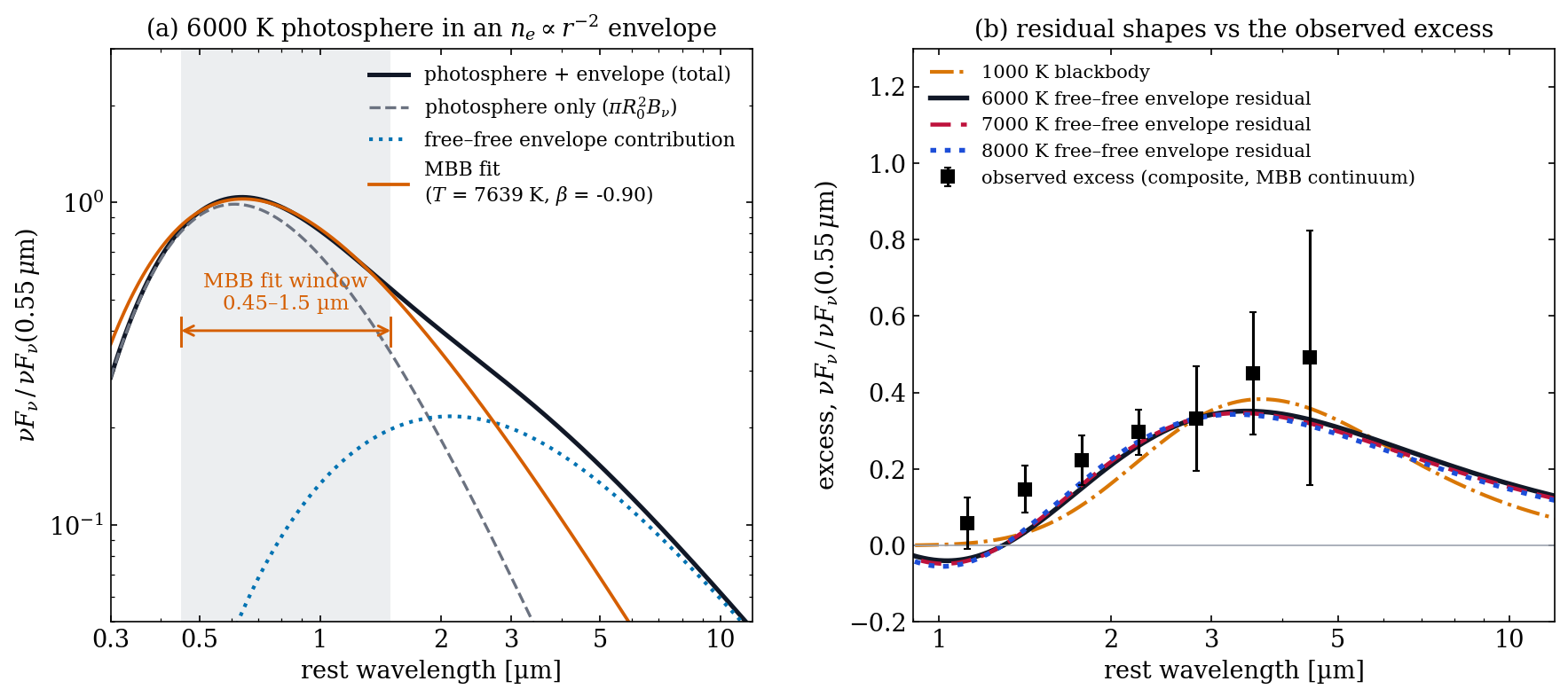}
\caption{Illustration of how free--free emission from a dense envelope can produce a rising MIR residual after subtraction of a modified-blackbody (MBB) continuum. \textbf{(a)} Model spectrum of a $6000$ K pseudo-photosphere embedded in an isothermal envelope with $n_e\propto r^{-2}$ (black). The envelope normalization is chosen such that the outward free--free optical depth from the photospheric radius is $\tau_{\rm ff}=1$ at $2.4\,\micron$. The gray dashed and blue dotted curves show the photospheric and envelope contributions, respectively. The orange curve shows an MBB fitted over rest-frame $0.45$--$1.5\,\micron$,  analogous to the wavelength range used for the continuum fits in this work (Section~\ref{sec:mir_excess}). Within this range, the MBB absorbs part of the envelope contribution through changes in its fitted temperature and emissivity index ($T=6076$ K, $\beta=-0.91$). At longer wavelengths, the MBB declines more rapidly than the envelope contribution, leaving a positive residual that rises into the MIR. \textbf{(b)} Resulting residual shapes for envelope temperatures of $6000$ K (black), $7000$ K (red) and $8000$ K (blue) compared with a $1000$ K blackbody (orange dash-dotted) and the observed composite excess relative to the MBB continuum (black squares).}
\label{fig:ffmbb}
\end{figure*}

To compare this model of free--free emission directly with the measured MIR excess, we treat the model spectrum in the same way as Section~\ref{sec:mir_excess}. We fit its optical--near-IR continuum over rest-frame $0.45$--$1.5\,\micron$ with an MBB and subtract the fitted continuum. Figure~\ref{fig:ffmbb} illustrates the result. For a representative $T=6000$-8000~K, $q=2$ envelope, the envelope contribution is modest over the fitting interval and is largely absorbed into the fitted continuum. At longer wavelengths, however, the envelope contribution declines more slowly than the fitted MBB, leaving a positive residual that rises into the MIR. Importantly, the resulting residual closely reproduces the observed rise below rest-frame $\sim5\,\micron$. Thus, free--free emission from warm, dense coronal gas is similar to the $\sim1000$~K blackbody-like thermal  emission from dust over the wavelength range accessible to MIRI. The current data cannot discriminate between these two scenarios. In addition, a remaining uncertainty is how such a dense envelope is maintained at the required temperature, since the heating source is not yet established (Appendix~\ref{app:ff_heating}).\\

Taken together, the observed $1.5$--$5\,\micron$ excess is consistent with a thermal component with a characteristic temperature of order $1000$~K, for which hot dust close to a compact central engine is one plausible interpretation. Compact, low-metallicity star formation remains an alternative, but a much less plausible one given the faint ALMA limits. Free--free emission from a dense, $T\sim6000$-8000~K envelope around the central engine provides another viable explanation  over the wavelength range currently sampled. The present data do not uniquely distinguish among these possibilities.

\subsection{What links the MIR excess to [O\,\textsc{iii}]?}
\label{diss:link_to_oiii}

Broadly speaking, an LRD can be considered as consisting of two main parts: the host galaxy and the central engine. To interpret the observed connection between the MIR excess and [O\,\textsc{iii}], we should consider two possibilities: either the two emission components arise from the same physical region, or they originate from different regions but are linked through some common physical property. We first examine where each emission is most likely to arise.

Star formation is unlikely to dominate the MIR emission. Non-LRD galaxies with similarly strong [O\,\textsc{iii}] do not show the same excess (Section~\ref{diss:oiii_control}), and a Haro~11-like component scaled to the observed MIR emission would exceed the existing ALMA limits for several well-observed LRDs (Section~\ref{diss:mir_origin}). If the MIR excess instead arises close to the central engine, the two most likely scenarios are that it either arises from hot dust directly heated by the AGN or it consists of free--free emission originating in a dense envelope surrounding the central engine.

We have seen that the MIR luminosity, $\nu L_\nu(2.5\,\micron)$, increases with H$\alpha$ luminosity (Spearman $\rho=+0.53$), which suggests that the overall MIR luminosity is closely linked to the compact source or to material directly associated with it, likely powered by the same source of energy. This is not in conflict with the lack of a correlation between the MIR-to-optical ratio, $Y=\nu L_\nu(2.5\,\micron)/\nu L_\nu(0.55\,\micron)$, and EW(H$\alpha$) (Table~\ref{tab:partial_corr}). The former compares the absolute luminosities of the MIR and H$\alpha$ emission, whereas the latter compares their strengths relative to the underlying continuum.

In contrast, the [O\,\textsc{iii}] emission appears to arise from much larger physical scales. Spatially resolved observations of individual LRDs show compact red cores with broad lines embedded within more extended, blue components that emit narrow lines (e.g., \citealt{JiZ_204851,Ishikawa2026}). Y. Sun et al. (in preparation) analyzed a larger sample of more than 80 LRDs with NIRCam medium-band images. This sample largely overlaps with the sample discussed here, and they found that the [O\,\textsc{iii}] emission is significantly more extended than the compact optical continuum and H$\alpha$, and also that its size correlates tightly with the rest-frame UV size but only weakly with $L_{\rm [O\,III]}$. This differs from the behavior of AGN extended narrow-line regions, whose sizes generally increase with $L_{\rm [O\,III]}$ across Seyferts and quasars (e.g., \citealt{Bennert2002,Greene2011,Liu2013,Husemann2014,Hainline2014,Sun2017,Chen2019,Lebowitz2026}).

\begin{figure*}
\centering
    \includegraphics[width=0.77\textwidth]{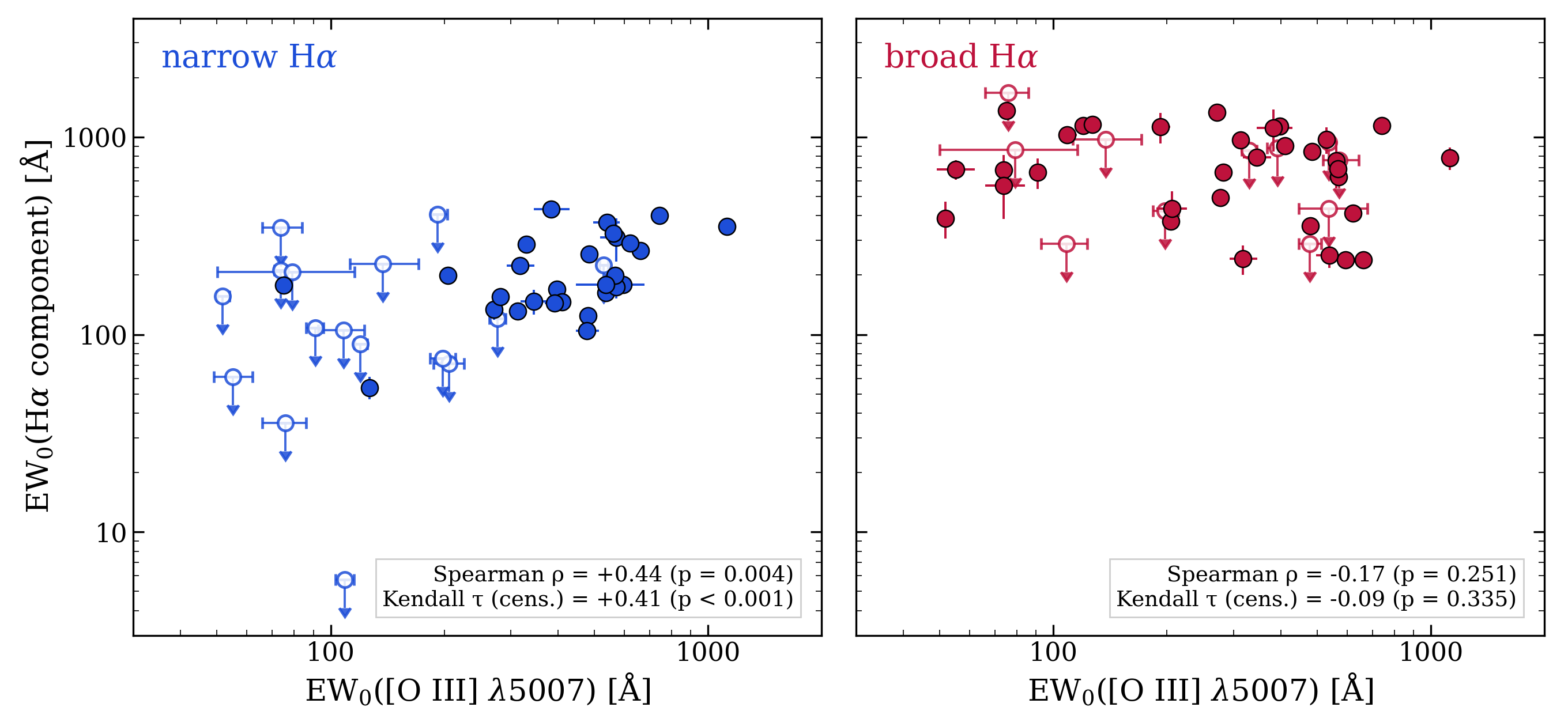}
    \caption{Relation between the equivalent width of [O\,\textsc{iii}] and those of the narrow (left panel) and broad (right panel) components of H$\alpha$ for the LRDs with usable NIRSpec grating spectra.}
    \label{fig:o3_ha_ew}
\end{figure*}

\begin{figure}
    \centering
    \includegraphics[width=0.97\linewidth]{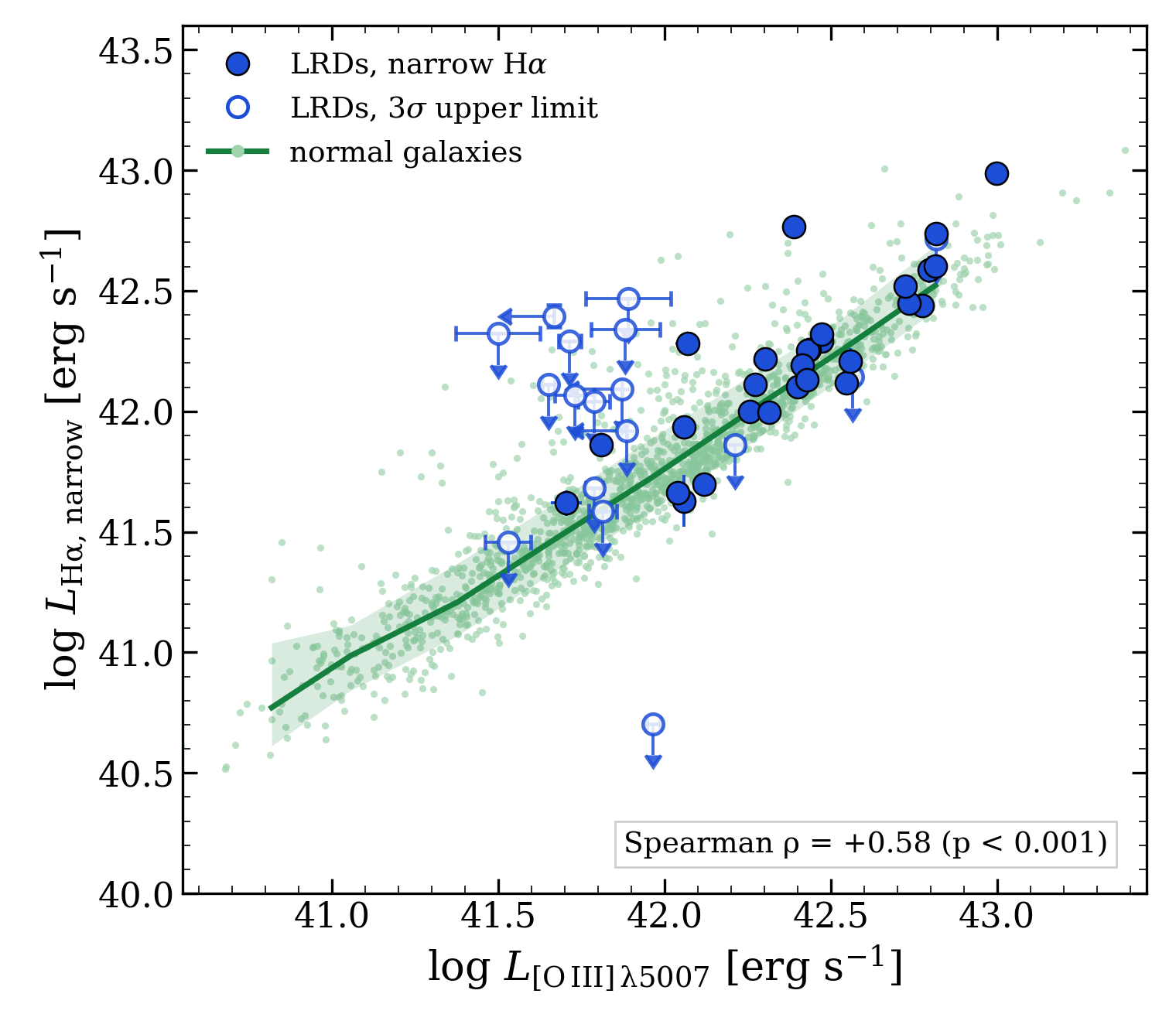}
    \caption{Narrow H$\alpha$ luminosity as a function of [O\,\textsc{iii}] luminosity for the LRDs with usable NIRSpec grating spectra, compared with non-LRD galaxies. Green points show 1540 non-LRD galaxies at $2.3<z<7.3$ with H$\alpha$ and [O\,\textsc{iii}] detected at S/N $\geq3$ in NIRSpec grating spectra from the DJA; the green line and shaded band show their running median and 16th--84th percentile range.}
    \label{fig:lha_lo3}
\end{figure}

Spectroscopic evidence also points in the direction that the [O\,\textsc{iii}] emission arises from  spatial scales that are much larger than the central engine. The PRISM spectra used in our main analysis cannot separate the narrow and broad components of the Balmer lines. However, 45 of the 146 LRDs in the compilation of \citet{deGraaff2026} now have NIRSpec medium- or high-resolution grating spectra in the DJA covering both [O\,\textsc{iii}] and H$\alpha$. We have decomposed H$\alpha$ into narrow and broad components for this subsample (Appendix~\ref{app:grating}) and tested which component is more closely connected to [O\,\textsc{iii}]. As shown in Figure~\ref{fig:o3_ha_ew}, EW([O\,\textsc{iii}]) strongly correlates with the equivalent width of the narrow H$\alpha$ component, but not with that of the broad component. The same behavior is seen for the line luminosities. Moreover, the narrow H$\alpha$ and [O\,\textsc{iii}] luminosities of the LRDs follow the relation defined by non-LRD galaxies with grating spectra (Figure~\ref{fig:lha_lo3}).

We note, however, that these results do not, by themselves, uniquely identify the ionizing source. At these redshifts, [O\,\textsc{iii}]/H$\alpha$ does not clearly separate star-forming galaxies from type II AGNs because the two populations overlap substantially at low metallicity (e.g., \citealt{Scholtz2025}), and radiation from a compact accreting source could still ionize gas distributed throughout the host. What the morphological and spectroscopic evidence instead indicates is that the narrow-line emission of [O\,\textsc{iii}] and H$\alpha$ are both associated with the same extended gas rather than the compact broad-line source. The MIR excess and [O\,\textsc{iii}] emission therefore likely arise on very different physical scales, with the former associated with material close to the central engine and the latter with narrow-line gas on host scales, raising the question of why they are tightly correlated.

Across the sample with grating spectroscopy, the narrow component contributes a median of only 20\% of the total H$\alpha$ flux. The PRISM-derived EW(H$\alpha$) therefore mainly reflects the broad-line emission relative to the continuum. As discussed in Section~\ref{sec:partial_corr}, $Y$ shows no significant correlation with EW(H$\alpha$). This suggests that the relative MIR output does not simply track the strength of broad H$\alpha$ relative to the underlying continuum. Instead, it may reflect the properties of the gas that surrounds the compact source. For hot dust, this would correspond to the dust covering factor; for free--free radiation, to the emission measure of the dense envelope. Whether the MIR emission itself is more closely associated with the narrow or broad H$\alpha$ component cannot yet be established: among the 27 LRDs with both  grating spectroscopy and MIRI coverage, the two correlations are statistically indistinguishable. More fundamentally, the key remaining question is what connects the material surrounding the compact source, which regulates the relative MIR strength, to the [O\,\textsc{iii}]-emitting gas on host scales.

We consider two possible directions for this connection. In the first, the compact source acts on the host. If radiation escapes from the dense gas surrounding the compact source, as in recent unification models of LRDs and little blue dots \citep{Madau2026,MadauMaiolino2026a,MadauMaiolino2026b}, it could both heat the dust outside this gas and photoionize the gas distributed inside the host, so that the MIR excess and EW([O\,\textsc{iii}]) increase together with the escaping fraction. The simplest version of this picture would resemble an AGN narrow-line region. However, as mentioned earlier, Y. Sun et al. (in preparation) find that the [O\,\textsc{iii}] size correlates strongly with the UV size but only weakly with $L_{\rm [O\,III]}$, and at the same time our grating analysis shows that [O\,\textsc{iii}] follows the narrow rather than the broad H$\alpha$ component in tension with the NLR interpretation. The connection with the MIR excess is also less direct if this is dominated by free--free emission, since in that case the excess depends on the dense envelope itself rather than directly on the escaping radiation from the center. We therefore do not favor this interpretation, although it cannot be, strictly speaking, ruled out because the extent of the ionized gas may be set by the gas distribution in the host and the broad-line emission along our line of sight may not trace radiation escaping in other directions.

A second possibility is that physical mechanisms, e.g., feedback from star formation, in the host also somehow regulate the material around the compact source, or that both respond to some common underlying mechanism, e.g., the gas supply. A gas-rich host with more recent star formation would naturally show stronger narrow lines and a bluer UV continuum. The same gas supply could also feed the circumnuclear region, increasing either the amount of dust around the compact source or the emission measure of the dense envelope. In this picture, the MIR excess and [O\,\textsc{iii}] do not need to be powered by the same radiation, and the argument still applies whether the excess is produced by hot dust or free--free emission. It is also consistent with the weaker Balmer break seen in LRDs with stronger MIR emission, since a larger host contribution would dilute the break. The current evidence is therefore more consistent with this picture, although it does not prove it.

Another possibility is that the observed trends reflect the evolutionary sequence of both host and the central engine, and the time scales of this joint evolution are comparable. In the quasi-star model of \citet{Begelman2026}, the black hole is embedded in a massive envelope that survives as an LRD for only $\approx 100$ Myr, and strong [O\,\textsc{iii}] emission associated with recent star formation would also fade on a comparable time scale, e.g.  several $\sim10$~Myr, once star formation starts to decline. The super-Eddington, advection accretion AGN model 
\citep{Madau2026,MadauMaiolino2026a,MadauMaiolino2026b} could also evolve into a more traditional AGN on comparable time scales. The MIR excess and [O\,\textsc{iii}] emission could therefore change together as the two sub-systems evolve, independently but over similar time scales. In this picture, MIR-bright LRDs with strong [O\,\textsc{iii}] would be seen during an earlier phase, while MIR-faint LRDs with weaker [O\,\textsc{iii}] would be observed during later evolutionary phases. 

Another mechanism that can plausibly link the [O\,\textsc{iii}] and MIR luminosity could be gas accretion from outside the system. This gas would feed star formation in the host and increase the emissivity of the MIR-emitting gas in the nucleus, as mentioned above. In this picture, MIR-bright LRDs with strong [O\,\textsc{iii}] would be observed at later times, while those with fainter MIR and [O\,\textsc{iii}] would be observed earlier in their evolution.

These interpretations clearly are speculative at this time, and several aspects remain uncertain. For example, in the case of the quasi star we do not know what energizes the putative free-free gas surrounding the central engine and how it is heated to $\approx 6000$-8000 K or possibly more (Appendix~\ref{app:ff_heating}), since the source of power cannot be the colder quasi-thermal radiation from the engine, and other mechanisms would be required, e.g., magnetic fields. These could plausibly be produced either around the central BH or in the saturated convective region of the quasi star of \citet{Begelman2026}. Similar mechanisms and how they evolve as the central engine evolves, either the quasi-star or the AGN-like one, need to be explored in detail with dedicated models in future work and, again, remain speculative at this time. Besides, probably other evolutionary sequences also are possible. We searched for an age difference using the MBB+FSPS fits and, independently, fits to the UV continuum after subtracting the quasi-star component of \citet{Gentile2026}. Neither shows a clear difference between LRDs with stronger and weaker MIR excesses, although the inferred ages are only weakly constrained and the SED modeling may not resolve differences on $\sim10$~Myr timescales.

Finally, throughout this discussion, we have treated LRDs as a single physical class of sources \citep{deGraaff2026}. This does not necessarily mean that all LRDs share the same physical properties or even the same origin. Different objects may contain different relative contributions from black-hole accretion, star formation, and obscuration, and more than one physical pathway may produce an LRD-like SED. The more robust conclusion from the present work is that whatever regulates the strength of the narrow-line emission from the spatial scales of the host is also connected to the strength of the MIR-emitting component around the compact source.

\section{Conclusions}
\label{sec:conclusions}

We have studied the rest-frame near- and mid-infrared emission of 87 spectroscopically confirmed LRDs from the sample of \citet{deGraaff2026}, using all publicly available JWST/MIRI imaging as of October 2026 together with NIRSpec/PRISM spectroscopy and shorter-wavelength imaging. Our analysis characterizes both the typical infrared SED of LRDs and the substantial variation in their MIR SED shapes across the population. Our main conclusions are as follows.

\begin{itemize}
    \item The typical LRD remains relatively faint in the infrared compared with classical luminous AGNs (Section~\ref{sec:composite}). The median SED declines slightly from $\sim1$ to $1.5\,\micron$ and then remains approximately flat to rest-frame $\sim4\,\micron$. The MIR SED shape varies substantially across the population (Section~\ref{sec:composite_binned}). LRDs with larger EW([O\,\textsc{iii}]), bluer UV continua, weaker Balmer breaks, and lower $L_{5100}$ generally show flatter MIR SEDs and stronger MIR emission relative to their optical emission, while little dependence is seen on redshift or EW(H$\alpha$).
    \item EW([O\,\textsc{iii}]) provides the clearest independent link to the variation in MIR SED shape (Section~\ref{sec:partial_corr}). Its correlation with the MIR-to-optical ratio remains significant after controlling for UV slope, Balmer-break strength, $L_{5100}$, Balmer decrement, EW(H$\alpha$), redshift, [O\,\textsc{iii}]/H$\beta$, EW(H$\beta$), and the luminosities of [O\,\textsc{iii}] and H$\alpha$. Conversely, these quantities show little or no residual correlation with the MIR-to-optical ratio once EW([O\,\textsc{iii}]) is fixed. This identifies EW([O\,\textsc{iii}]) as the observed property most closely associated with the changing MIR SED shape.
    \item The MIR emission cannot be fully explained by extrapolating the red optical continuum to longer wavelengths (Section~\ref{sec:mir_excess}). Subtracting three different prescriptions for the optical--near-IR SED leaves an additional component that is weak at $\lambda_{\rm rest}\lesssim1.5\,\micron$ and rises toward $\sim3$--$5\,\micron$ (Section~\ref{sec:mir_excess_models}). Its amplitude depends on the adopted continuum, but the shape of the long-wavelength excess is recovered in all three cases. Direct MIRI image stacking yields the same behavior, while the twin analysis in Section~\ref{sec:mir_excess_twins} reaches the same conclusion without assuming any continuum model: LRDs with nearly identical $0.4$--$1.2\,\micron$ SEDs can differ substantially at longer wavelengths, with the higher-EW([O\,\textsc{iii}]) source showing a stronger MIR excess.
    \item The current data do not uniquely determine the physical origin of the observed MIR excess (Section~\ref{diss:mir_origin}). Its rising shape over $\sim1.5$--$5\,\micron$ is phenomenologically consistent with a $\sim1000$~K blackbody, making hot dust close to a compact central source one plausible interpretation. Free--free emission from a dense envelope around the central engine provides another viable interpretation. For temperatures of $T\sim6000$--$8000$~K, such a model can reproduce the observed rise and closely mimic the $\sim1000$~K blackbody-like shape over the wavelength range currently sampled. Compact, low-metallicity star formation, represented by a Haro~11-like SED, can also produce a similarly rising spectrum. However, when scaled to the observed MIR excess, such a component would exceed the existing ALMA limits for several well-observed LRDs, while non-LRD galaxies matched in [O\,\textsc{iii}] emission do not show a comparable MIR excess (Section~\ref{diss:oiii_control}). A star-formation-dominated origin for the MIR excess is therefore not favored.
    \item The connection between the MIR excess and [O\,\textsc{iii}] does not imply that the two arise from the same physical region (Section~\ref{diss:link_to_oiii}). For LRDs with medium- or high-resolution NIRSpec spectra, both the equivalent width and luminosity of [O\,\textsc{iii}] correlate with those of the narrow H$\alpha$ component, but not with the broad component. The narrow H$\alpha$ and [O\,\textsc{iii}] luminosities also follow the relation defined by non-LRD galaxies. These results suggest that much of the [O\,\textsc{iii}] and narrow H$\alpha$ emission arises in lower-density gas associated with the host, whereas the MIR-emitting material is more closely associated with the compact central source. 
    \item We discuss possible explanations for the observed connection between EW([O\,\textsc{iii}]) and the MIR excess. A simple picture in which radiation escaping from the compact source directly regulates both components is difficult to reconcile with the fact that the [O\,\textsc{iii}] emission follows the host-scale UV and narrow-line gas rather than the compact broad-line source. Instead, the observations are more consistent with conditions in the host and in the engine coevolving over similar time scales (e.g., bursty star formation in the host and coronal free-free emission in the engine). Correlation does not imply causation. Thus, the current data do not imply  this interpretation. They only support a ``connection between'' the host and the material surrounding the compact source rather than a direct causal link between the two emission processes.
\end{itemize}

Rest-frame coverage beyond $\sim5\,\micron$ will be particularly important for locating the turnover of the MIR excess and distinguishing among hot-dust emission, free--free emission from a dense envelope, and warmer dust associated with star formation. Deeper far-infrared and (sub)millimeter observations will be needed to extend the SED toward longer wavelengths and better constrain these possibilities. Spatially resolved spectroscopy will further test how the compact MIR-emitting component is connected to the extended UV and line-emitting structures. Together, these observations should clarify whether the variation in MIR SED shape among LRDs reflects differences in their central engines, host galaxies, or the geometry linking the two.

\section*{Acknowledgments}
This work is based on observations made with the NASA/ESA/CSA
James Webb Space Telescope. The data were obtained from the
Mikulski Archive for Space Telescopes at the Space Telescope Science Institute, which is operated by the Association of Universities for Research in Astronomy, Inc., under NASA contract NAS 5-03127 for JWST.

We thank Dr. Rohan Naidu for insightful discussions. ZJ, GHR, YS, and MR acknowledge support from the NIRCam Science Team contract to the University of Arizona, NAS5-02015. The work of CCW is supported by NOIRLab, which is managed by the Association of Universities for Research in Astronomy (AURA) under a cooperative agreement with the National Science Foundation.

\appendix 

\section{MIRI Imaging Reduction}
\label{app:miri_reduction}

We use the same procedure to reduce MIRI observations for which the raw data are publicly available via MAST but, at the time of writing, science-ready mosaics have not yet been released by the survey teams. The pipeline is based on that developed for SMILES and JADES and described in detail by \citet{Alberts2024,Alberts2026}; here we briefly outline the key steps.

We first process the raw exposures through Stages~1 and 2 of the JWST calibration pipeline (v1.20.2; CRDS context \texttt{jwst\_1464.pmap}). Cosmic-ray shower flagging is enabled in Stage~1 for all filters except F1800W and F2100W. Warm pixels are identified from the median of the exposures in each filter and flagged.

Background subtraction is performed iteratively. We first construct a mosaic without background subtraction and use it to generate an initial source mask. We then carry out two passes of two-dimensional global background subtraction and row- and column-striping removal on the individual masked exposures, updating the source mask with a deeper detection at each iteration. Finally, for each exposure we subtract a ``super-background'' constructed from the median of the other masked exposures in the same filter and scaled to the background level of that exposure.

Each tile is registered to the NIRCam F444W astrometric frame using sources detected at ${\rm S/N}>20$ in the MIRI imaging. The astrometric calibration is propagated from shorter to longer wavelengths, with each filter aligned to the corrected source catalog from the preceding shorter-wavelength band. The residual offsets are $\leq17$ mas, with a scatter of 8--18 mas per tile. The calibrated exposures are combined with Stage~3 of the JWST pipeline into north-up mosaics with 0.06\arcsec\ pixels. Where multiple tiles overlap, we also construct combined group mosaics. To check the consistency of our reductions, we compare the CEERS, GO-4586, MINERVA, and MEGA mosaics in regions with overlapping coverage in the same filter. Fluxes measured from these independent data sets agree to within 2\%.

\subsection{MIRI photometry comparison}
\label{app:photometry}

We also measure aperture fluxes for all LRDs. We use aperture radii comparable to the FWHM of the MIRI imaging: $0.3\arcsec$ for F560W and F770W, $0.5\arcsec$ for F1000W--F1500W, and $0.7\arcsec$ for F1800W and F2100W. The local background is estimated from the sigma-clipped median in a surrounding annulus. Aperture fluxes are corrected to total fluxes using the encircled-energy fractions of the same PSF models adopted for the PSF fitting.

\begin{figure*}
    \includegraphics[width=1\textwidth]{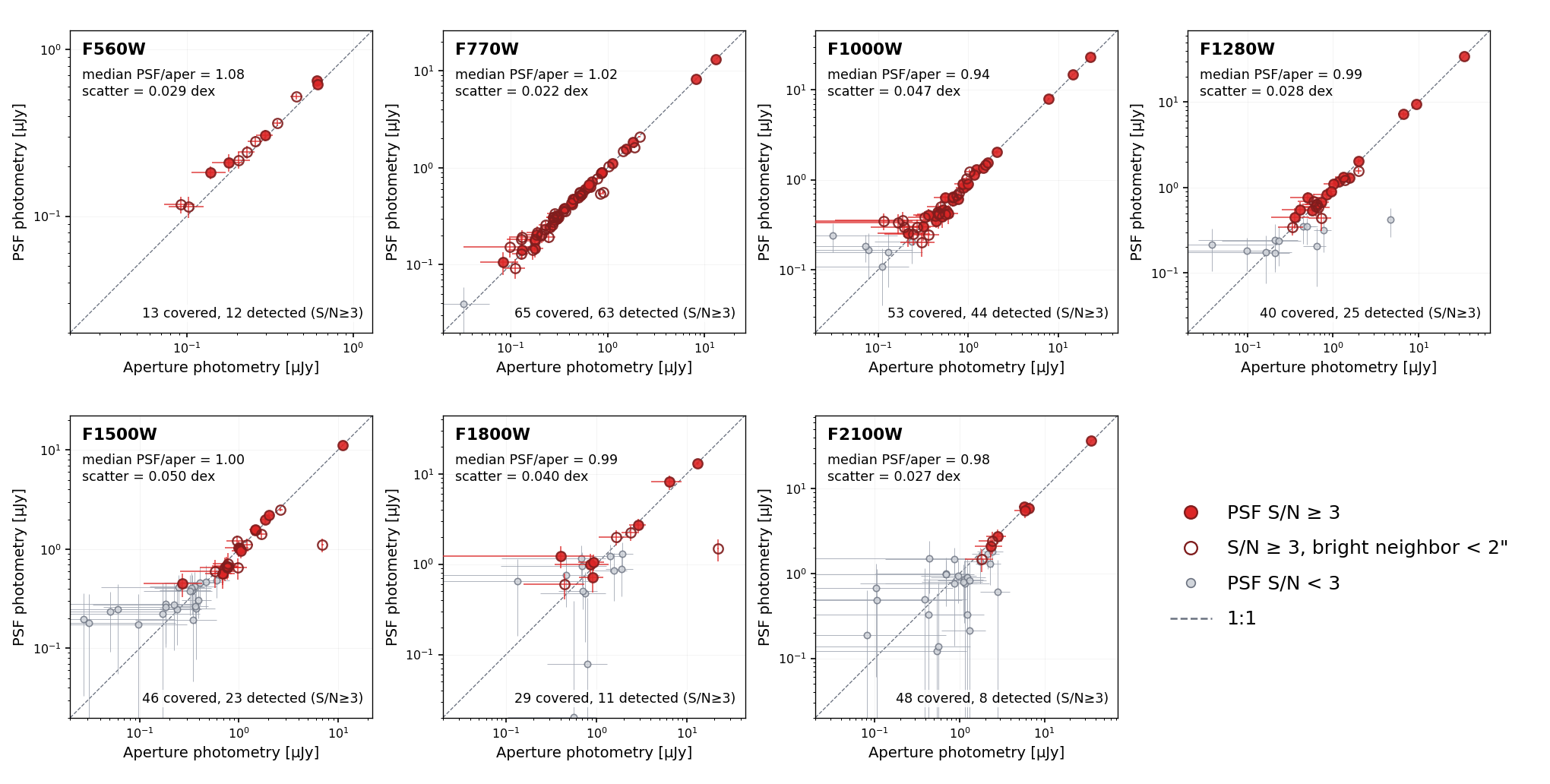}
    \caption{Comparison of PSF-fitting and aperture MIRI photometry for the LRDs in each filter. Filled red circles show measurements detected at ${\rm S/N}\geq3$ in the PSF photometry, while open red circles identify detected LRDs with a bright neighbor within $2\arcsec$ whose F444W flux exceeds 30\% of that of the LRD. Gray circles show measurements with ${\rm S/N}<3$, and the dashed line marks the one-to-one relation. The median PSF-to-aperture flux ratio and scatter are given in each panel. The numbers at lower right give the numbers of LRDs covered and detected at ${\rm S/N}\geq3$.}
    \label{fig:phot}
\end{figure*}

Figure~\ref{fig:phot} compares the PSF and aperture measurements. The two methods show excellent agreement across all filters, with a scatter of only 0.02--0.05 dex. The strongest outliers are all sources with bright neighbors inside the photometric aperture. In these cases, the aperture measurement includes flux from the neighboring source, whereas the simultaneous PSF fit models the components separately.

Given the close agreement between the two methods for isolated sources and the ability of the PSF fitting to account for blending, we adopt the PSF photometry throughout this work.

\section{MIRI image stacking}
\label{app:stacking}

Throughout this work, our composite MIR measurements are based on the forced MIRI photometry described in Section~\ref{sec:phot}, including flux measurements below the nominal detection threshold. As an independent check, we also measure the average MIR emission directly from stacked MIRI images. This test additionally verifies that the composite SEDs and the trends with LRD properties are not sensitive to the treatment of individually low-S/N measurements.

We construct stacks in three rest-frame wavelength intervals, $1.5$--$2.0\,\micron$, $2.0$--$3.3\,\micron$, and $3.3$--$5.0\,\micron$. For each LRD and wavelength interval, we select the MIRI band whose rest-frame pivot wavelength lies within the interval and is closest to its center, such that each LRD contributes at most one image to each stack. This yields 53, 59, and 40 LRDs in the three intervals, respectively. Each cutout is centered on the LRD position, locally background-subtracted, and normalized by the source's $\nu F_\nu(0.55\,\micron)$. Neighboring sources are masked. Because the contributing MIRI bands have different PSFs, the cutouts within each wavelength interval are PSF-matched to the broadest contributing band before stacking.

We construct both median and inverse-variance-weighted stacks. Fluxes are measured in a $0.5\arcsec$ aperture and corrected using the corresponding stacked PSF. Uncertainties are estimated by bootstrap resampling of the LRDs. We also check the azimuthally averaged radial profiles of the stacked MIRI images and find that they are all consistent with PSFs.

\begin{figure*}
    \includegraphics[width=0.97\textwidth]{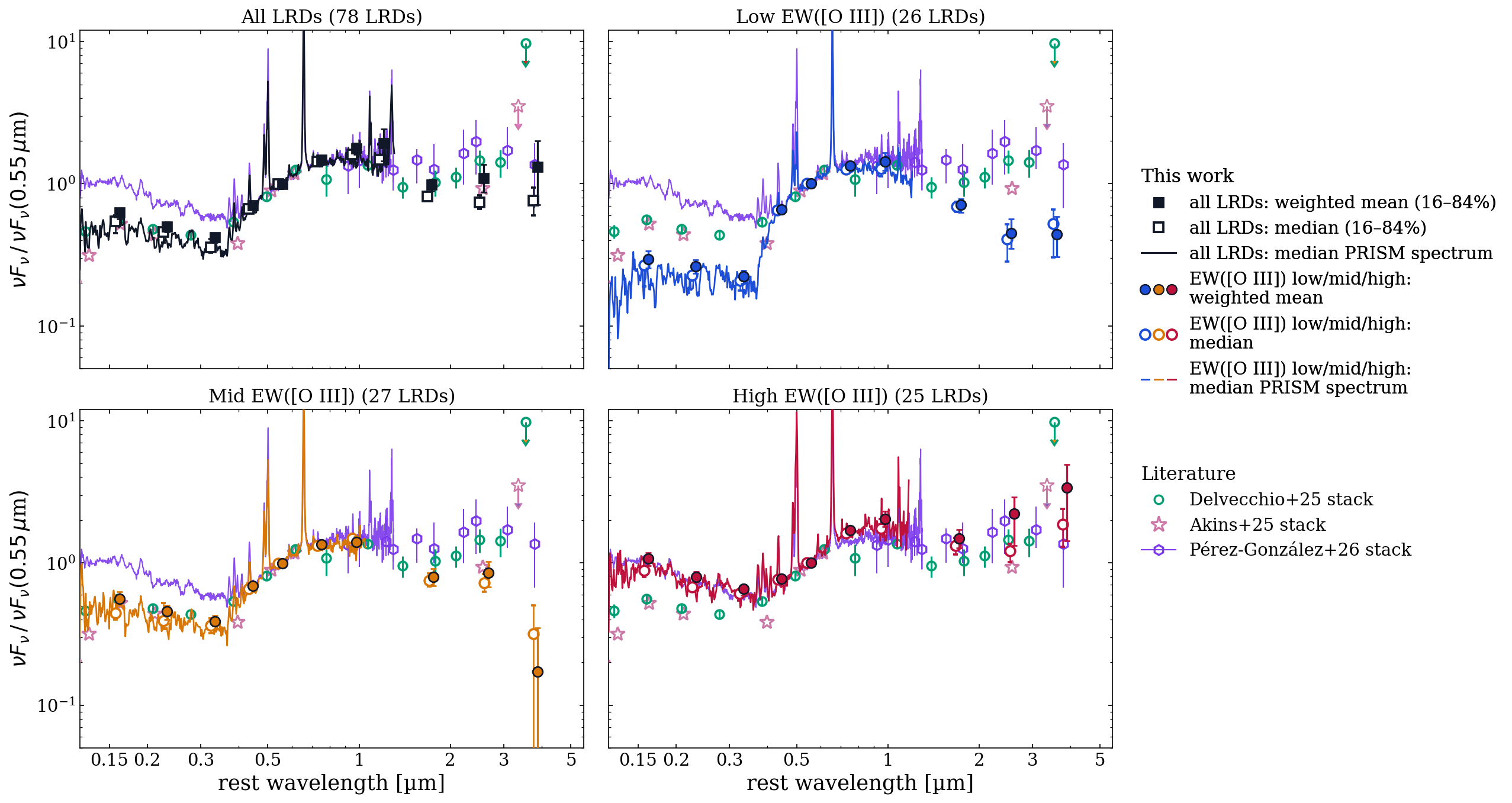}
    \caption{Comparison of our stacked rest-frame SEDs with previous LRD stacking measurements. Green circles, red stars, and purple symbols represent measurements from \citet{Delvecchio2025}, \citet{Akins2025}, and \citet{PerezGonzalez2026}, respectively. The upper-left panel shows the full sample, while the other panels show the low-, intermediate-, and high-EW([O\,\textsc{iii}]) tertiles. Filled and open symbols show the inverse-variance-weighted mean and median MIRI image stacks, respectively, while the solid curves show the corresponding median NIRSpec/PRISM spectra. }
    \label{fig:stack_comparison}
\end{figure*}

Figure~\ref{fig:stack_comparison} compares our stacking results with previous studies. In the rest-frame UV and optical, our stacks broadly agree with those of \citet{Delvecchio2025} and \citet{Akins2025}. The stack of \citet{PerezGonzalez2026} is systematically bluer in the UV, consistent with the broader UV-to-optical color range admitted by their selection. Specifically, their spectroscopic sample is drawn from a photometrically selected LRD population, whereas the \citet{deGraaff2026} sample used here requires a spectroscopically resolved V-shaped continuum with a red optical slope and a strong change in slope between the UV and optical. As a result, 58\% of the \citet{PerezGonzalez2026} sample has $L_{5100}/L_{2500}<3.1$, compared with only 14\% of our sample.

In the MIR, the published stacks span a range comparable to that seen among the subpopulations in our spectroscopic sample. In particular, the stronger MIR emission reported in some previous stacks is similar to that of our high-EW([O\,\textsc{iii}]) subsample, whereas the low-EW([O\,\textsc{iii}]) population is substantially fainter at rest-frame $2$--$5\,\micron$. Differences among published average SEDs can thus arise, at least in part, from differences in sample selection and the relative mixture of LRD subpopulations. By assembling all publicly available MIRI imaging for a spectroscopically confirmed LRD sample, we move beyond population-average stacks to resolve this MIR diversity across individual sources and connect it directly to their observed properties.

\begin{figure*}
\centering
    \includegraphics[width=0.87\textwidth]{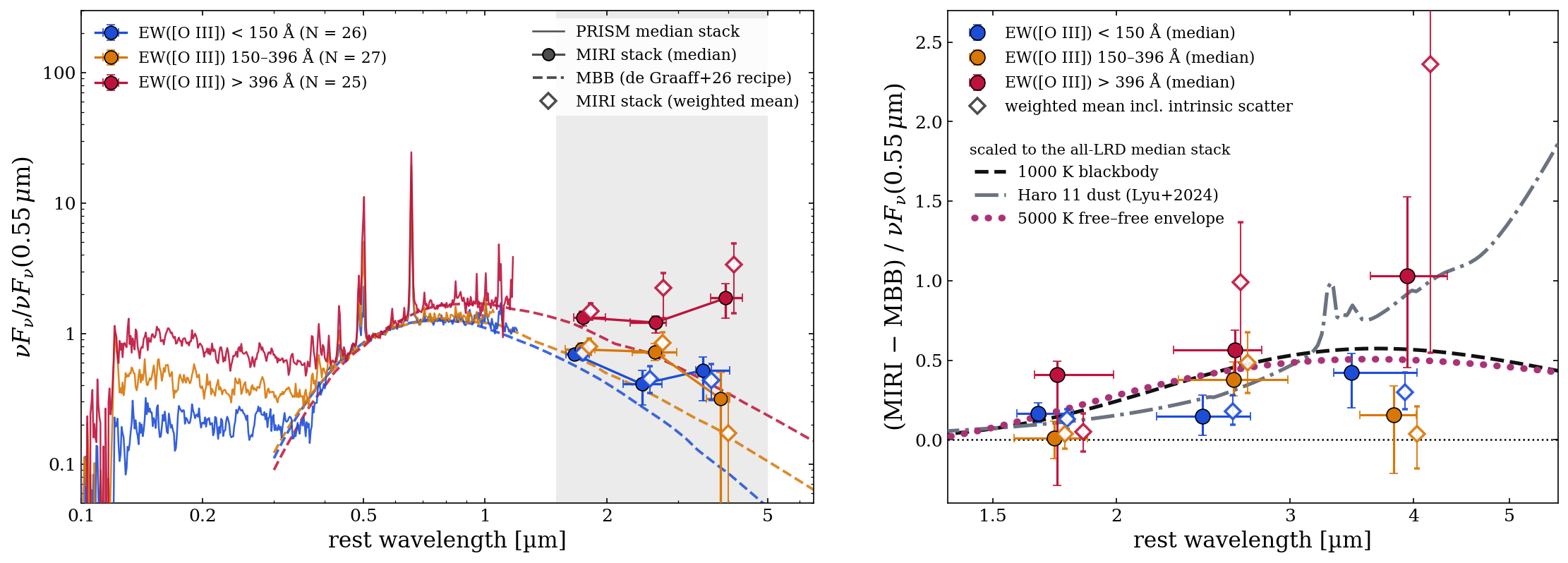}
    \caption{MIRI image-stacking analysis. \textbf{Left:} Median stacked SEDs for the three EW([O\,\textsc{iii}]) tertiles. Colored curves show the median PRISM stacks, filled circles show the median MIRI image stacks in three rest-frame wavelength intervals, and dashed curves show the corresponding MBB continua. Open diamonds show the inverse-variance-weighted MIRI stacks. \textbf{Right:} MIR excess relative to the MBB continuum for the same three EW([O\,\textsc{iii}]) tertiles. Filled circles show the median stacks and open diamonds show the inverse-variance-weighted stacks. The black dashed curve shows a 1000~K blackbody, the gray dash-dotted curve shows the Haro~11 dust-emission template, and the red dotted curve shows the free-free emission produced by a $6000$~K  dense envelope presented in Appendix~\ref{app:freefree}. The image stacks reproduce the rising MIR excess and its dependence on EW([O\,\textsc{iii}]) found from the forced-photometry composites in the main analysis.}
    \label{fig:stack}
\end{figure*}

Figure~\ref{fig:stack} shows the MIR excess derived from the stacks, fully consistent with the trend we found with composite measurements (Section~\ref{sec:composite}, \ref{sec:composite_binned} and \ref{sec:mir_excess}). Relative to the MBB continuum, the median-stack excess rises from $1\,\micron$ to $4\,\micron$. The stacks also reproduce the dependence on EW([O\,\textsc{iii}]) seen in the main analysis. The high-EW tertile shows the strongest long-wavelength emission and the largest MIR excess, while the low-EW tertile is systematically weaker. The inverse-variance-weighted stacks recover the same qualitative behavior as the median stacks, although they place greater weight on a small number of the brighter objects. Table \ref{tab:stack_sed} provides the stacked fluxes in detail.

\section{Free--free emission and the MIR excess}\label{app:freefree}

In this appendix, we provide in detail an analytic calculation of the free--free emission from the dense-envelope model presented in Section~\ref{diss:mir_origin}. We show how a dense envelope surrounding the pseudo-photosphere can produce a rising MIR residual after subtraction of the underlying optical--near-IR continuum.
For simplicity, we consider pure hydrogen ($Z=1$, $n_i=n_p$) throughout.

\subsection{Free--free absorption, emission, and radiative transfer}\label{app:ff_basics}

For a thermal electron population at temperature $T$, the free--free absorption coefficient is \citep{Rybicki1979}

\begin{equation}
\alpha_\nu^{\rm ff} = 3.7\times10^{8}\,T^{-1/2}\,n_e\,n_p\,\nu^{-3}\left(1-e^{-h\nu/kT}\right)\bar{g}_{\rm ff}(\nu,T)\ \ {\rm cm^{-1}},
\label{eq:alphaff}
\end{equation}

where $\bar{g}_{\rm ff}$ is the Gaunt factor. We evaluate $\bar{g}_{\rm ff}$ with the approximation of \citet{Draine2011},
\begin{equation}
\bar{g}_{\rm ff}\simeq\ln\left\{\exp\left[5.960-\frac{\sqrt{3}}{\pi}\ln\left(\nu_9\,T_4^{-3/2}\right)\right]+e\right\},
\label{eq:gaunt}
\end{equation}
with $\nu_9=\nu/{\rm GHz}$ and $T_4=T/10^4$\,K. Because the electrons are thermal, Kirchhoff's law gives the emissivity directly as $j_\nu^{\rm ff}=\alpha_\nu^{\rm ff}B_\nu(T)$, so that $j_\nu^{\rm ff}\propto n_e n_p T^{-1/2}\bar{g}_{\rm ff}\,e^{-h\nu/kT}$.

Along a sightline through isothermal gas, the optical depth is the absorption coefficient integrated along the path, $\tau_\nu=\int\alpha_\nu^{\rm ff}\,ds$, and the emergent intensity is
\begin{equation}
I_\nu=B_\nu(T)\left(1-e^{-\tau_\nu}\right).
\label{eq:transfer}
\end{equation}

In the optically thin limit,
\begin{equation}
\nu F_\nu \propto \nu\,\bar{g}_{\rm ff}\,e^{-h\nu/kT}.
\end{equation}
Neglecting the weak frequency dependence of the Gaunt factor, this quantity peaks near $\lambda\simeq hc/kT$, or $1.44\,\micron$ for $T=10^4$~K, and declines toward longer wavelengths. Photoionized gas with characteristic temperatures of order $10^4$~K, as well as hotter gas, therefore cannot reproduce an excess that rises from $\sim1.5\,\micron$ toward $3$--$5\,\micron$ as we observed in the LRDs. For cooler gas, $T\simeq4000$--$7000$~K, $hc/kT\simeq2$--$3.6\,\micron$ lies within the MIRI range, and the thin emission rises in $\nu F_\nu$ up to that wavelength. Within the dense-envelope scenario considered here, such low temperatures can be maintained at the high densities expected near the pseudo-photosphere, which we model next.

\subsection{A pseudo-photosphere surrounded by a dense envelope}\label{app:ff_envelope}

\begin{figure*}
    \includegraphics[width=1\textwidth]{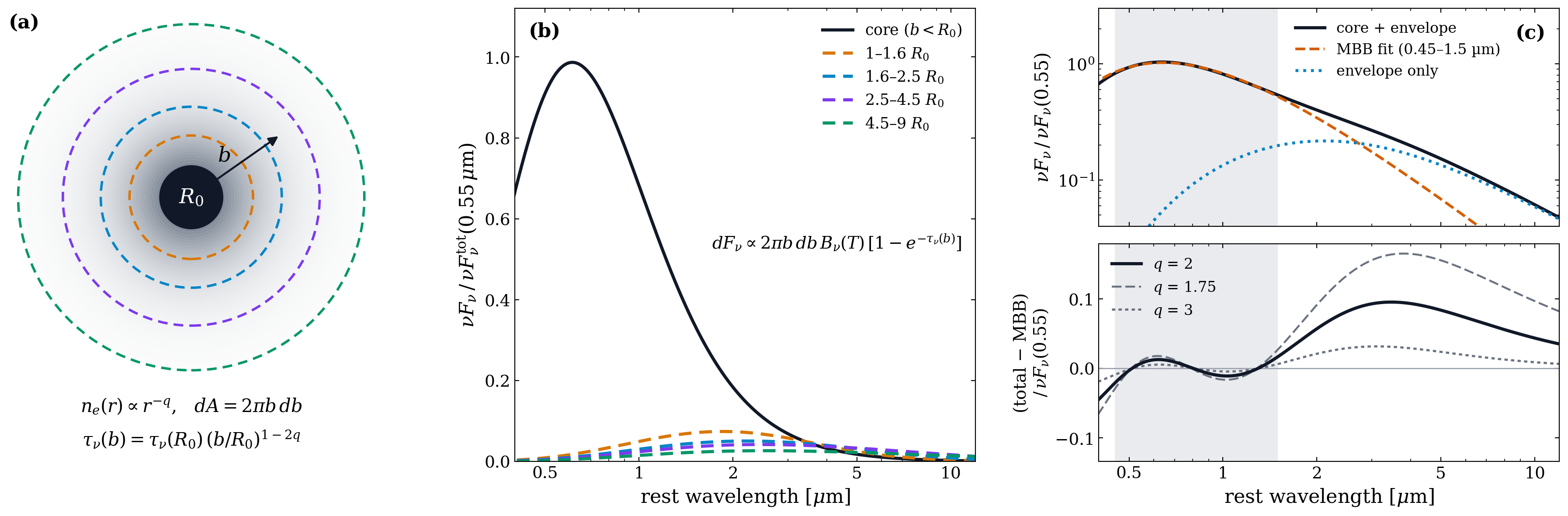}
    \caption{Illustration of how free--free emission from a dense envelope can produce a rising MIR residual after subtracting an MBB continuum. (a) An optically thick core of radius $R_0$ is surrounded by an isothermal ionized envelope with $n_e\propto r^{-q}$. The envelope is divided into projected annuli of impact parameter $b$, each with area $dA=2\pi b\,db$ and free--free optical depth $\tau_\nu(b)$. Dashed circles mark the annuli shown in panel (b). Radii are not to scale. (b) Emission from the core (solid) and from four envelope annuli for $T=6000$\,K and $q=2$. Each annulus contributes $dF_\nu\propto2\pi b\,db\,B_\nu(T)\,[1-e^{-\tau_\nu(b)}]$, such that the outer annuli, which become optically thick only at longer wavelengths, add emission increasingly toward the MIR. (c) \textbf{Top:} Total SED of the core and envelope (solid), envelope contribution alone (dotted), and the MBB fitted over rest-frame 0.45--1.5\,\micron\ (dashed; shaded region). \textbf{Bottom:} Residual after subtracting the MBB fit for $q=2$ (solid), together with $q=1.75$ and 3 (gray). All curves are normalized to the total $\nu F_\nu$ at 0.55\,\micron. This illustration was partially created with the assistance of ChatGPT-5.6 Sol \citep{OpenAI2026}. }
    \label{fig:illus_ff}
\end{figure*}

We consider an opaque pseudo-photosphere of radius $R_0$ and temperature $T$, surrounded by an isothermal ionized envelope at the same temperature with
\begin{equation}
n_e=n_p=n_{e,0}\,\left(\frac{r}{R_0}\right)^{-q},\qquad r\ge R_0 .
\end{equation}
A cartoon illustration of this scenario is presented in Figure~\ref{fig:illus_ff}. A sightline at projected distance $p$ from the center either hits the photosphere ($p<R_0$) or passes through the envelope only ($p>R_0$). Because the envelope is isothermal, Equation~(\ref{eq:alphaff}) can be written as $\alpha_\nu^{\rm ff}=\kappa_\nu\,n_e n_p=\kappa_\nu\,n_{e,0}^2\,(r/R_0)^{-2q}$. For $p>R_0$, the whole sightline lies at $r=(p^2+s^2)^{1/2}\ge p>R_0$, where $s$ is the distance along the line of sight from the point of closest approach. The optical depth is then 
\begin{equation}
\tau_\nu(p)=\int_{-\infty}^{\infty}\alpha_\nu^{\rm ff}\,ds=\kappa_\nu n_{e,0}^2R_0^{2q}\int_{-\infty}^{\infty}\left(p^2+s^2\right)^{-q}ds
\end{equation}
Substituting $s = p t$, 
\begin{equation}
\tau_\nu(p)=\kappa_\nu n_{e,0}^2R_0^{2q}\,p^{1-2q}\int_{-\infty}^{\infty}\left(1+t^2\right)^{-q}dt
\end{equation}
and then $t = tan\theta$, we get 
\begin{equation}
\tau_\nu(p)=\kappa_\nu n_{e,0}^2R_0^{2q}\,p^{1-2q}\int_{-\pi/2}^{\pi/2}\cos^{2q-2}\theta\,d\theta
=\tau_0(\nu)\left(\frac{p}{R_0}\right)^{-(2q-1)},
\label{eq:taup}
\end{equation}
where
\begin{equation}
\tau_0(\nu)\equiv\kappa_\nu\,n_{e,0}^2\,R_0\,G_q,\qquad
G_q\equiv\int_{-\pi/2}^{\pi/2}\cos^{2q-2}\theta\,d\theta=\frac{\sqrt{\pi}\,\Gamma(q-\frac{1}{2})}{\Gamma(q)}.
\end{equation}
Here $\tau_0$ is the optical depth of the grazing sightline ($p=R_0$), and $\tau_\nu(p)=\kappa_\nu\,{\rm EM}(p)$, where ${\rm EM}(p)=\int n_en_p\,ds$ is the emission measure along the sightline. Sightlines with $p<R_0$ end on the photosphere, which emits $B_\nu(T)$. The envelope gas in front of it has the same temperature and therefore leaves the intensity at $B_\nu(T)$, whatever its optical depth.

Summing Equation~(\ref{eq:transfer}) over the projected area, the flux density at distance $D$ is
\begin{equation}
F_\nu=\frac{1}{D^2}\left[\pi R_0^2 B_\nu(T)+\int_{R_0}^{\infty}2\pi p\,B_\nu(T)\left(1-e^{-\tau_\nu(p)}\right)dp\right]
\label{eq:Fnu}
\end{equation}
where the first term is the photosphere and the second term is the envelope contribution. Because the gas is isothermal, all sightlines share the same source function $B_\nu(T)$, and only the factor $1-e^{-\tau_\nu}$ differs between them: inner sightlines are optically thick and emit $B_\nu$, while outer ones are thin and emit $\tau_\nu B_\nu$.

\subsection{How a dense envelope can produce a rising MIR residual}\label{app:ff_residual}

The MIR excess in Section~\ref{sec:mir_excess} is inferred relative to several different prescriptions for the underlying optical--near-IR continuum. Here we use the MBB case as a simple example to illustrate how a dense free--free envelope can produce a rising residual after continuum subtraction. We compute Equation~(\ref{eq:Fnu}) for a given envelope, fit the resulting SED with an MBB over a representative rest-frame $0.45$--$1.5\,\micron$ interval (as we did in Section~\ref{sec:mir_excess}), and subtract the fitted continuum from the full model SED. 

Figure~\ref{fig:illus_ff}(c) (also Figure \ref{fig:ffmbb} in the main text) shows the result for a 6000~K photosphere surrounded by a $q=2$ envelope. We set the envelope density by the wavelength $
\lambda_t$ at which the free–free optical depth at the photosphere reaches unity, $\tau_\nu(R_0) = 1$. We adopt $\lambda_t = 2.4~\micron$, the value preferred when this model is fitted to the observed excess. Within the fit window, the envelope contribution is modest and is largely absorbed into the fitted continuum through adjustments in the MBB temperature and emissivity index ($T_{\rm MBB}\simeq6100$~K, $\beta\simeq-0.9$). At longer wavelengths, however, the envelope contribution declines more slowly than the fitted MBB, leaving a positive residual that rises beyond the fit window. Because the residual is dominated by the optically thin part of the envelope, its shape follows $\nu F_\nu\propto\nu\,\bar{g}_{\rm ff}\,e^{-h\nu/kT}$. It thus rises up to $\lambda\simeq hc/kT$, and declines beyond. The fit removes part of the short-wavelength emission, so the residual peaks slightly redward of $hc/kT$: at $\simeq4.1$, 3.6, and 3.0\,\micron\ for $T=6000$, 7000, and 8000\,K. These residuals closely resemble both a $\sim1000$\,K blackbody and the observed excess below $\sim5\,\micron$. 

We note that the envelope must be dense. For a photosphere with typical luminosity $L\simeq10^{44}$\,erg\,s$^{-1}$ and $T=6000$\,K, $R_0=(L/4\pi\sigma T^4)^{1/2}\simeq1.5\times10^{16}$\,cm. Requiring $\tau_\nu(R_0)=1$ at 2.4\,\micron\ in Equation~(\ref{eq:taup}) then gives $n_{e,0}\simeq(4.3$--$5.2)\times10^9$\,cm$^{-3}$ for $q=1.7$--3, corresponding to an emission measure $n_{e,0}^2R_0\sim3\times10^{35}$\,cm$^{-5}$.

\subsection{Ionization and heating of the envelope}\label{app:ff_heating}

The model above specifies the electron density and temperature of the envelope, but not how these conditions are maintained. For the envelope to remain in the assumed state, the gas must stay sufficiently ionized to provide the required electron density and sufficiently hot to sustain that ionization.

A photosphere at $6000$--$8000$\,K produces essentially no hydrogen-ionizing photons and therefore cannot photoionize the envelope. We therefore ask whether thermal ionization alone is sufficient. In local thermodynamic equilibrium (LTE), the ionization state follows the Saha equation,
\begin{equation}\label{eq:saha}
\frac{n_e n_p}{n_{\rm H}} =
\left(\frac{2\pi m_e kT}{h^2}\right)^{3/2}
e^{-\chi/kT}
\equiv S(T),
\end{equation}
where $\chi=13.6$\,eV and $n_{\rm H}$ is the neutral-hydrogen density. At the required base electron density, $n_{e,0}\simeq6\times10^{9}\,\mathrm{cm^{-3}}$, hydrogen is $>90\%$ ionized at $7000$\,K and $\sim40\%$ ionized at $6000$\,K. At $<5000$\,K, however, the ionized fraction falls below $1\%$, requiring a neutral density of order $10^{12}\,\mathrm{cm^{-3}}$. The resulting neutral column produces substantial H$^-$ opacity in the optical, inconsistent with the transparent envelope assumed here. If thermal ionization maintains the electron population, the envelope therefore requires $T\gtrsim5000-6000$\,K.

Maintaining this temperature throughout the envelope requires additional heating. Because the photospheric radiation is geometrically diluted outside $R_0$, gas heated only by this radiation would cool with radius and become too cool to remain thermally ionized. The envelope must therefore receive energy from another source. In the fiducial model, maintaining the envelope requires a heating rate of order a quarter to a third of the photospheric luminosity (Equation C10).

The free--free interpretation therefore carries two requirements beyond the high density noted above: gas at $T\gtrsim6000$\,K, and a heating source other than the photospheric radiation capable of supplying this energy to the envelope. Without such heating, the envelope would cool, recombine, and cease to emit strongly through free--free radiation. We speculate that possible heating mechanisms include magnetic dissipation and shocks associated with an outflow or turbulent gas above the photosphere. We do not attempt to distinguish between these possibilities here, and whether any can supply the required power remains to be shown.

\section{Spectral energy distributions and MIRI imaging for each LRD}
\label{app:sed}

\begin{figure*}
    \includegraphics[width=1\textwidth]{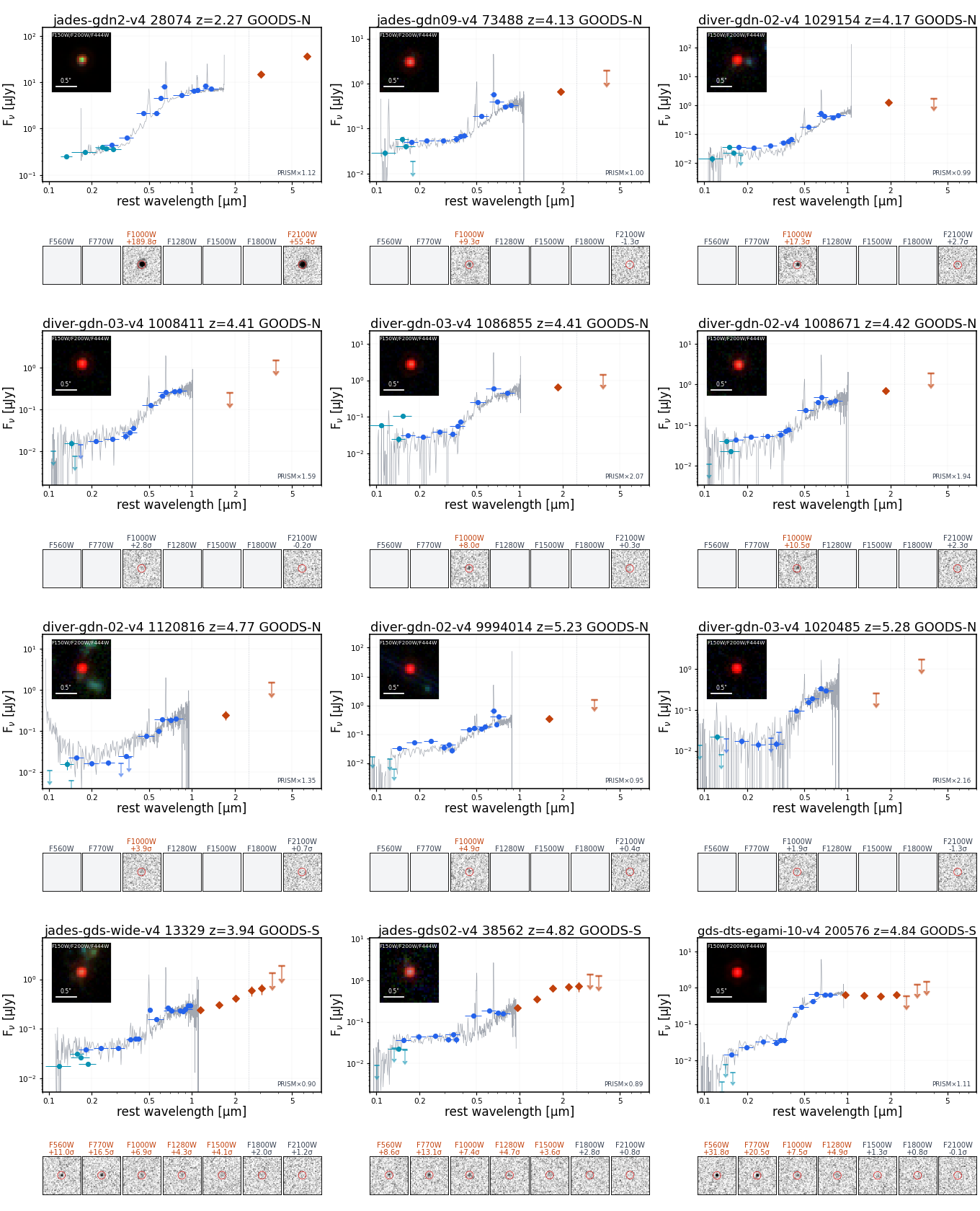}
    \caption{SEDs and MIRI images of the 87 LRDs. The gray line shows the NIRSpec/PRISM spectrum scaled to the NIRCam/F444W photometry. Teal and blue circles show the HST and NIRCam photometry, respectively, while orange diamonds show the MIRI photometry; $3\sigma$ upper limits are indicated by downward arrows. The inset shows a NIRCam color image, $1.5\arcsec$ on a side. The lower panels show the MIRI image stamps, $5\arcsec$ on a side, with a red circle of radius $0.5\arcsec$ marking the source position.}
    \label{fig:sed1}
\end{figure*}

\begin{figure*}
    \includegraphics[width=1\textwidth]{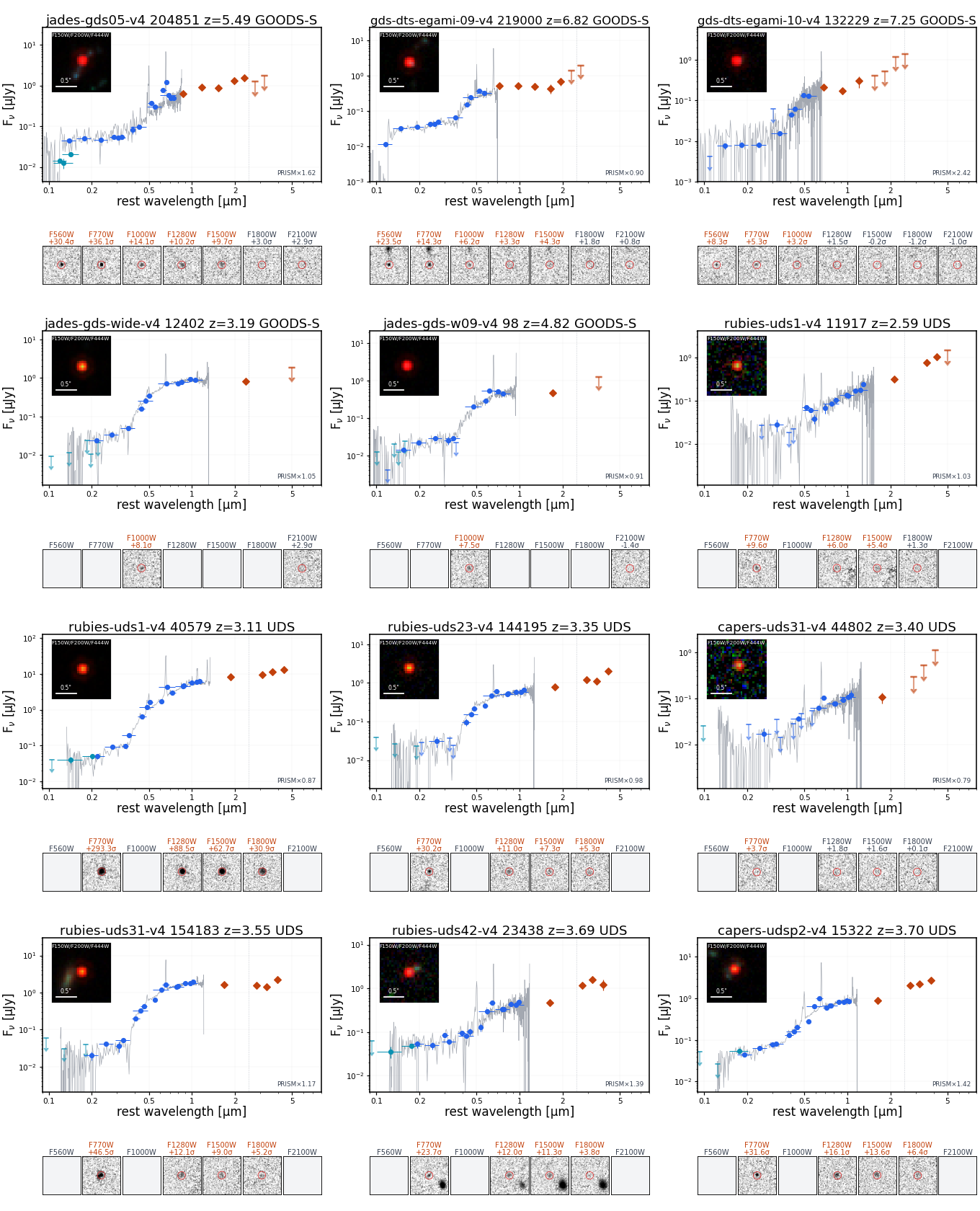}
    \caption{Figure~\ref{fig:sed1} continued.}
    \label{fig:sed2}
\end{figure*}

\begin{figure*}
    \includegraphics[width=1\textwidth]{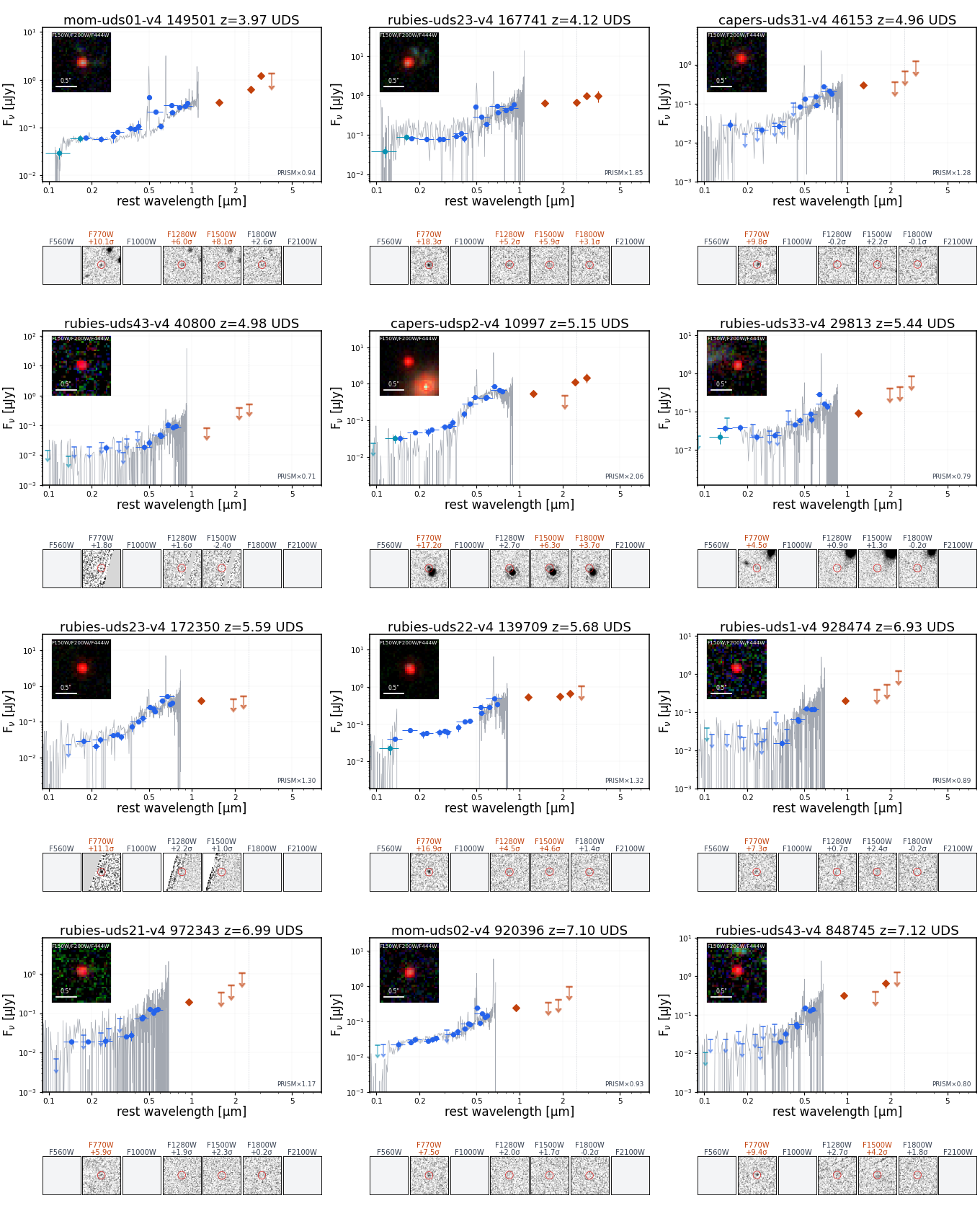}
    \caption{Figure~\ref{fig:sed2} continued.}
    \label{fig:sed3}
\end{figure*}

\begin{figure*}
    \includegraphics[width=1\textwidth]{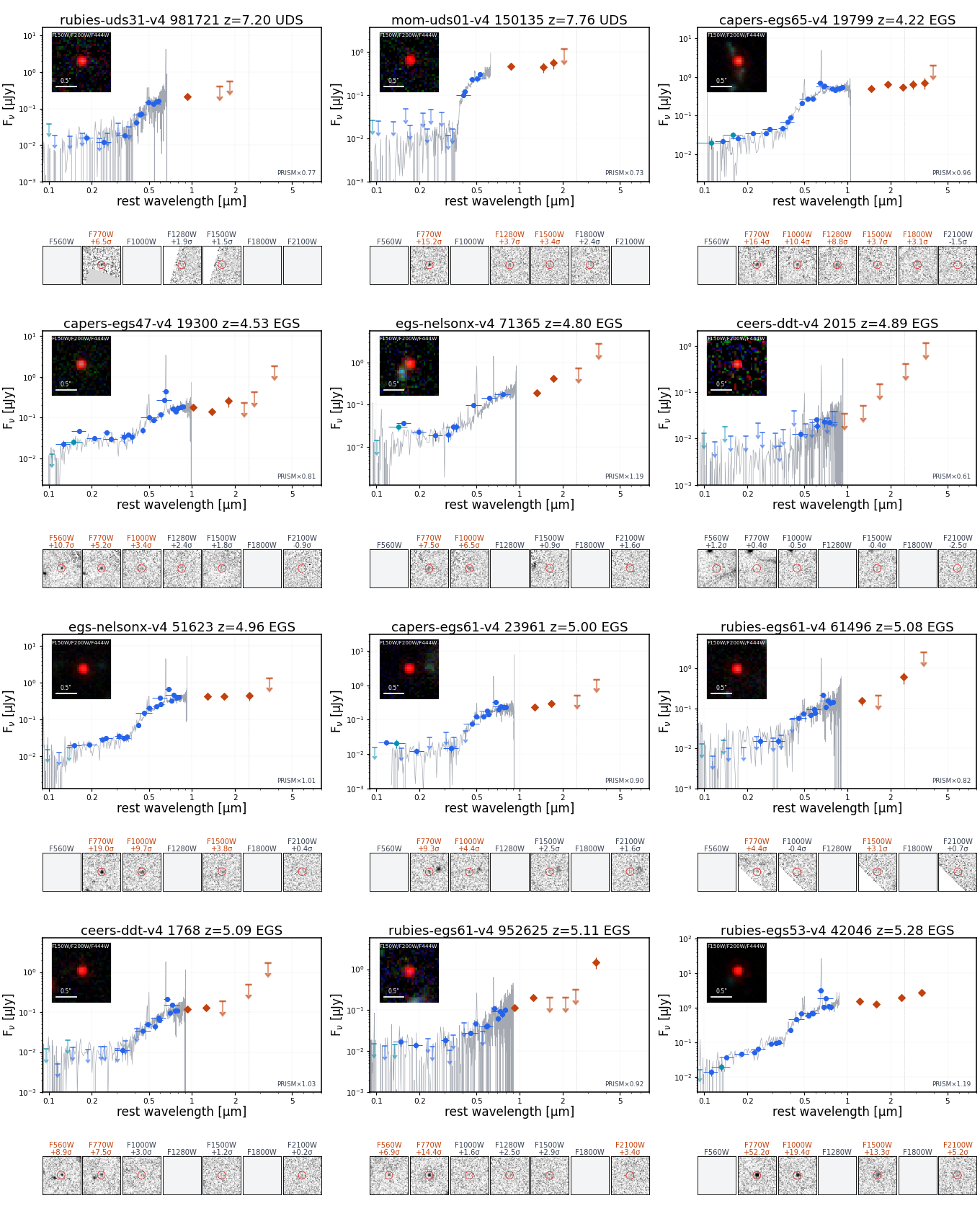}
    \caption{Figure~\ref{fig:sed3} continued.}
    \label{fig:sed4}
\end{figure*}

\begin{figure*}
    \includegraphics[width=1\textwidth]{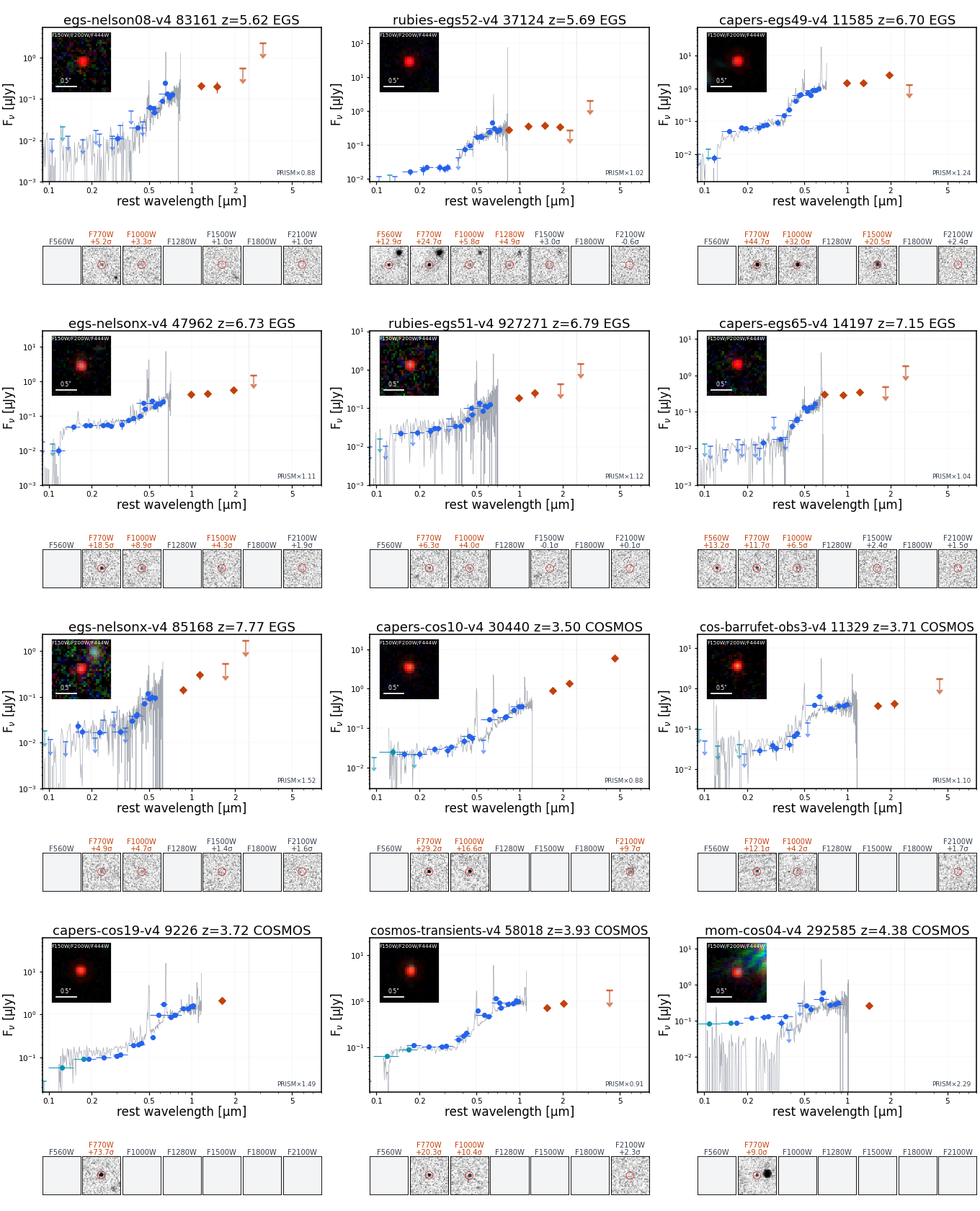}
    \caption{Figure~\ref{fig:sed4} continued.}
    \label{fig:sed5}
\end{figure*}

\begin{figure*}
    \includegraphics[width=1\textwidth]{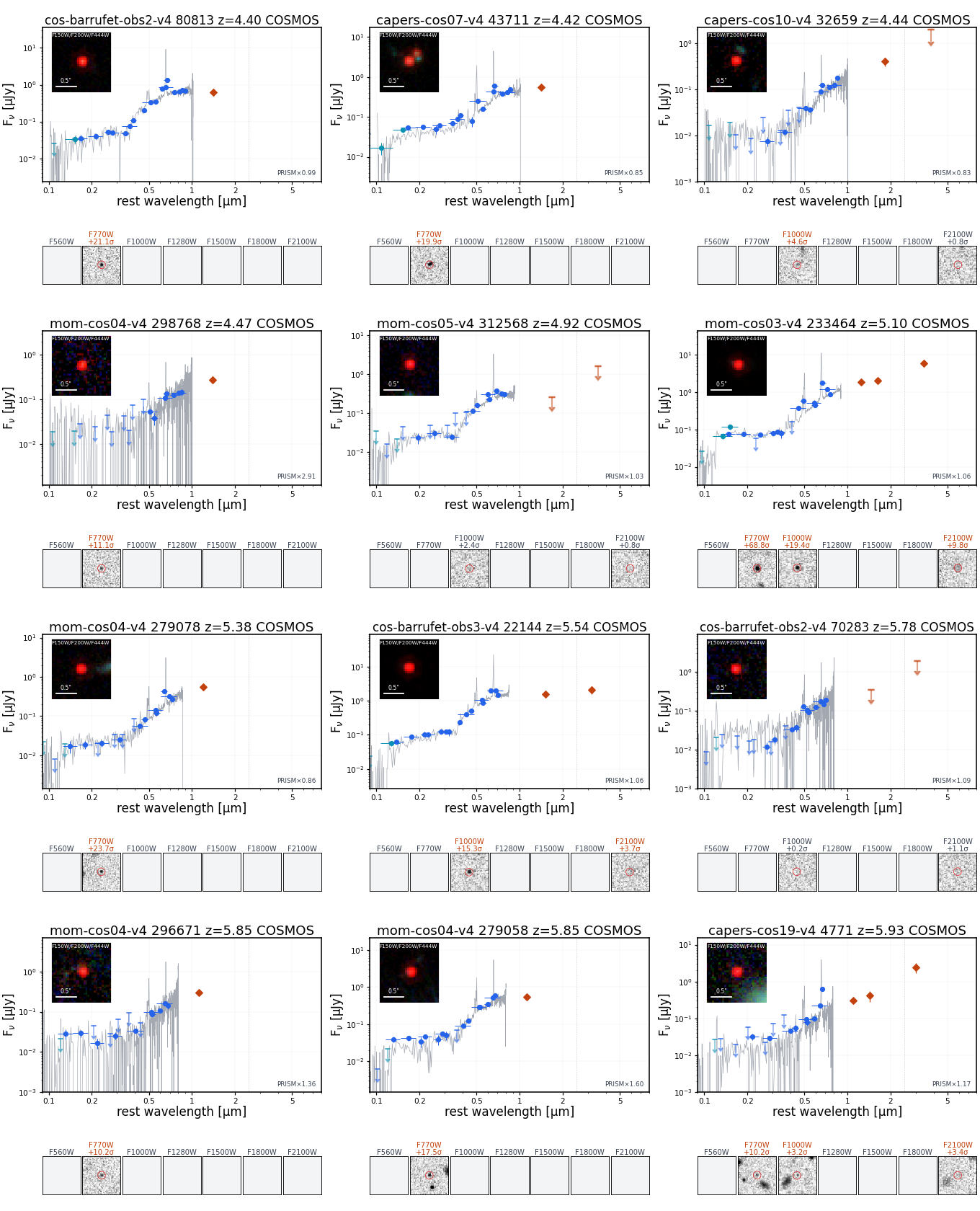}
    \caption{Figure~\ref{fig:sed5} continued.}
    \label{fig:sed6}
\end{figure*}

\begin{figure*}
    \includegraphics[width=1\textwidth]{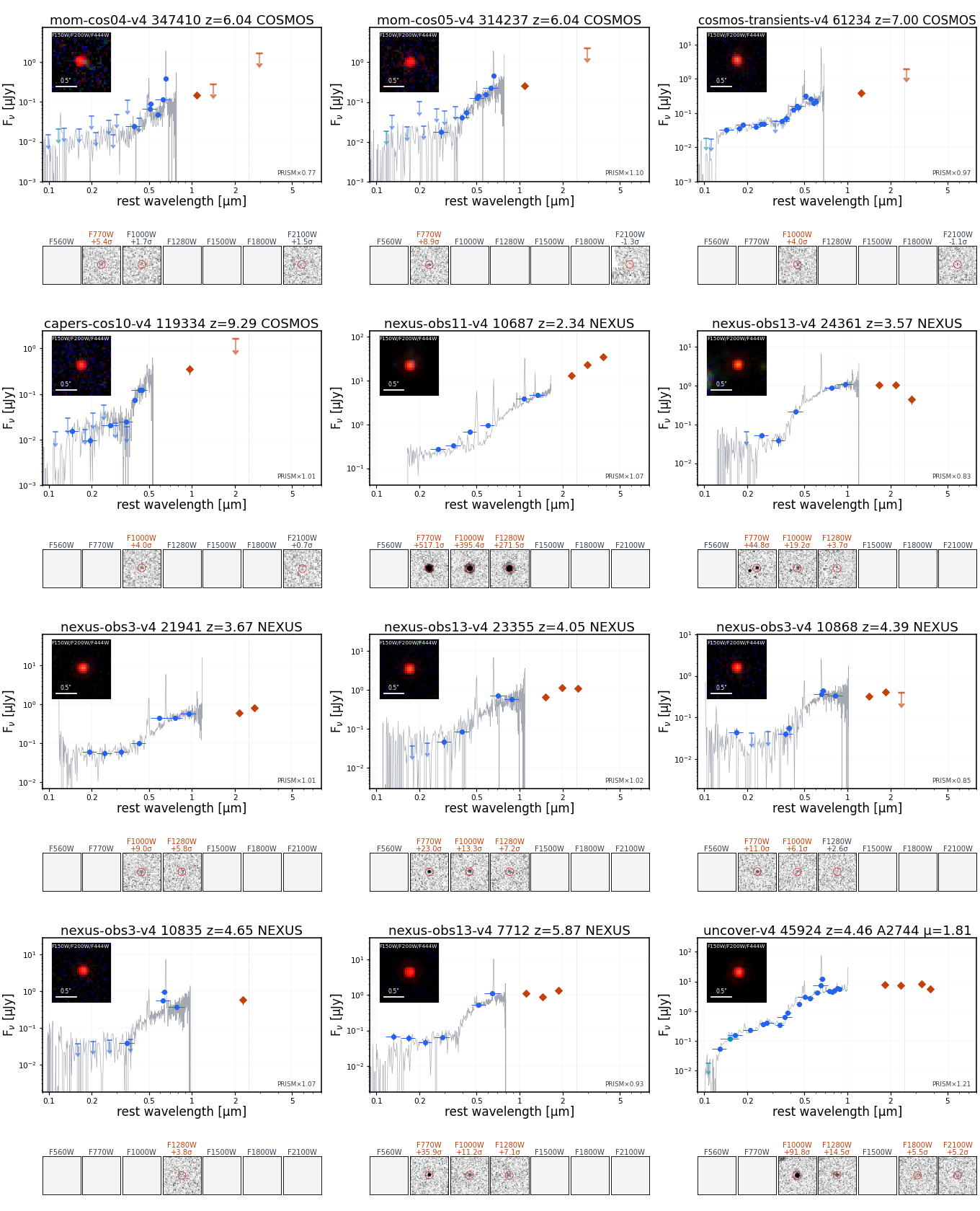}
    \caption{Figure~\ref{fig:sed6} continued.}
    \label{fig:sed7}
\end{figure*}

\begin{figure*}
    \includegraphics[width=1\textwidth]{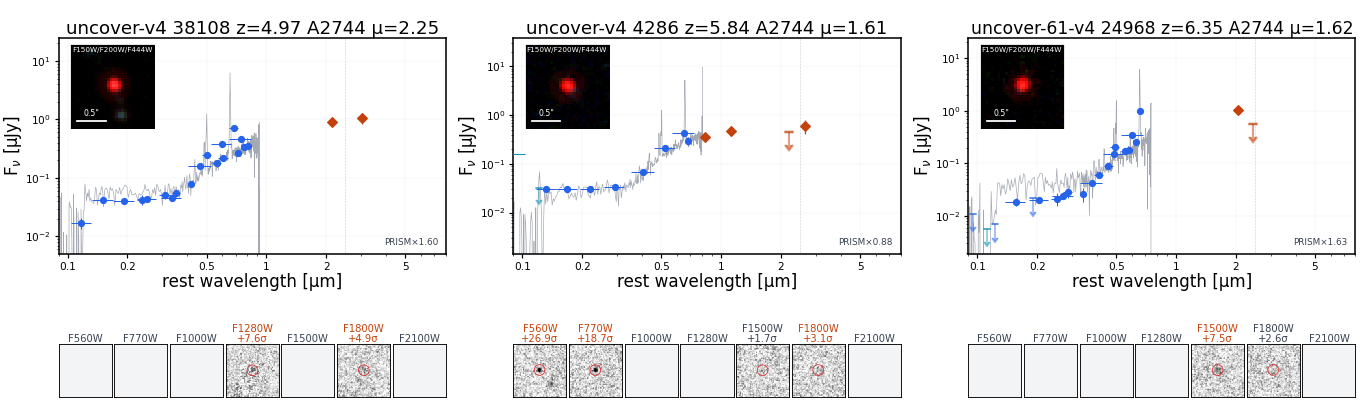}
    \caption{Figure~\ref{fig:sed7} continued.}
    \label{fig:sed8}
\end{figure*}

Figures~\ref{fig:sed1}--\ref{fig:sed8} present the SED and MIRI images for each LRD in our sample.

\section{Decomposition of the H$\alpha$ line}\label{app:grating}

We searched the DJA for NIRSpec medium- and high-resolution grating spectra of the 146 LRDs in the compilation of \citet{deGraaff2026}. For 45 of them, the gratings cover both H$\alpha$ and [O\,\textsc{iii}]\,$\lambda5007$.

We fit the rest-frame ranges 4750--5060\,\AA\ and 6380--6760\,\AA\ simultaneously. In each range the model consists of a linear continuum, narrow lines, and broad Balmer lines. The narrow H$\beta$, [O\,\textsc{iii}]\,$\lambda\lambda4959,5007$, H$\alpha$, and [N\,\textsc{ii}]\,$\lambda\lambda6548,6583$ lines are Gaussians that share a single velocity and intrinsic width, while their fluxes are free except for the [O\,\textsc{iii}] and [N\,\textsc{ii}] doublet ratios, which are fixed to 2.98 and 3.05. The broad H$\alpha$ and H$\beta$ lines are described by one or two Gaussians with a common velocity, the same widths in both lines ($\sigma\geq500$\,km\,s$^{-1}$), and free fluxes. We also consider models with a Gaussian absorber that multiplies the continuum and the broad lines, with independent depths at H$\alpha$ and H$\beta$. The H$\beta$ components are omitted for the three LRDs without H$\beta$ coverage. All components are broadened by the instrumental resolution, for which we adopt 1.3 times the nominal resolving power to account for the compact sizes of the sources. Among the four combinations of one or two broad Gaussians, with or without absorption, we adopt the one with the lowest Bayesian information criterion. Uncertainties are derived from 60 Monte Carlo realizations in which the spectrum is perturbed by its errors and refit. 

\begin{figure*}
\centering
    \includegraphics[width=0.927\textwidth]{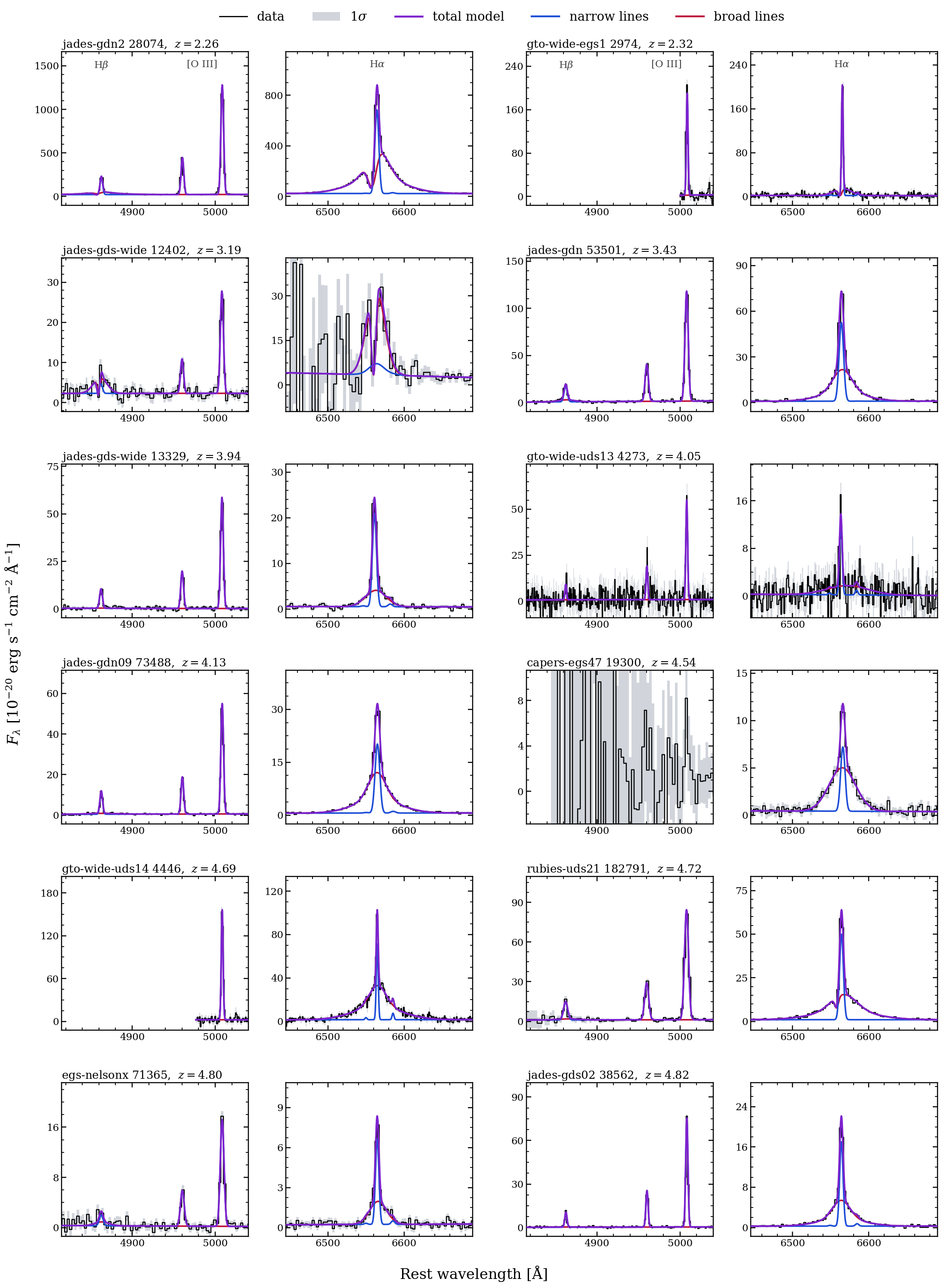}
    \caption{Spectral line fits to the H$\beta$+[O\,\textsc{iii}] (left) and H$\alpha$ (right) complexes for the 45 LRDs with NIRSpec grating spectra, shown in order of increasing redshift. Black histograms and gray bands show the observed spectra and their $1\sigma$ uncertainties, respectively. Purple, blue, and red curves represent the total model, the narrow-line components, and the broad-line components, respectively. Model curves are omitted for undetected lines.}
    \label{fig:grating1}
\end{figure*}

\begin{figure*}
\centering
    \includegraphics[width=0.927\textwidth]{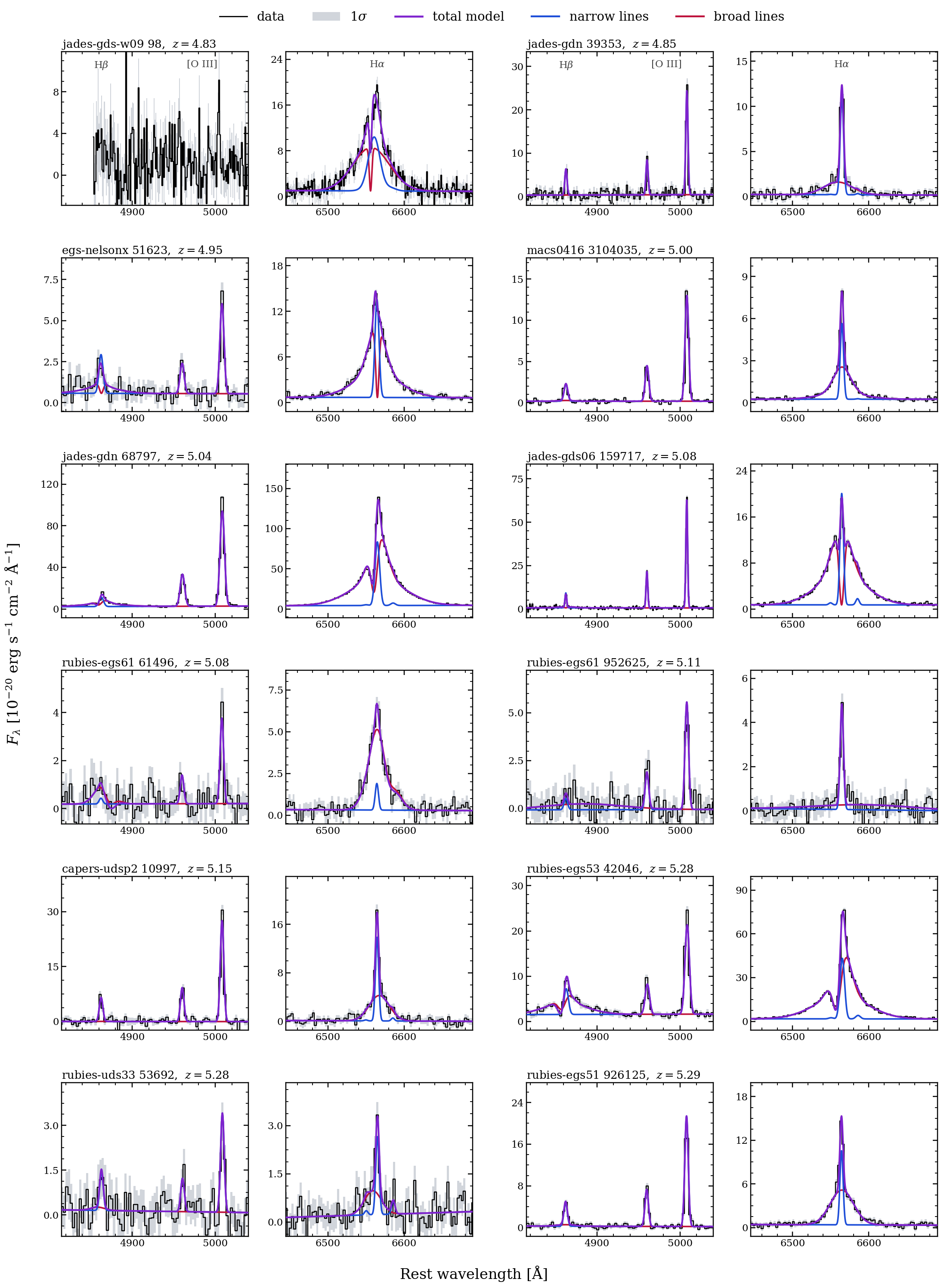}
    \caption{Figure~\ref{fig:grating1} continued.}
    \label{fig:grating2}
\end{figure*}

\begin{figure*}
\centering
    \includegraphics[width=0.927\textwidth]{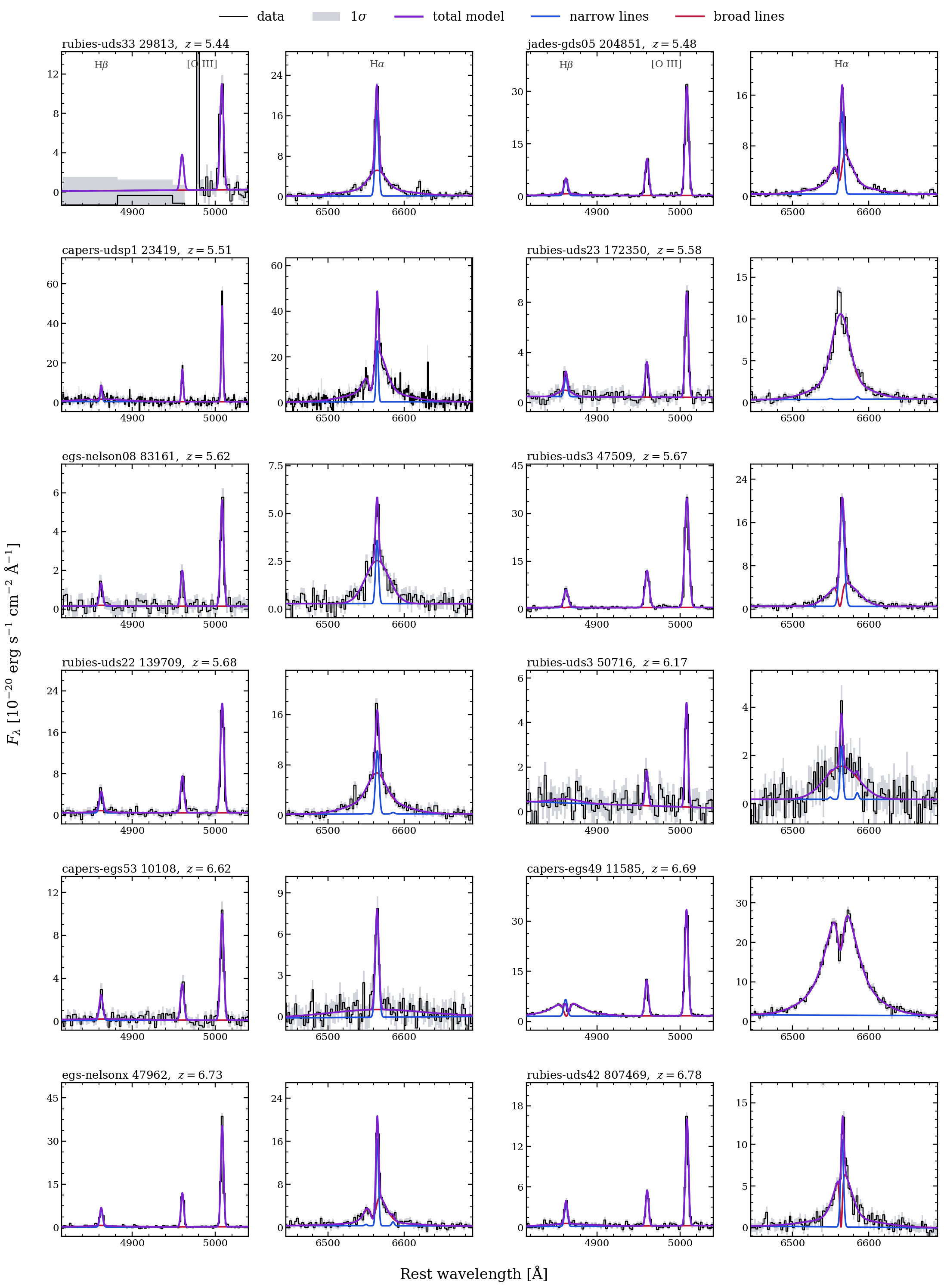}
    \caption{Figure~\ref{fig:grating2} continued.}
    \label{fig:grating3}
\end{figure*}

\begin{figure*}
\centering
    \includegraphics[width=0.927\textwidth]{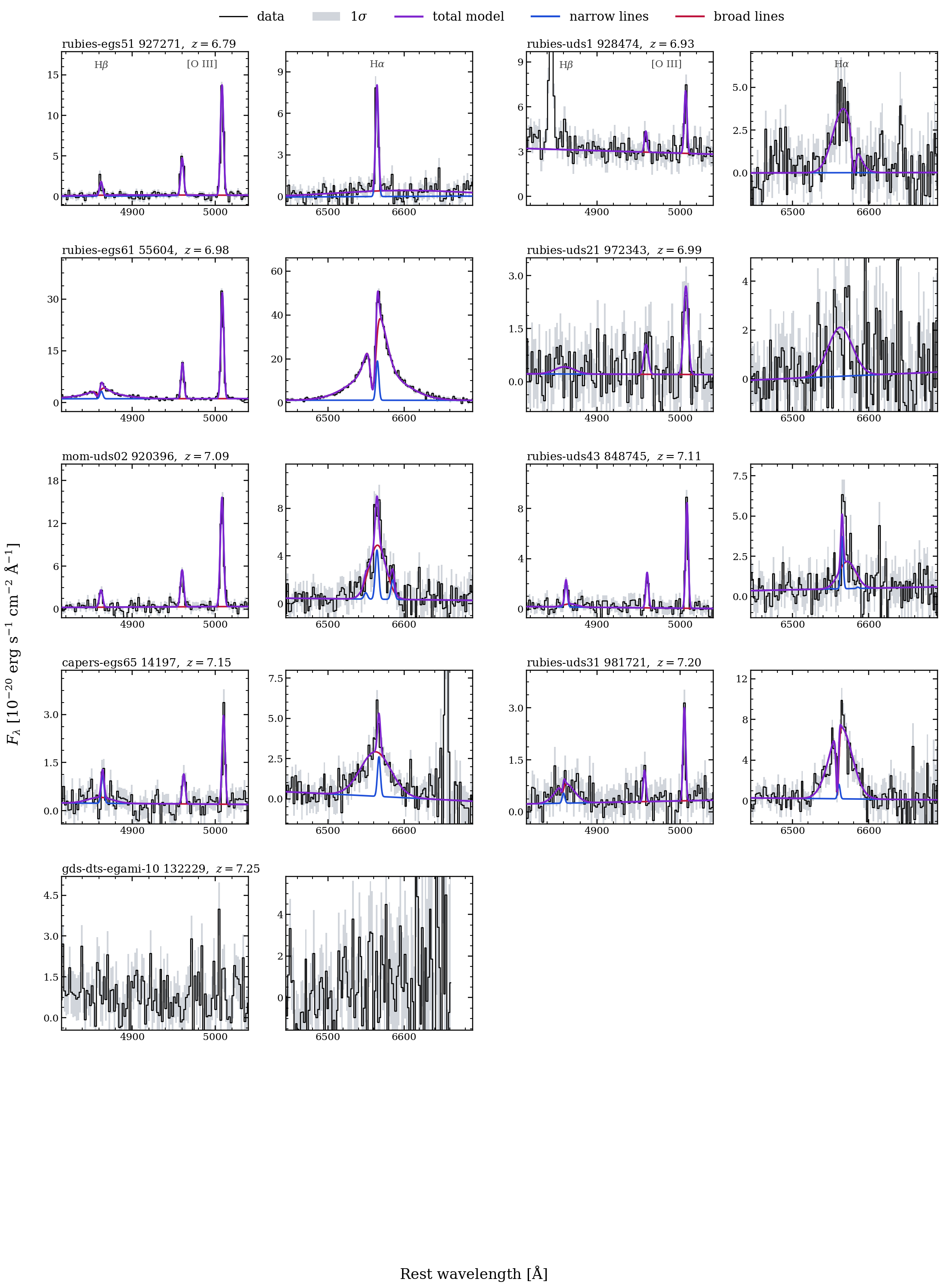}
    \caption{Figure~\ref{fig:grating3} continued.}
    \label{fig:grating4}
\end{figure*}

The fits are shown in Figure~\ref{fig:grating1} through Figure~\ref{fig:grating4}. A component with S/N $<3$ is treated as a $3\sigma$ upper limit. 

\begin{deluxetable*}{lcc|cccc|cccc|cccc|cccc}
\tabletypesize{\scriptsize}
\setlength{\tabcolsep}{2.5pt}
\tablecaption{Stacked spectral energy distribution of the 78 LRDs with MIRI stacks, for the full sample and the three EW([\ion{O}{3}]) tertiles. \label{tab:stack_sed}}
\tablehead{
\colhead{} & \colhead{} & \colhead{} & \multicolumn{4}{c}{All} & \multicolumn{4}{c}{Low EW([\ion{O}{3}])} & \multicolumn{4}{c}{Mid EW([\ion{O}{3}])} & \multicolumn{4}{c}{High EW([\ion{O}{3}])} \\
\colhead{Band} & \colhead{Range} & \colhead{$\lambda_{\rm rest}$} & \colhead{$F_{\rm med}$} & \colhead{$\sigma_{\rm med}$} & \colhead{$F_{\rm w}$} & \colhead{$\sigma_{\rm w}$} & \colhead{$F_{\rm med}$} & \colhead{$\sigma_{\rm med}$} & \colhead{$F_{\rm w}$} & \colhead{$\sigma_{\rm w}$} & \colhead{$F_{\rm med}$} & \colhead{$\sigma_{\rm med}$} & \colhead{$F_{\rm w}$} & \colhead{$\sigma_{\rm w}$} & \colhead{$F_{\rm med}$} & \colhead{$\sigma_{\rm med}$} & \colhead{$F_{\rm w}$} & \colhead{$\sigma_{\rm w}$} \\
\colhead{} & \colhead{($\mu$m)} & \colhead{($\mu$m)} & \multicolumn{16}{c}{($\nu F_\nu/\nu F_\nu(0.55\,\mu{\rm m})$)}
}
\startdata
S1 & 0.14--0.18 & 0.160 & 0.54 & $^{+0.04}_{-0.09}$ & 0.63 & $^{+0.05}_{-0.06}$ & 0.27 & $^{+0.02}_{-0.08}$ & 0.30 & $^{+0.04}_{-0.04}$ & 0.44 & $^{+0.14}_{-0.05}$ & 0.56 & $^{+0.07}_{-0.06}$ & 0.88 & $^{+0.05}_{-0.09}$ & 1.07 & $^{+0.11}_{-0.12}$ \\
S2 & 0.20--0.26 & 0.229 & 0.46 & $^{+0.02}_{-0.07}$ & 0.50 & $^{+0.04}_{-0.04}$ & 0.23 & $^{+0.01}_{-0.02}$ & 0.26 & $^{+0.03}_{-0.03}$ & 0.39 & $^{+0.13}_{-0.05}$ & 0.46 & $^{+0.05}_{-0.06}$ & 0.68 & $^{+0.03}_{-0.02}$ & 0.79 & $^{+0.08}_{-0.07}$ \\
S3 & 0.30--0.36 & 0.330 & 0.36 & $^{+0.05}_{-0.03}$ & 0.42 & $^{+0.03}_{-0.04}$ & 0.21 & $^{+0.01}_{-0.03}$ & 0.22 & $^{+0.02}_{-0.02}$ & 0.36 & $^{+0.05}_{-0.04}$ & 0.39 & $^{+0.04}_{-0.03}$ & 0.61 & $^{+0.02}_{-0.07}$ & 0.66 & $^{+0.05}_{-0.07}$ \\
S4 & 0.40--0.48 & 0.439 & 0.67 & $^{+0.02}_{-0.01}$ & 0.70 & $^{+0.01}_{-0.01}$ & 0.65 & $^{+0.01}_{-0.02}$ & 0.66 & $^{+0.01}_{-0.02}$ & 0.66 & $^{+0.06}_{-0.01}$ & 0.69 & $^{+0.02}_{-0.02}$ & 0.77 & $^{+0.01}_{-0.03}$ & 0.77 & $^{+0.03}_{-0.03}$ \\
S5 & 0.525--0.575 & 0.550 & $\equiv1$ & \nodata & $\equiv1$ & \nodata & $\equiv1$ & \nodata & $\equiv1$ & \nodata & $\equiv1$ & \nodata & $\equiv1$ & \nodata & $\equiv1$ & \nodata & $\equiv1$ & \nodata \\
S6 & 0.68--0.80 & 0.739 & 1.43 & $^{+0.04}_{-0.08}$ & 1.47 & $^{+0.04}_{-0.05}$ & 1.26 & $^{+0.04}_{-0.04}$ & 1.34 & $^{+0.06}_{-0.07}$ & 1.32 & $^{+0.03}_{-0.06}$ & 1.35 & $^{+0.06}_{-0.06}$ & 1.62 & $^{+0.01}_{-0.04}$ & 1.70 & $^{+0.08}_{-0.09}$ \\
S7 & 0.88--1.05 & 0.964 & 1.60 & $^{+0.07}_{-0.17}$ & 1.77 & $^{+0.15}_{-0.16}$ & 1.28 & $^{+0.16}_{-0.15}$ & 1.44 & $^{+0.21}_{-0.20}$ & 1.48 & $^{+0.12}_{-0.28}$ & 1.40 & $^{+0.14}_{-0.10}$ & 1.75 & $^{+0.29}_{-0.14}$ & 2.04 & $^{+0.27}_{-0.24}$ \\
S8 & 1.12--1.25 & 1.185 & 1.48 & $^{+0.41}_{-0.11}$ & 1.93 & $^{+0.51}_{-0.48}$ & \nodata & \nodata & \nodata & \nodata & \nodata & \nodata & \nodata & \nodata & \nodata & \nodata & \nodata & \nodata \\
\hline
W1 & 1.5--2.0 & 1.70 & 0.82 & $^{+0.08}_{-0.05}$ & 1.01 & $^{+0.11}_{-0.10}$ & 0.69 & $^{+0.05}_{-0.07}$ & 0.71 & $^{+0.10}_{-0.10}$ & 0.75 & $^{+0.11}_{-0.07}$ & 0.80 & $^{+0.13}_{-0.11}$ & 1.35 & $^{+0.19}_{-0.19}$ & 1.53 & $^{+0.24}_{-0.25}$ \\
W2 & 2.0--3.3 & 2.54 & 0.72 & $^{+0.10}_{-0.09}$ & 1.16 & $^{+0.30}_{-0.32}$ & 0.39 & $^{+0.14}_{-0.14}$ & 0.44 & $^{+0.13}_{-0.12}$ & 0.68 & $^{+0.10}_{-0.09}$ & 0.85 & $^{+0.20}_{-0.20}$ & 1.23 & $^{+0.43}_{-0.21}$ & 2.47 & $^{+0.90}_{-1.00}$ \\
W3 & 3.3--5.0 & 3.81 & 0.76 & $^{+0.20}_{-0.15}$ & 1.32 & $^{+0.64}_{-0.65}$ & 0.52 & $^{+0.12}_{-0.25}$ & 0.44 & $^{+0.15}_{-0.15}$ & 0.32 & $^{+0.12}_{-0.40}$ & 0.17 & $^{+0.19}_{-0.25}$ & 1.87 & $^{+0.84}_{-0.52}$ & 3.37 & $^{+1.76}_{-1.83}$ \\
\enddata
\tablecomments{Rows S1--S8 are synthetic photometry of the PRISM spectra in rest-frame top-hat bands placed to avoid the strongest emission lines; rows W1--W3 are the PSF-matched MIRI image stacks. Range is the rest-frame band and $\lambda_{\rm rest}$ the median rest-frame pivot wavelength. $F_{\rm med}$ is the median flux and $F_{\rm w}$ the weighted mean flux. Uncertainties are the 16th--84th percentile ranges from 300 bootstrap resamplings of the LRDs. All values are in units of each LRD's $\nu F_\nu$ at rest-frame $0.55\,\mu$m; S5 is the normalization window.}
\end{deluxetable*}

\bibliography{sample701}{}
\bibliographystyle{aasjournalv7}



\end{document}